\documentclass[reprint,aps,prx,floatfix]{revtex4-2}

\usepackage[dvipsnames]{xcolor}
\usepackage{mathrsfs}

\usepackage{graphicx}
\usepackage{amsmath, amssymb, amsthm}

\usepackage{microtype}
\usepackage{anyfontsize}
\usepackage{braket}
\usepackage{booktabs}
\usepackage{tabularx}
\usepackage{array}
\usepackage{comment}
\usepackage{complexity}
\usepackage[inline]{enumitem}  
\usepackage{setspace}

\usepackage{newtxtext}
\usepackage[smallerops]{newtxmath}
\usepackage{dsfont}
\usepackage{bbold}

\usepackage{tikz}
\usetikzlibrary{arrows.meta}
\usepackage{amsmath,amssymb}
\usepackage{graphicx}

\DeclareMathSizes{9}{9}{6}{5}
\DeclareMathSizes{10}{10}{7}{4}

\usepackage[ruled,vlined]{algorithm2e}

\usepackage{siunitx}
\DeclareSIUnit{\hartree}{Ha}

\newcommand{\ketbra}[2]{{\ket{#1} \! \bra{#2}}}

\newcommand{\CZ}{\mathsf{{CZ}}}

\SetMathAlphabet{\mathcal}{normal}{OMS}{cmsy}{m}{n}
\SetMathAlphabet{\mathcal}{bold}  {OMS}{cmsy}{b}{n}

\newcolumntype{M}{>{$}X<{\arraybackslash$}}

\usepackage{hyperref}
\hypersetup{
    colorlinks = true,
    linkcolor  = blue,
    citecolor  = blue,
    urlcolor   = blue,
    pdftitle   = Early stopping
}
\usepackage{xurl}

\usepackage{forloop}
\newcounter{calctr}
\makeatletter
\newcommand{\definecalletters}{%
  \forloop{calctr}{1}{\value{calctr}<27}{%
    \expandafter\edef\csname cal\Alph{calctr}\endcsname{\noexpand\mathcal{\Alph{calctr}}}%
  }%
}
\makeatother
\definecalletters

\newcommand{\Reals}{\mathbb{R}}
\newcommand{\expect}{\mathbb{E}}

\DeclareMathOperator{\Tr}{Tr}
\DeclareMathOperator{\Bin}{Bin}

\DeclareMathOperator{\Var}{Var}
\DeclareMathOperator{\sgn}{sgn}
\DeclareMathOperator{\Measure}{Measure}

\def\>{\rangle}
\def\<{\langle}

\usepackage{mathtools}
\DeclarePairedDelimiter\abs{\lvert}{\rvert}%
\DeclarePairedDelimiter\norm{\lVert}{\rVert}%
\makeatletter
\let\oldabs\abs
\def\abs{\@ifstar{\oldabs}{\oldabs*}}
\let\oldnorm\norm
\def\norm{\@ifstar{\oldnorm}{\oldnorm*}}
\makeatother

\newtheorem{theorem}{Theorem}

\newtheorem{proposition}[theorem]{Proposition}
\newtheorem{lemma}[theorem]{Lemma}
\newtheorem{corollary}[theorem]{Corollary}
\newtheorem{Def}[theorem]{Definition}
\newtheorem{fact}[theorem]{Fact}

\theoremstyle{definition}

\graphicspath{{img}}

\begin{document}

\title{Efficient estimation and verification of quantum properties by stopping early}

\author{Oliver Hart}
\email{oliver.hart@quantinuum.com}
\affiliation{\href{https://ror.org/0507j3z22}{Quantinuum}, Terrington House, 13--15 Hills Road, Cambridge CB2 1NL, UK}

\author{Cristina C\^{i}rstoiu}
\email{ccirstoiu@gmail.com}
\affiliation{\href{https://ror.org/0507j3z22}{Quantinuum}, Terrington House, 13--15 Hills Road, Cambridge CB2 1NL, UK}

\date{\today}

\begin{abstract}
    \setstretch{1.1}
	Accurately estimating properties of complex quantum systems with minimal resources is essential for quantum computing. In applications that require a prescribed accuracy and failure probability, preallocating a fixed number of shots based on universal concentration bounds can lead to excess sampling.  Using recent statistical techniques for confidence sequences, which generalize confidence intervals to be valid uniformly over time, we introduce adaptive stopping rules to estimate ground-state energies, state and channel fidelities, and observables under dynamical time evolution.  These stopping rules sequentially process shots as they are generated by a quantum computer, decide when to terminate the experiment and return estimates with rigorous statistical accuracy guarantees. 
    We compare early stopping rules based on empirical-Bernstein plugin methods, betting, and union-bound strategies, and introduce accuracy-dependent plugins that achieve the largest measurement reductions. Compared to preallocation via universal bounds, early stopping consistently leads to an order-of-magnitude reduction in the number of measurements required to obtain chemical accuracy statistically for molecular ground-state energies, 2--5$\times$ reductions to estimate dynamical observables, and enables relative-accuracy fidelity estimation with samples scaling inversely with infidelity for stabilizer states or channels. We also show that early stopping can offset quasiprobabilistic gate synthesis overhead given by universal sampling bounds.
\end{abstract}

\maketitle

\section{Introduction}

Quantum computers are inherently non-deterministic devices, so that quantum algorithms rely on repeated computations in order to obtain sufficient statistical accuracy. Quantum applications for chemistry and material science typically require high-accuracy results that would otherwise be difficult to obtain classically. At the same time, physical hardware comes with constraints on qubit number, speed, and coherence of operations, so it becomes important to minimize quantum computational resources. Inaccurate results can arise from a combination of physical, algorithmic, and/or statistical errors from finite sampling. However, efforts to improve accuracy while minimizing computational resources have primarily focused on the development of quantum error correction (QEC) and/or error mitigation~\cite{TemmeErrorMitigation}, and on improved quantum algorithms, including the construction of low-variance measurement schemes that lead to reduced sample complexity. By contrast, the use of state-of-the-art statistical techniques, applicable in a practical, nonasymptotic regime, has received surprisingly little attention. Our work specifically addresses this gap. 

Quantum experiments typically preallocate a fixed number of shots to obtain an estimator $\hat{\theta}$ for a scalar quantity of interest $\theta$ (e.g., energy, magnetization, state fidelity). After data collection, subsequent statistical analysis is used to obtain confidence intervals.  This is a valid approach that leads to rigorous and often tight statistical guarantees, but it does not ensure that a predetermined target precision will be reached. However, in many settings, e.g., reaching chemical precision in the context of energy estimation, reaching such a threshold is desirable. In this case, the aforementioned approach is insufficient, unless the preallocation of shots is based on concentration inequalities such as Hoeffding's~\cite{hoeffding1963probability} to ensure a target additive accuracy $\epsilon$ is obtained with a controlled failure probability of at most $\delta$. When using such universal concentration bounds, the number of shots taken must be independent of the data observed during a given experiment, since naively choosing to continue sampling based on prior observations can invalidate the associated statistical analysis (see Sec.~\ref{sec:anytime-valid-intro}). However, because universal concentration bounds do not incorporate variance information or other problem-specific structure, they may require collection of more samples than necessary, particularly for low-variance estimators $\hat{\theta}$. Yet obtaining the true variance will generally be intractable to compute classically for large-scale quantum experiments.  
With these points in mind, we aim to address the following question:
\begin{quote}
    \emph{How can we most efficiently use the samples collected during a quantum experiment to guarantee a specified target statistical accuracy while using minimal resources?}
\end{quote}
With this aim, for a variety of quantum tasks,  we investigate the use of adaptive stopping rules based on recent constructions of confidence sequences (CS)~\cite{waudbysmith2022estimatingmeans} for estimating an unknown mean of a bounded random variable. 
These rules decide when to terminate data collection based on previously obtained samples, and, upon termination, the algorithm returns an estimate that satisfies the target accuracy with a controlled failure probability.
Crucially, using CSs can provide rigorous guarantees on the accuracy and confidence \emph{at any point in time} during an experiment. 
The CSs we consider here adapt to the unknown variance as samples are sequentially acquired over time. A simple but suboptimal~\footnote{The stitching approach is suboptimal in the sense that it requests a greater number of samples at the accuracies relevant to applications. Asymptotically, however, such approaches can give rise to improved scaling with $\epsilon$.} approach to construct stopping rules is based on stitching (e.g., via union bound) concentration inequalities for fixed sample size, such as empirical Bernstein \cite{audibert2007tuning, maurer2009empiricalbernsteinboundssample, Audibert2009explorationexploitationtradeoff} (which relies on the empirical variance) or Hoeffding \cite{hoeffding1963probability} inequalities.
Improved techniques to construct CSs have recently been proposed~\cite{WaudbySmith2020advances, Howard_2021, waudbysmith2022estimatingmeans,chugg2025confidencespheresmeans}, many of which are based on inequalities for mixtures of martingales. Within a similar framework and using tighter inequalities we introduce in Sec.~\ref{sec:stopping-rules} new constructions of confidence sequences that are guaranteed to stop no later than these previous methods. While the failure probability $\delta$ is fixed prior to the experiment, these confidence sequences permit to produce valid estimates at any accuracy. However, we can lift this generality so we also develop stopping rules that instead target a prespecified accuracy $\epsilon$, demonstrating in Sec.~\ref{sec:accuracy-dependent-plugin} not only optimal asymptotic scaling but also improved empirical performance. 
An overview of the various stopping rules that we consider in this work, and a comparison of their performance on synthetic data, are shown in Fig.~\ref{fig:rule-comparison}.
We construct early stopping rules for estimating dynamical observables, ground-state energy, and state fidelity that  
make use of these and of previous methods, including empirical Bernstein plugin and betting-inspired CSs~\cite{waudbysmith2022estimatingmeans}, and compare their performance to simpler union bound stopping rules and fixed preallocation of shots. 

Estimating ground-state energies of chemistry Hamiltonians is a central primitive in quantum simulation that requires a significant number of measurements to obtain high target accuracy guarantees. Common approaches include randomized measurements~\cite{huang2019predictingfeaturesquantumsystems,Huang2020predicting,Elben2022randomizedtoolbox}, optimized allocation~\cite{zhu2024optimizing}, and grouping the terms in the Hamiltonian into commuting sets~\cite{jena2019paulipartitioning,gokhale2019minimizing,Verteletskyi2020measurementoptimization,Zhao2020measurementreduction,Crawford2021efficientquantum,Shlosberg2023adaptiveestimation}, which produces low-variance estimators that early-stopping approaches can take advantage of.  Indeed, previous work used Bernstein's inequality \cite{kliesch2025reducing} with an equidistant union bound argument to show a reduced number of samples are required to obtain chemical accuracy for a range of molecular ground-state energies when compared to preallocation based on a worst-case Hoeffding bound.
In Sec.~\ref{sec:energy-estimation} we show an additional reduction of up to an order of magnitude can be obtained using our stopping rules based on CSs with predictable plugin methods. Betting-inspired CSs~\cite{waudbysmith2022estimatingmeans} can lead to fewer measurements still, but the ones we consider require more intensive classical co-compute and the distribution of stopping times is broader. We emphasize that CSs are used to certify the \emph{statistical} accuracy of the energy estimator, not any bias that may occur from inaccurate ground-state preparation.

Next, in Sec.~\ref{sec:fidelity-estimation} we apply early stopping to the task of estimating the fidelity of quantum states and channels.
Fidelity estimation between an experimentally prepared quantum state and a target (pure) state is a useful task for device benchmarking and certification~\cite{daSilva2011practicalcharacterization, Kliesch2021certification}. A particular protocol, direct fidelity estimation (DFE)~\cite{Flammia2011directfidelity, BarberaRodriguez2025samplinggroupsof}, uses knowledge of the target state to measure Pauli operators drawn via importance sampling.  In this setting, standard application of Hoeffding bounds leads to a number of samples that is independent of the state infidelity.
At the same time, certifying states that have high fidelity becomes increasingly important as devices' error rates improve and QEC becomes more effective. Particularly in the latter case, methods that do not actively adapt to the lower variance in the state or only achieve additive precision are not sufficient to resolve very low logical error rates. Early stopping can achieve Heisenberg scaling in infidelity for obtaining fidelity estimates with multiplicative precision, without any prior knowledge on the fidelity itself.
A vector generalization, based on matrix-valued generalizations of confidence sequences~\cite{Manole2023,Ramdas2024smoothbanach,chugg2025confidencespheresmeans}, allowing for channel estimation is presented in Appendix~\ref{sec:vector}.

In Sec.~\ref{sec:dynamics} we apply adaptive stopping rules to the task of estimating dynamically evolved observables in condensed matter systems. Typically, in this setting, the observable's variance is not guaranteed or expected to be low, and CSs based on union bounds are generally too loose to see benefits from early stopping. However, we show that stopping rules based on the more recent CS constructions we consider do lead to a reduced number of samples to obtain a prescribed accuracy on the observable (at least for systems away from criticality, where large fluctuations in the variance may occur). The accuracy-dependent method consistently give reductions of 2--5$\times$ over preallocation based on Hoeffding bounds for the problem instances considered.

We further extend adaptive stopping to estimate observables with respect to quasiprobabilistic mixtures of quantum states, which includes error mitigation techniques such as probabilistic error cancellation~\cite{TemmeErrorMitigation}, and randomized algorithms such as qDRIFT~\cite{qDRIFT}.  We focus specifically on the mitigation of logical synthesis errors via probabilistic angle interpolation (PAI)~\cite{KoczorPAI}, where arbitrary rotations are represented as linear combinations of rotations at ``cheap'' angles (i.e., those that can be exactly synthesized with lower circuit or qubit cost). Simulations of Trotterized dynamics of Ising models demonstrate that plugin-based methods deliver similar $(5\text{--}10\times)$ shot reductions for both direct sampling and quasiprobabilistic estimators. Therefore, early stopping can offset the sampling cost of synthesis-error mitigation to roughly the level predicted by Hoeffding bounds for directly measuring the target state at the same accuracy and failure probability. The benefit from combining early stopping and mitigation of logical synthesis error will then come from the circuit-complexity gains that reduce overall time to solution. 

We emphasize that we do not produce estimators with lower variance in this work, but we do \emph{take advantage of low-variance} estimators. Bounds on the estimator's variance could also lead to a lower sample complexity. However, it is not always possible to provide tight bounds, and this can lead to allocating more shots than are actually needed. Our results permit the collection of fewer shots to obtain an estimate satisfying rigorous guarantees for the target accuracy and failure probability while making as few assumptions as possible about the underlying distribution. Indeed, our results that rely on empirical Bernstein plugin or betting methods do not require the samples to be either independent or identically distributed. Early stopping should be viewed as a way in which the minimal shot allocation can still be practically obtained, even in the absence of additional knowledge on the observables or quantities to be measured.

\section{Why anytime-valid inference?}
\label{sec:anytime-valid-intro}

Before introducing the concepts of confidence sequences and anytime-valid inference more formally, we provide a brief, nontechnical overview highlighting the shortcomings and pitfalls of pointwise-valid confidence intervals, and some of the subtleties associated with constructing stopping rules that adapt to observed data. 

Suppose that we wish to construct an estimate of some real-valued quantity with additive error $\epsilon$ with failure probability at most $\delta$. 
Ideally, we would like to obtain such an estimate using the smallest possible number of samples. For specificity, consider a toy problem in which we are required to estimate the bias of a $\{0, 1\}$-valued random coin subject to these conditions given access to the outcomes of sequential coin tosses. Denote these outcomes by $X_1, X_2, \dots$, with each $X_t \in \{ 0, 1 \}$ independent and identically distributed (iid) according to a Bernoulli distribution with an unknown mean $\theta$. Given $n \geq 1$ such observations, an unbiased estimator for $\theta$ is the sample mean $\hat{\theta}_n = \sum_{i=1}^n X_i/n$, i.e., $\expect(\smash{\hat{\theta}}_n) = \theta$. Confidence intervals (CIs) for $\smash{\hat{\theta}}_n$ could then be constructed based on, e.g.,
\begin{enumerate*}[label=(\roman*)]
    \item Hoeffding's inequality~\cite{hoeffding1963probability},
    \item the central limit theorem (CLT), for which the associated intervals are only asymptotically valid, or
    \item using statistical bootstrap techniques.
\end{enumerate*}

\begin{figure}[t]
    \centering
    \includegraphics[width=\linewidth]{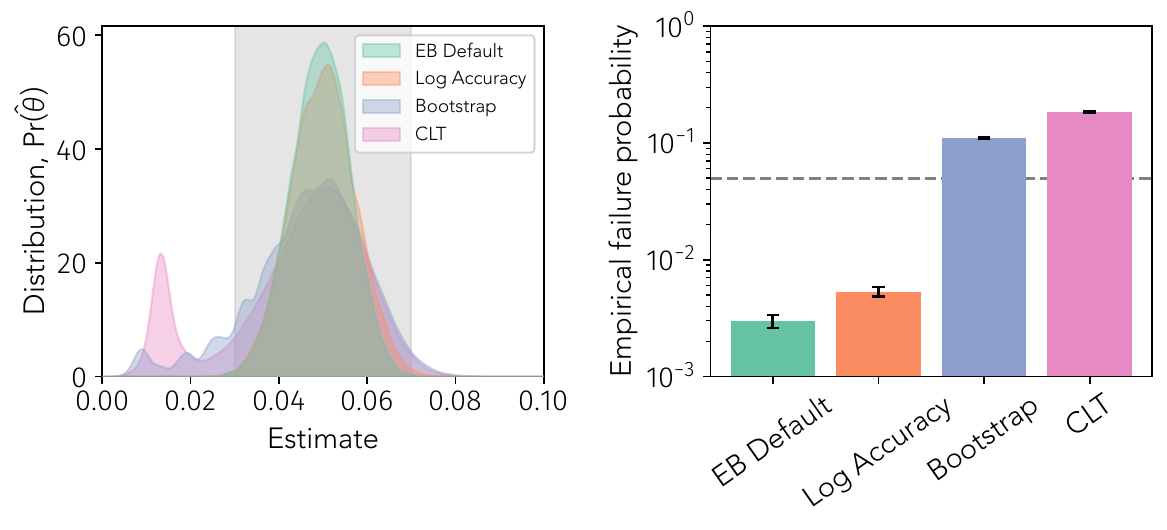}
    \caption{Comparison of naive (bootstrap, CLT) and rigorous (\emph{EB Default}, Theorem~\ref{thm:eb-plugin}, and \emph{Log Accuracy}, Theorem~\ref{thm:eb-plugin-tight}) adaptive stopping rules. Left: empirical distribution of estimates $\hat{\theta}$ returned by adaptive stopping rules that stop when the width of the CI falls below $2\epsilon$. The true bias $\theta = 1/20$ and the gray shaded region represents the interval $(\theta \pm \epsilon)$. Right: the empirical failure probability of the stopping rules, obtained by summing the probability mass outside of the gray shaded region in the left panel. The target failure probability of $\delta = 5\%$ is represented by the gray dashed line. Both the bootstrap- and CLT-based stopping rules exceed the maximum specified failure probability $\delta$. All algorithms were run using the same data.}
    \label{fig:miscoverage}
\end{figure}

Implementing data-dependent stopping rules can lead to the introduction of bias. 
For example, if data collection is terminated after the first ``1'' outcome is observed, we obtain $\expect[\hat{\theta}_n] = \theta \log(\theta)/(\theta - 1) \neq \theta$, even though the estimator $\hat{\theta}_n$ is unbiased for fixed $n$. Thus, employing stopping rules that adapt to observed data must be performed in such a way as to keep the failure probability of the stopping rule under control.

To illustrate this, a naive and invalid approach to implement a data-dependent stopping rule would be to continue drawing samples until the width of one of the above pointwise-valid CI falls below some threshold set by the desired additive accuracy threshold $\epsilon$. Empirical distributions for $\hat{\theta}$, obtained by running these naive stopping rules built from CLT (i.e., computing the sample standard deviation $\hat{\sigma}_n$ and evaluating $z \hat{\sigma}_n / \sqrt{n}$ for z-score $z$ determined by the failure probability $\delta$) and bootstrap CIs on many independent streams of data, are shown in Fig.~\ref{fig:miscoverage}. As shown in the right panel, the failure probability of the stopping rules can significantly exceed the maximum tolerable failure probability $\delta$. This occurs for two reasons. First, because the CIs are only \emph{pointwise} valid (i.e., each CI can fail with probability at most $\delta$), the total failure of the adaptive algorithm, which requires validity of multiple CIs at which it would be possible for the algorithm to stop, is no longer upper bounded by $\delta$. Second, CLT and bootstrap intervals do not satisfy the same rigorous (non-asymptotic) $(\epsilon, \delta)$ accuracy guarantees that we seek in this paper.

One way to ensure that the above procedure returns a valid $(\epsilon, \delta)$ estimate would be to use a rigorous non-asymptotic confidence interval, to
check the stopping condition a predetermined number of times, say $k \geq 1$ times, and correspondingly divide up the failure probability such that $\sum_{i=1}^k \delta_i = \delta$. Then, the failure probability of the estimate returned by the stopping rule is at most $\delta$ by a union bound. However, this is not the primary approach we take in this paper (see however Sec.~\ref{sec:union-bounds}). First, it is possible for the union bound to be loose, which would lead to larger CIs for a given stopping time, especially if the number of checks $k$ is large. Second, it is desirable to have the option of checking the termination condition arbitrarily frequently, since large gaps between checks can also lead to unnecessary data collection. For these reasons, we work with \emph{confidence sequences} (CSs) (introduced in Sec.~\ref{sec:adaptivity}), which~\cite{Howard_2021}
\begin{enumerate*}[label=(\roman*)]
    \item provide CIs for arbitrary (nonasymptotic) sample sizes that do not need to be known prior to sample collection, 
    \item are valid for arbitrary stopping times and can be checked arbitrarily frequently,
    \item often have asymptotically zero width, allowing arbitrarily small accuracies to be targeted.
\end{enumerate*}
Two rigorous stopping rules based on the CSs in Theorems~\ref{thm:eb-plugin} and \ref{thm:eb-plugin-tight} are also shown in Fig.~\ref{fig:miscoverage}, which illustrates that the empirical failure probability does not exceed $\delta$, as required.

\section{Adaptive stopping rules}
\label{sec:adaptivity}

\begin{figure*}
    \centering
     \resizebox{\linewidth}{!}{
\begingroup
\providecommand{\OverviewCanvasHeight}{330}
\definecolor{figTeal}{HTML}{30A08E}
\definecolor{figDarkTeal}{HTML}{278072}
\definecolor{figMint}{HTML}{E2F7F3}
\definecolor{figOrange}{HTML}{CC7B45}
\definecolor{figGray}{HTML}{A7A7A7}
\definecolor{figPink}{HTML}{F3859A}
\definecolor{figPeach}{HTML}{FFB380}
\definecolor{figPurple}{HTML}{9F8BB9}
\definecolor{figSampleTeal}{HTML}{97D0C6}
\definecolor{figSampleEdge}{HTML}{144642}
\definecolor{figLog}{HTML}{7A80FF}
\definecolor{figEB}{HTML}{FF9400}

\definecolor{qnt1}{HTML}{A5E5D7}
\definecolor{qnt2}{HTML}{69D3BE}
\definecolor{qnt3}{HTML}{30A08E}
\definecolor{qnt4}{HTML}{1D605B}

\begin{tikzpicture}[
  x=1bp,y=-1bp,
  every node/.style={inner sep=0pt,outer sep=0pt,text=black},
  font=\sffamily\fontsize{18bp}{22bp}\selectfont,
  outline/.style={draw=figTeal,line width=1.2bp},
  flow/.style={draw=figTeal,line width=1.2bp,
    -{Triangle[length=7.4bp,width=6.7bp]}},
  devicelabel/.style={font=\sffamily\bfseries\fontsize{25bp}{30bp}\selectfont},
  method/.style={font=\sffamily\fontsize{14bp}{17bp}\selectfont},
  panelhead/.style={font=\sffamily\bfseries\fontsize{14bp}{17bp}\selectfont},
  subhead/.style={font=\sffamily\itshape\fontsize{14bp}{17bp}\selectfont}
]
\path[use as bounding box] (0,0) rectangle (960,\OverviewCanvasHeight);
\begin{scope}
\clip (0,0) rectangle (960,\OverviewCanvasHeight);
\fill[white] (0,0) rectangle (960,\OverviewCanvasHeight);

\node[devicelabel,anchor=base west] at (17.5, 43.3) {Application};
\shade[left color=white,right color=figMint,shading angle=45]
  (10.3,62.1) rectangle (153.5,144.1);
\draw[outline] (10.3,62.1) rectangle (153.5,144.1);
\node[method,anchor=center] at (81.9,103.1) {%
  \begingroup
  \renewcommand{\arraystretch}{1.18}%
  \begin{tabular}{@{}l@{\hspace{9bp}}c@{}}
    \textbf{Output mean} & $\mu$     \\
    Accuracy             & $\epsilon$ \\
    Failure prob.        & $\delta$
  \end{tabular}%
  \endgroup
};


\begin{scope}[shift={(216.9,186.95)}]
  \draw[outline,fill=white,rounded corners=3bp]
    (-51.2,-42.75) rectangle (51.2,42.75);

  \node[devicelabel,text=figDarkTeal] at (0,-22) {QPU};

  \foreach \x in {-32,-16,0,16,32} {
    \begin{scope}[shift={(\x,0)}]
      \draw[draw=figDarkTeal,fill=white,line width=1bp]
        (-6.5,-4) rectangle (6.5,4);
      \draw[draw=figDarkTeal,fill=white,line width=1bp]
        (-6.5,22) rectangle (6.5,30);
      \begin{scope}[shift={(0,13)}]
        \foreach \angle in {-40,40} {
          \draw[draw=figDarkTeal,line width=.65bp,rotate=\angle]
            (0,0) ellipse[x radius=5.2bp,y radius=2.1bp];
        }
        \fill[figDarkTeal] (0,0) circle[radius=1.25bp];
      \end{scope}
    \end{scope}
  }
\end{scope}

\begin{scope}[shift={(496.75,186.95)}]
  \foreach \p in {-20,-10,0,10,20} {
    \draw[draw=figDarkTeal,line width=2.6bp,line cap=butt]
      (\p,-40) -- (\p,-32)
      (\p,32)  -- (\p,40)
      (-40,\p) -- (-32,\p)
      (32,\p)  -- (40,\p);
  }
  \draw[draw=figDarkTeal,fill=white,line width=1.5bp]
    (-32,-32) rectangle (32,32);
  \fill[figDarkTeal] (-25,-25) circle[radius=1.7bp];
  \node[devicelabel,text=figDarkTeal] at (0,0) {CPU};
\end{scope}

\draw[draw=figTeal, line width=1.8bp, rounded corners=6bp,
      -{Triangle[length=10bp,width=9bp]}, shorten >=1bp]
  (81.9,144.1) |- (165.7,186.95);

\draw[flow,dash pattern=on 2.6bp off 3bp]
  (273.0,186.7) -- (455.3,186.7);
\node[anchor=base west] at (285.0,168.7)
  {$X_1,\,X_2,\,X_3,\,\ldots X_t,\,\ldots$};
\draw[outline,fill=qnt1]   (300.5,186.8) circle[radius=6.2bp];
\draw[outline,fill=qnt2]  (327.5,186.8) circle[radius=6.2bp];
\draw[outline,fill=qnt3] (354.5,186.8) circle[radius=6.2bp];
\draw[draw=figSampleEdge,line width=1.2bp,fill=qnt4]
  (405.8,186.8) circle[radius=6.2bp];

\draw[flow] (504.3,140.1) -- (504.3,102.0);
\draw[outline,fill=white]
  (438.6,78.1) -- (504.3,57.9) -- (570.3,78.1)
  -- (504.3,98.3) -- cycle;
\node[anchor=base] at (507.0,83.6) {$\lvert C_t\rvert\leq 2\epsilon?$};
\draw[flow] (570.3,78.1) -- (645.2,78.1);
\node[anchor=base west,text=figDarkTeal] at (584.8,67.4) {Yes};
\draw[flow] (504.3,57.1) -- (504.3,26.4)
  -- (217.7,26.4) -- (217.7,139.0);
\node[anchor=base west,text=figDarkTeal] at (471.8,50.2) {No};

\shade[left color=white,right color=figMint,shading angle=45]
  (647.0,35.8) rectangle (771.0,108.4);
\draw[outline] (647.0,35.8) rectangle (771.0,108.4);
\node[anchor=center,align=center,text=black,
      font=\sffamily\fontsize{18bp}{22bp}\selectfont]
  at (709.0,72.1) {%
    \textcolor{figDarkTeal}{\textbf{HALT}}\\[5bp]
    $\hat{\mu}_T=\operatorname{mid}(C_T)$%
  };

\draw[draw=figGray,line width=1.5bp] (528.75,154.95) -- (586.4,118.6);
\draw[draw=figGray,line width=1.5bp] (528.75,218.95) -- (576.6,314);
\draw[draw=figGray,line width=1.5bp,rounded corners=24bp,fill=white]
  (573.4,116.2) rectangle (958.4,325);

\begin{scope}[shift={(588.9,126)},
  cell/.style={anchor=base west,inner sep=0pt,
               font=\sffamily\fontsize{12bp}{14bp}\selectfont},
  heading/.style={cell,font=\sffamily\bfseries\fontsize{12bp}{14bp}\selectfont},
  source/.style={cell,font=\sffamily}]
  \node[cell,font=\sffamily\bfseries\fontsize{15bp}{18bp}\selectfont]
    at (0,12) {Stopping rules};
  \node[cell,anchor=base east] at (354,12)
    {$C_t^{\mathrm{ratio}}\subseteq
      \textcolor{figLog}{C_t^{\mathrm{log}}}\subseteq
      \textcolor{figEB}{C_t^{\mathrm{EB}}}$};

  \node[heading] at (0,34) {Plug-in confidence};
  \node[heading] at (0,48) {sequences};
  \node[heading] at (109,34) {Default plug-in};
  \node[heading] at (226,34) {Fixed-accuracy plug-in};
  \node[source] at (109,48) {Eq.~\eqref{eqn:predictable-plugin}};
  \node[source] at (226,48) {Eq.~\eqref{eqn:epsilon-dependent-plugin}};
  \draw[line width=.4bp] (0,55) -- (354,55);

  \node[cell] at (0,71) {$C_t^{\mathrm{ratio}}$};
  \node[cell] at (109,71) {Ratio Default};
  \node[cell] at (226,71) {Ratio Accuracy};
  \node[source] at (109,85) {Thm.~\ref{thm:betting}};

  \node[cell,text=figLog] at (0,104) {$C_t^{\mathrm{log}}$};
  \node[cell] at (109,104) {Log Default};
  \node[cell] at (226,104) {Log Accuracy};
  \node[source] at (109,118) {Thm.~\ref{thm:eb-plugin-tight}};

  \node[cell,text=figEB] at (0,137) {$C_t^{\mathrm{EB}}$};
  \node[cell] at (109,137) {EB Default};
  \node[cell] at (226,137) {EB Accuracy};
  \node[source] at (109,151) {Ref.~\cite{waudbysmith2022estimatingmeans}};
  \draw[line width=.4bp] (0,159) -- (354,159);

  \node[heading] at (0,176) {Union Bound CS};
  \node[cell] at (109,176)
    {EB Union, EBG Union\quad{Refs.~\cite{mnih2008efficient,mnih2008empirical,kliesch2025reducing}}};
\end{scope}

\end{scope}
\end{tikzpicture}
\endgroup}
    \includegraphics[width=\linewidth]{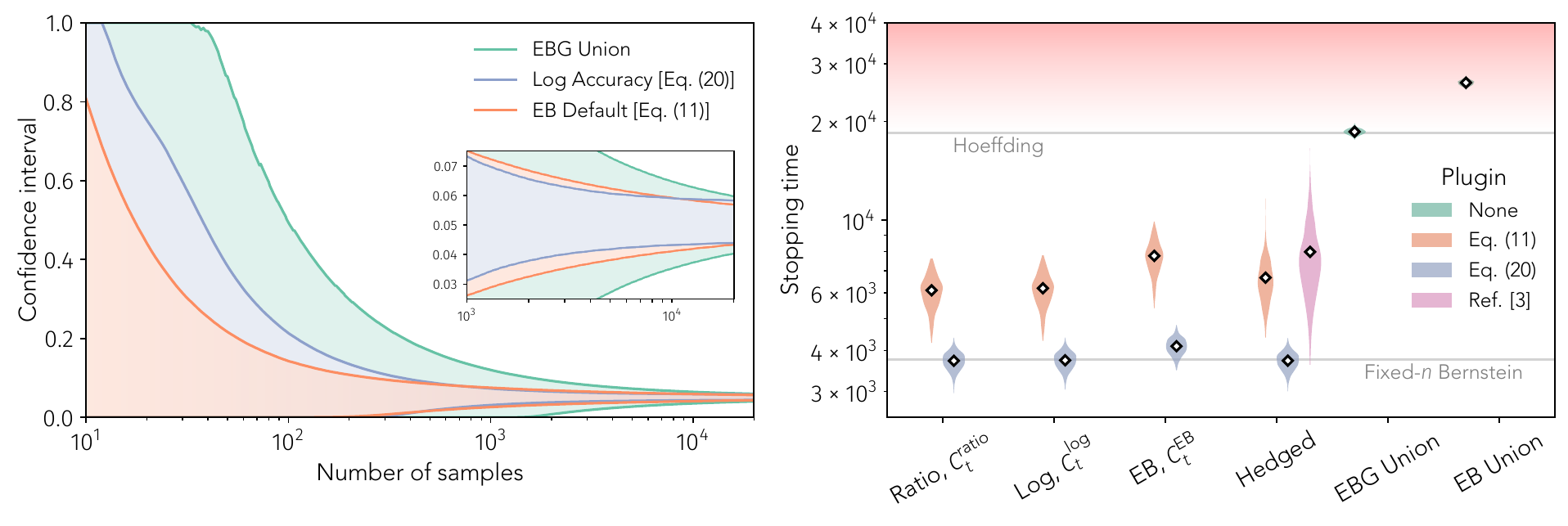}%
    \caption{\textbf{Top}: Overview of early stopping rules used in this work. \textbf{Left}: Comparison of different confidence sequence constructions applied to iid Bernoulli-distributed random variables $X_t$ with bias $p=0.05$.
    We plot the endpoints of the confidence sequences associated with \emph{EBG Union}, and with $\smash{C^{\text{EB}}_t}$, $\smash{C^{\log}_t}$ using both the general purpose plugin~\eqref{eqn:predictable-plugin} for the former and the $\epsilon$-targeted plugin~\eqref{eqn:epsilon-dependent-plugin} for the latter, averaged over 400 independent trials with $\delta=5\%$. \textbf{Right}: Comparison of the stopping times of different confidence sequence constructions and choices of predictable plugin. For each construction, we run the rule with different choices of predictable plugin (if applicable). The accuracy-targeted plugin Eq.~\eqref{eqn:epsilon-dependent-plugin} typically leads to shorter stopping times compared to the general-purpose plugin Eq.~\eqref{eqn:predictable-plugin}. Plugin-based methods outperform the nonadaptive (Hoeffding) result, and using the accuracy-targeted plugin leads to stopping times comparable to the number of samples that would be requested by Bernstein's inequality, for which the exact variance must be known (``fixed-$n$ Bernstein''), allowing Eq.~\eqref{eqn:bernstein-eliminated} to be inverted. All stopping rules were applied to iid Bernoulli-distributed random variables $X_t$ with bias $p=0.05$ and stopping rules use $\epsilon=0.01$ and $\delta = 5\%$.}
    \label{fig:rule-comparison}
    \makeatletter
    \def\@currentlabel{\thefigure{(a)}}\label{fig:CS-comparison}
    \def\@currentlabel{\thefigure{(b)}}\label{fig:stopping-time-comparison}
    \makeatother
\end{figure*}

Let $(X_t)_{t\geq 1}$ be an infinite stream of iid random variables with each $X_t \in \mathcal{X} \subset \Reals$ with mean $\mu$ (the assumption of iid random variables will be dropped later).
The data $(X_1, X_2, \dots)$ are observed {sequentially}, with each $X_i$ being drawn from some distribution $P$ on $\mathcal{X}$.
Our goal will be to construct estimators for $\mu$ satisfying frequentist accuracy guarantees, given some prespecified accuracy, using the smallest possible number of samples, and an overview of the rules we will introduce in this section are illustrated in Fig.~\ref{fig:rule-comparison}. First, however, we discuss the simpler problem of constructing tighter nonasymptotic confidence intervals (CIs) given a \emph{prespecified} number of samples $n$, and explain how variance information can be incorporated, even if it is not known \emph{a priori}.

\subsection{Concentration inequalities and confidence intervals}
\label{sec:concentration-inequalities}

For bounded random variables, it is common to employ Hoeffding's inequality~\cite{hoeffding1963probability} to obtain a CI. Let $X_i \in \calX$ satisfy $a \leq X_i \leq b$ almost surely with $b - a = R$ the range, and let $\hat{\mu}_n$ be the empirical mean based on $n$ samples, $n\hat{\mu}_n = \sum_{i=1}^n X_i$. Hoeffding's inequality can be written 
\begin{equation}
	\Pr\left(
    \abs*{\hat{\mu}_n - \mu} \leq \frac{R}{2} \sqrt{\frac{2\log(2/\delta)}{n}} 
    \right)
    \geq 
    1-\delta
	.
	\label{eqn:hoeffding-eliminated}
\end{equation}
Note that Eq.~\eqref{eqn:hoeffding-eliminated} only takes into account the range $R$ of the random variable. When the standard deviation $\sigma$ of the distribution $P$ is small compared to the range, the bound~\eqref{eqn:hoeffding-eliminated} can be loose, and it is beneficial to make use of inequalities that include variance information. An alternative is \emph{Bernstein's inequality}:
\begin{equation}
    \Pr\left(
        \abs*{\hat{\mu}_n - \mu} \leq 
	   \sigma \sqrt{\frac{2\log(2/\delta)}{n}} + \frac{R \log(2/\delta)}{3n}
    \right)
    \geq
    1-\delta
	.
	\label{eqn:bernstein-eliminated}
\end{equation}
Now, if $\sigma \ll R/2$, the leading behavior of Eq.~\eqref{eqn:bernstein-eliminated} for large $n$ is smaller than Eq.~\eqref{eqn:hoeffding-eliminated}, leading to a tighter CI. However, the true variance $\sigma^2$ is often \emph{a priori} unknown,
especially in settings relevant to large-scale quantum experiments, where its evaluation is computationally intractable.
Consequently, Eq.~\eqref{eqn:bernstein-eliminated} is not useful in situations where only sample access is provided to the distribution $P$. This is ameliorated by \emph{empirical Bernstein inequalities}~\cite{audibert2007tuning, maurer2009empiricalbernsteinboundssample, Audibert2009explorationexploitationtradeoff}, 
which, instead of the unknown variance, use the \emph{empirical} variance $\hat{\sigma}_n$
constructed from the observed data, at the expense of larger constants.
For example, the bound of Audibert \emph{et al.}~\cite{audibert2007tuning} (see also Refs.~\cite{maurer2009empiricalbernsteinboundssample,balsubramani2016sequential}) gives
\begin{equation}
    \Pr\left(
        \abs{\hat{\mu}_n - \mu} \leq \hat{\sigma}_n \sqrt{\frac{2\log(3/\delta)}{n}} + \frac{3R \log(3/\delta)}{n}
    \right)
    \geq
    1-\delta,
    \label{eqn:empirical-eliminated}
\end{equation}
where the empirical variance is $\hat{\sigma}_n^2 = \sum_{i=1}^n (X_i - \hat{\mu}_n)^2/n$, which has the same form as~\eqref{eqn:bernstein-eliminated} up to modified constants.

\subsection{Confidence sequences and anytime-valid inference}

\subsubsection{Stopping rules}

Given a number of samples $n$ that is specified in advance, and assuming $P$ is \emph{a priori} unknown, either Eq.~\eqref{eqn:hoeffding-eliminated} or \eqref{eqn:empirical-eliminated} can be used to produce a confidence interval, for example. However, we would like to be able to choose the number of samples in a way that \emph{adapts} to the data that have been observed, given some prespecified accuracy $\epsilon$, thereby avoiding unnecessary collection of data in low-variance settings. However, as discussed in Sec.~\ref{sec:anytime-valid-intro}, looking at the observed data to determine how many samples to take in, e.g., Eq.~\eqref{eqn:empirical-eliminated} invalidates the associated statistical analysis since the number of samples $n$ becomes data dependent. The following discussion avoids this problem by making use of anytime-valid inference and \emph{confidence sequences}, which allow for the construction of confidence intervals that are valid at arbitrary, data-dependent stopping times.

In what follows, we assume that $\mu = \expect(X_t)$ is fixed for all $t$ and seek $(\epsilon, \delta)$-estimates of $\mu$, where $\epsilon$ denotes the desired accuracy, and $\delta$ is the maximum tolerable probability of failure.
\begin{Def}
An estimator $\hat{\mu}$ is an \emph{absolute $(\epsilon, \delta)$-estimate} of $\mu$ if it satisfies $\Pr(\abs{\hat{\mu}-\mu} > \epsilon) \leq \delta$. It is a \emph{relative $(\epsilon, \delta)$-estimate} of $\mu$ if it satisfies $\Pr(\abs{\hat{\mu}-\mu} > \epsilon \abs{\mu} ) \leq \delta$.
\end{Def}
To construct such $(\epsilon, \delta)$-estimates, we consider data-dependent stopping rules that adapt to low-variance estimators.
\begin{Def}[Stopping rule]
    An algorithm is a \emph{stopping rule} if at time $t$ it obtains the sample $X_t$ and decides whether to stop or continue sampling based on past observations, $\{ X_1, X_2, X_3, \dots, X_t \}$ made at times $\leq t$. An $(\epsilon, \delta)$-stopping rule returns an $(\epsilon, \delta)$-estimate of $\mu = \expect(X_1)$.
\end{Def}

We say that a stopping rule is \emph{adaptive} if the decision to continue sampling depends nontrivially on past observations.
Hoeffding's inequality can be used to construct a trivial, \emph{nonadaptive} stopping rule. Setting $\abs{\hat{\mu}_n - \mu} \leq \epsilon$ in Eq.~\eqref{eqn:hoeffding-eliminated}, we are required to collect at least
\begin{equation}
    n = \left\lceil \frac{R^2}{ 2\epsilon^2 } \log(2/\delta) \right\rceil
    \eqcolon T_\text{H}(\epsilon, \delta)
    \label{eqn:hoeffding-samples}
\end{equation}
samples for the procedure to return an $(\epsilon, \delta)$-estimate. Analogously to Eq.~\eqref{eqn:hoeffding-eliminated}, since $T_\text{H}(\epsilon, \delta)$ depends only on the range $R$, the number of samples requested by the nonadaptive algorithm represents a worst-case result and can be excessive when working with low-variance estimators. 
Despite this, Eq.~\eqref{eqn:hoeffding-samples} is frequently used in quantum algorithms to guarantee a particular target accuracy so we use it as a point of reference in subsequent sections.

\subsubsection{Building stopping rules from confidence sequences}

The key object allowing for the construction of adaptive stopping rules is a \emph{time-uniform confidence sequence}~\cite{darling1967confidence}, also known as repeated confidence intervals~\cite{jennison1984repeated,jennison1989interim}, always-valid confidence intervals~\cite{johari2019validinference}, or anytime confidence intervals~\cite{jamieson2018bandit}. We briefly review their definition and the construction of empirical Bernstein CSs based on both union bound stitching and martingale-based methods~\cite{waudbysmith2022estimatingmeans}.
Consider a stream of variables $(X_t)_{t \geq 1}$ with each $X_t \in [a, b] \subset \mathbb{R}$ distributed according to some distribution $P$ on $[a, b]^{\mathbb{N}}$ with common conditional mean $\mu$, i.e., $\expect_P(X_t | X_1, \dots, X_{t-1}) = \mu$. This includes the iid distributions considered previously as a special case, but also includes more general distributions that depend on the history of observed data.

\begin{Def}[Confidence sequence]
    For a given $\delta \in (0, 1)$, a \emph{$(1-\delta)$-confidence sequence (CS)} for $\mu \in \mathbb{R}$ is a sequence of intervals
    $(C_t)_{t \geq 1}$, with each $C_t \subset \Reals$, satisfying
    \begin{equation}
        \sup_P \Pr ( \exists t \geq 1 : \mu \notin C_t ) \leq \delta
        .
        \label{eqn:CS-definition}
    \end{equation}
    Equivalently, by negation, $\Pr ( \forall t \geq 1 : \mu \in C_t ) \geq 1-\delta$ for any distribution $P$.
\end{Def}
Unlike CIs, Eq.~\eqref{eqn:CS-definition} holds uniformly over all integer times $t \geq 1$. Indeed, CSs can be defined as CIs that are valid at arbitrary stopping times $T$, i.e., $\Pr(\mu \in C_T) \geq 1-\delta$ for any stopping time $T$~\cite{Howard_2021}.

Given such a $(1-\delta)$-CS, it is straightforward to construct both absolute and relative $(\epsilon, \delta)$-estimates for $\mu$. Suppose that we terminate data collection when $\abs{C_t} \leq 2\epsilon$. The first such $t \in \mathbb{N}$ for which this inequality is satisfied defines the stopping time $T$. The estimator $\hat{\mu}_T$ will be given by the midpoint of $C_T$, the confidence interval at the stopping time $T$. If $\mu\in C_T$ then $\abs{\hat{\mu}_T - \mu} \leq \epsilon$ and thus a lower bound on the law of total probability gives
\begin{align}
    \Pr(\abs{\hat{\mu}_T -\mu} \leq \epsilon) &\geq \Pr(\abs{\hat{\mu}_T -\mu} \leq \epsilon \mid \mu \in C_T ) \Pr(\mu \in C_T) \nonumber  \\ 
    &\geq 1-\delta ,
\end{align}
since $\Pr(\mu \in C_T) \geq \Pr ( \forall t \geq 1 : \mu \in C_t ) \geq 1-\delta$ using the definition of $(C_t)_{t \geq 1}$ in Eq.~\eqref{eqn:CS-definition}.
By an analogous argument, a relative $(\epsilon, \delta)$-estimate is returned if the stopping condition is replaced by the inequality $\abs{C_t} \leq 2\epsilon \abs{\hat{\mu}_t} / (1+\epsilon)$, where the $1+\epsilon$ denominator accounts for the use of the midpoint estimator $\hat{\mu}_t$ (as opposed to $\mu$) in the stopping condition.

\subsubsection{Constructing confidence sequences with union bounds}
\label{sec:union-bounds}

It is possible to turn the pointwise-valid empirical Bernstein inequality~\eqref{eqn:empirical-eliminated} into one that is valid uniformly over time by dividing up the failure probability $\delta$ over time into a sequence $(\delta_t)_{t \geq 1}$ obeying $\sum_{t \geq 1} \delta_t \leq \delta$ and using a union bound to control the total failure probability of the stopping rule. While this technique does give rise to data-dependent, variance-aware stopping rules~\cite{mnih2008efficient}, the resulting CS is not as tight as the one that will be introduced in Sec.~\ref{sec:stopping-rules} (over a broad, nonasymptotic regime), which we use thereafter. We introduce these union-bound-based stopping rules due to the simplicity of their construction and as a point of reference, since related concepts have been used in prior work~\cite{kliesch2025reducing}.

In particular, consider the choice $\delta_t = d/t^p$ for some $p \in \mathbb{R}$ satisfying $p > 1$. The constant $d$ is chosen to normalize the sum such that $\sum_{t \geq 1} \delta_t \leq \delta$, e.g., $d = \delta/\zeta(p)$, where $\zeta(x)$ is the Riemann zeta function. 
Using the empirical Bernstein inequality~\eqref{eqn:empirical-eliminated} with $\delta_t$ in place of $\delta$, the sequence of failure probabilities $(\delta_t)_{t \geq 1}$ defines a data-dependent sequence of intervals $(C_t)_{t \geq 1}$. By a union bound, the probability that none of the confidence intervals fail is at least $1-\delta$.
{The arguments given in Ref.~\cite{mnih2008efficient} can be adapted to show that} the expected stopping time $T$ obeys
\begin{equation}
    \expect[T] \leq C \max\left( \frac{\sigma^2}{\epsilon^2}, \frac{R}{\epsilon} \right) \left[ \log \frac{R}{\epsilon} + \log\frac{2}{\delta} \right] ,
\end{equation}
for some constant $C$ independent of $\epsilon$. An improved version of this construction is described in Refs.~\cite{mnih2008efficient,mnih2008empirical}. Rather than performing the union bound over all times $t \geq 1$, the set $\{ t \mid t \geq 1 \}$ is partitioned into geometrically spaced intervals (or \emph{epochs}~\cite{Howard_2021}) satisfying $ \lfloor \beta^k \rfloor < t \leq \lceil \beta^{k+1} \rceil$ given some $\beta \in \Reals$ satisfying $\beta > 1$ and $k \in \mathbb{N}$.
The failure probability \emph{within} a particular interval is controlled by a martingale-based empirical Bernstein inequality~\cite{Audibert2009explorationexploitationtradeoff}, whereas the probability of failure between different epochs is controlled by a union bound. This permits stopping at any time without needing to perform a union bound over all $t$. The expected stopping time of this geometric sampling approach obeys~\cite{mnih2008efficient,mnih2008empirical} 
\begin{equation}
    \expect[T] \leq C' \max\left( \frac{\sigma^2}{\epsilon^2}, \frac{R}{\epsilon} \right) \left[ \log\log \frac{R}{\epsilon} + \log\frac{3}{\delta} \right]
    \label{eqn:EBG-stopping-time}
\end{equation}
for some different constant $C'$ also independent of $\epsilon$. Analogous results can be derived for relative $(\epsilon, \delta)$-estimates~\cite{mnih2008efficient,mnih2008empirical}. We refer to the stopping rule with (without) geometric sampling as \emph{EBG Union} (\emph{EB Union}). While \emph{EBG Union} exhibits appealing scaling with $\epsilon$, the stopping rule introduced in the next section exhibits better performance on the finite problem sizes relevant to near-term quantum algorithms, as quantified in Sec.~\ref{sec:energy-estimation}--\ref{sec:dynamics}.

\subsection{Confidence sequences from Ville's inequality}
\label{sec:stopping-rules}

\subsubsection{Empirical-Bernstein-inspired confidence sequences}

The stopping rules that we consider in this section are built upon the confidence sequences derived in Ref.~\cite{waudbysmith2022estimatingmeans}, which, rather than employing a union bound over discrete times, control the failure probability using Ville's inequality for supermartingales.
While we focus on stopping rules that assume bounded random variables, this is not a fundamental limitation since one can employ stopping rules based on CSs that use different assumptions tailored to the problem at hand, e.g., assuming sub-Gaussianity~\cite{Howard_2021}.
For heavy-tailed distributions, where the sample mean is not well-behaved, there exist generalizations that involve alternative estimators~\cite{Wang2023heavytailed,chugg2025confidencespheresmeans}.
That being said, as we show in Secs.~\ref{sec:energy-estimation}--\ref{sec:dynamics}, bounded random variables are relevant to many quantum estimation tasks.

In the following we restrict to observations to the interval $X_t \in [0, 1]$ without loss of generality since observations $Y_t \in [a, b]$ with $b-a = R$ can always be transformed via rescaling and shifting to $X_t = (Y_t-a) / R \in [0, 1]$. 

\begin{theorem}[Waudby-Smith \emph{et al}.~\cite{waudbysmith2022estimatingmeans}, Theorem 2]
    \label{thm:eb-plugin}
    Suppose $(X_t)_{t \geq 1} \sim P$ for some distribution $P$ on the interval $[0, 1]^{\infty}$ with conditional mean $\mu$.
    Let $v_i \coloneq (X_i - u_{i-1})^2$ with $u_0 = 0$, and define the function $\psi(\lambda) \coloneqq -\log(1-\lambda)-\lambda$.
    For any $(0, 1)$-valued predictable $(\lambda_t)_{t \geq 1}$ and any adapted $(u_t)_{t \geq 1}$,
    \begin{equation}
        C^\text{EB}_t = \left(
            \frac{\sum_{i=1}^t \lambda_i X_i}{\sum_{i=1}^t \lambda_i} \pm \frac{\log(2/\delta) + \sum_{i=1}^t v_i \psi(\lambda_i) }{\sum_{i=1}^t \lambda_i}
        \right)
        \label{eqn:eb-plugin}
    \end{equation}
    forms a $(1-\delta)$-CS for $\mu$, as does its running intersection, $\bigcap_{i \leq t} C^{\text{EB}}_i$, where $(a \pm b)$ is shorthand for $( a - b,  a + b)$.
\end{theorem}

In addition to Ville's inequality, the proof of Theorem~\ref{thm:eb-plugin} relies on a union bound for the upper and lower limits (see Appendix~\ref{sec:time-varying-mean}). A sequence $(\lambda_t)_{t \geq 1}$ is predictable if $\lambda_t$ depends only on prior data $(X_1, \dots, X_{t-1})$ and is adapted if it also depends on $X_t$.
Since Theorem~\ref{thm:eb-plugin} is valid for \emph{any} $(0, 1)$-valued predictable $(\lambda_t)_{t \geq 1}$ and any adapted $(u_t)_{t \geq 1}$, we must discuss how they should be chosen. If $\lambda_t$ decays with time asymptotically, we can expand $\psi(\lambda) = \lambda^2/2 + O(\lambda^3)$ for small $\lambda$ at late times. We then define $A(t)$, $B(t)$ corresponding to the two terms that comprise the width of Eq.~\eqref{eqn:eb-plugin}:
\begin{equation}
    A(t) \coloneqq \frac{1}{\int_1^t ds \lambda(s)}, \qquad B(t) \coloneqq \frac{\int_1^t ds \lambda(s)^2}{\int_1^t ds \lambda(s)}
    .
    \label{eqn:approximate-width-scaling}
\end{equation}
To obtain the shortest stopping times, both terms should decay as fast as possible.
Considering a power-law-decaying predictable of the form $\lambda(t) \sim t^{-a}$ with $0 < a < 1/2$, we obtain $A(t) \sim t^{a-1}$ and $B(t) \sim t^{-a}$.
Equating these two functions would suggest that $a=1/2$ is optimal, meaning that logarithmic factors must be considered more carefully.
In practice, the choice $\lambda(t) \asymp [t \log(t)]^{-1/2}$ performs best on the finite-sized problems we study in this paper, even though the \emph{asymptotic} width of the interval is not optimal. 
For example, choosing $\lambda(t) \asymp [t \log(t) \log\log(t)]^{-1/2}$ leads to a faster {asymptotic} decay, but this comes at the cost of larger stopping times for the finite-size regime in the applications we consider.
For these reasons (up to constant shifts of the temporal arguments) the authors of Ref.~\cite{waudbysmith2022estimatingmeans} suggest using
\begin{equation}
    \lambda_t \coloneqq \min\left(  c, \, \sqrt{\frac{2\log(2/\delta)}{\hat{\sigma}^2_{t-1} (1{+}t) \log(1{+}t) }} \, \right)
    \label{eqn:predictable-plugin}
\end{equation}
for some fixed cutoff $c \in (0, 1)$ and $u_{t-1} = \hat{\mu}_{t-1}$ (i.e., the previous sample mean, which is measurable before the next observation).
In practice, we use either $c = 1/2$ or $c = 1/4$ (see below for a justification). The choice of constants in Eq.~\eqref{eqn:predictable-plugin} ensures that, in a fixed-$n$ -- as opposed to sequential -- setting, the width of the associated CI asymptotically matches Eq.~\eqref{eqn:bernstein-eliminated} almost surely. We call stopping rules associated with the confidence sequence in Theorem~\ref{thm:eb-plugin} and the general purpose predictable plugin~\eqref{eqn:predictable-plugin} \emph{EB Default}. The stopping rule can also be instantiated with different predictable plugins, which we explore later.

It should be noted that the law of the iterated logarithm (LIL) \cite{khintchine1924satz,kolmogoroff1929gesetz} provides a lower bound on the decay of the width of any $C_t$ with the number of samples, ensuring that no confidence sequence can decay faster than $[\log \log(t) /t]^{1/2}$.
It is possible to construct CSs that saturate this rate~\cite{Howard_2021}, 
but CSs that are not asymptotically optimal can nevertheless lead to fewer samples being taken in the finite-sample regime. Indeed, we take advantage of this in Sec.~\ref{sec:accuracy-dependent-plugin} to build a CS that requests fewer samples (in expectation) to produce an $(\epsilon, \delta)$-estimate at the expense of asymptotic decay of the CS width.

We also introduce a stopping rule inspired by Theorem~\ref{thm:eb-plugin} that produces a confidence sequence $C_t^{\text{log}}$ obeying $C_t^{\text{log}} \subseteq C_t^\text{EB}$, which is guaranteed to stop no later than \emph{EB Default} when using the same predictable plugin. The choice of predictable plugin $(\lambda_t)_{t \geq 1}$~\eqref{eqn:predictable-plugin} suggested by Ref.~\cite{waudbysmith2022estimatingmeans} can be used to incorporate empirical variance information.

\begin{theorem}
\label{thm:eb-plugin-tight}
Let $(X_t)_{t \geq 1} \sim P$ be as in Theorem~\ref{thm:eb-plugin} with conditional mean $\expect_P[X_t | X_1, \dots, X_{t-1}] = \mu$. Let $u_{t-1} \in [0, 1]$ and $\lambda_t \in (0, 1)$ be predictable and define $\xi_i = X_i - u_{i-1}$. For $\delta \in (0, 1)$, introduce
\begin{gather}
    A_t = \sum_{i=1}^t \lambda_i u_{i-1}, \qquad
    B_t^\pm = \sum_{i=1}^t \log(1 \pm \lambda_i \xi_i).
\end{gather}
Then, for any predictable $(u_{t-1})_{t \geq 1}$ and $(\lambda_t)_{t \geq 1}$, the intervals clipped to $[0, 1]$
\begin{equation}
     C^{\log}_t =
    \left(
        \frac{A_t + B_t^+ - \log(2/\delta)}{\sum_{i=1}^t\lambda_i},
        \frac{A_t - B_t^- + \log(2/\delta)}{\sum_{i=1}^t\lambda_i}
    \right) \cap [0, 1]
\end{equation}
form a $(1-\delta)$-CS for $\mu$.
\end{theorem}

The proof is analogous to that of Theorem~\ref{thm:eb-plugin}, but replaces certain inequalities with equalities. We call stopping rules associated with the confidence sequence in Theorem~\ref{thm:eb-plugin-tight} \emph{Log Default}. Since the intervals obey $C_t^{\text{log}} \subseteq C_t^{\text{EB}}$, the results below that bound the width $\abs*{C_t^{\text{EB}}}$ of the CS and the associated stopping time also immediately apply to the confidence sequence in Theorem~\ref{thm:eb-plugin-tight}.

\subsubsection{Confidence sequence width and stopping time}

The stopping time $T_\text{B}(\epsilon, \delta)$ that one obtains by applying the stopping rule \emph{EB Default} is itself an integer-valued random variable. Here, we obtain a tail bound for the width of the confidence interval $C^{\text{EB}}_t$ at time $t$ (which holds uniformly over time $t$), and use this to infer a high-probability upper bound on the stopping time $T_\text{B}(\epsilon, \delta)$ associated to running the algorithm with additive error $\epsilon$ and failure probability $\delta$ [permitting comparison with Eq.~\eqref{eqn:EBG-stopping-time}]. This allows us to relate $T_\text{B}(\epsilon, \delta)$ to the variance $\sigma^2$ of the distribution from which the data are drawn. We emphasize that $\sigma^2$ need not be known \emph{a priori} to run the algorithm.

Intuitively, taking $\hat{\sigma}_t \approx \sigma$, there exists a number of samples below which $\lambda_t = c$ and above which $\lambda_t$ is given by the data-dependent term in~\eqref{eqn:predictable-plugin}.
If $t$ significantly exceeds this threshold, the width of $C^{\text{EB}}_t$ is determined approximately by Eq.~\eqref{eqn:approximate-width-scaling}. Using Eq.~\eqref{eqn:predictable-plugin} and taking $\sum_i v_i \lambda_i^2 \approx \sigma^2 \sum_i \lambda_i^2$, we have 
\begin{equation}
    A(t) \sim \sigma [\log(2/\delta) \log(t)/t]^{1/2} , \:\: B(t) \sim A(t) \log\log(t) .
    \label{eqn:asymptotic-width-intuitive}
\end{equation}
Consequently, the asymptotic width of the confidence interval $C^{\text{EB}}_t$ is expected to be proportional to the standard deviation $\sigma$ of the underlying distribution at late times. 
This result is turned into a high-probability upper bound in the following Theorem.

\begin{theorem}
    Let $\abs*{C^{\text{EB}}_t}$ be the width of the interval $C^{\text{EB}}_t$ from Theorem~\ref{thm:eb-plugin} associated to random variables $(X_t)_{t \geq 1}$ on $[0, 1]^{\mathbb{N}}$ with mean $\mu$ and variance $\sigma^2 > 0$, using the predictable plugin~\eqref{eqn:predictable-plugin}.
    Introduce $x=\log(2/\delta) \geq 1$ and
    \begin{equation}
        N = \left\lceil { \frac{8x}{ c^2 \sigma^2 } } \right\rceil , \quad
        L_N(t) = \max\left\{ 0, \log \frac{\log (t{+}1)}{\log(N{+}1)} \right\}.
    \end{equation}
    Then, there exists a constant $B_c$ depending only on the chosen cutoff $c$ such that for every integer $t \geq 2$ simultaneously,
    \begin{equation}
        \frac{\abs*{C^{\text{EB}}_t}}{2}
        \leq B_c
         [1 {+} L_N(t)]
        \left\{
            \sigma\sqrt{\frac{x\log(t{+}1)}{t}}
             +\frac{x\sqrt{\log(t{+}1)}}{t}
        \right\}
        \label{eqn:width-upper-bound-simplified-main}
    \end{equation}
    with probability at least $1-5e^{-x}$.
\end{theorem}

A proof of this result can be found in Appendix~\ref{app:width-bounds}. The first term in the braces in Eq.~\eqref{eqn:width-upper-bound-simplified-main} decays more slowly with time and therefore dominates at sufficiently late times.
Hence, at times $t \geq N$, Eq.~\eqref{eqn:width-upper-bound-simplified-main} can be replaced by the simpler bound
\begin{equation}
    \frac{\abs*{C^{\text{EB}}_t}}{2} \leq D_c \sigma \sqrt{\frac{x \log{t}}{t}}
    \left[
        1 + \log\frac{\log(t{+}1)}{\log(N{+}1)}
    \right]
\end{equation}
with the same coverage guarantee, where the constant $D_c$ is given explicitly in Appendix~\ref{app:width-bounds}.
Note that this high-probability upper bound coincides with the intuitive argument~\eqref{eqn:asymptotic-width-intuitive} up to an overall constant, and that the late-time width of the confidence sequence is proportional to the standard deviation of the data.

The $c$-dependent constant $B_c$ can be minimized with respect to $c$ in order to minimize the width $\abs*{C^{\text{EB}}_t}$. While the constants in the bound~\eqref{eqn:width-upper-bound-simplified-main} are deliberately conservative and chosen primarily for simplicity, this minimization procedure nevertheless illustrates that intermediate values of $c$ are expected to be optimal. The constant $B_c$ diverges as $c \to 0^+$ and $c \to 1^-$, and is minimized at $c \approx 0.46$.

We also provide a high-probability bound on the stopping time $T_\text{B}(\epsilon, \delta)$. Using the upper bound~\eqref{eqn:width-upper-bound-simplified-main}, we can find a time at which the upper bound on the half-width falls below the desired absolute accuracy threshold $\epsilon$. This gives 
\begin{equation}
    T_\text{B}(\epsilon, \delta) \leq 
    C \Omega \log\Omega [1+\log\log\Omega]^2 ,
    \label{eqn:stopping-time-bound-main}
\end{equation}
where $\Omega = e(\sigma^2/\epsilon^2 + 1/\epsilon)\log(2/\delta)$
for some sufficiently large constant $C \geq 2$ that depends only on the cutoff $c$, which holds with probability at least $1-5\delta/2$.
For small $\epsilon$ (i.e., satisfying $\epsilon \leq \sigma^2$), this can be written $\Omega \leq 2ex\sigma^2 / \epsilon^2$, producing a stopping time that scales as $(\sigma^2/\epsilon^2)\log(2/\delta)$ up to logarithmic corrections.  Consequently, the stopping rule takes advantage of low-variance estimators. Note that, up to such logarithmic corrections, this scaling with $\sigma$, $\epsilon$, and $\delta$ is consistent with Bernstein's inequality~\eqref{eqn:bernstein-eliminated}, as well as the scaling that one obtains from inverting the LIL. The empirical performance of the stopping rule \emph{EB Default} on problems of interest will be presented in Secs.~\ref{sec:energy-estimation}--\ref{sec:dynamics}.

\subsubsection{Accuracy-dependent plugins}
\label{sec:accuracy-dependent-plugin}

The confidence sequences described above are \emph{general purpose}. While their width decays asymptotically with time as $t^{-1/2}$, up to logarithmic corrections, the CS endpoints are independent of the prescribed accuracy used in the stopping rule. However, for a fixed stopping condition targeting, e.g., a prespecified accuracy $\epsilon$, we can optimize the plugin $\lambda_t$ in order to minimize the average stopping time. For the CS in Theorem~\ref{thm:eb-plugin}, the stopping condition can be written
\begin{equation}
     \epsilon \sum_{i=1}^t \lambda_i - \sum_{i=1}^t v_i \psi(\lambda_i) \geq \log(2/\delta) .
\end{equation}
Replacing $v_i = (X_i - u_{i-1})^2$ by its (conditional) expected value and optimizing this expression with respect to the parameter $\lambda$ gives $\lambda = \epsilon / (\epsilon + \expect_{i-1}[v_i])$. This suggests constructing the confidence sequence in Theorem~\ref{thm:eb-plugin} using the choice
\begin{equation}
    \lambda_t = \min\left( c, \frac{\epsilon}{\epsilon + \hat{V}_{t-1}} \right), \quad 
    \lambda_t = \min\left( c, \frac{h_t}{h_t + \hat{V}_{t-1}} \right)
    \label{eqn:epsilon-dependent-plugin}
\end{equation}
in the absolute and relative settings respectively,
where $h_t = \epsilon \hat{\mu}_{t-1}$ is predictable, $\hat{V}_{n} = (1/4 + \hat{S}_n)/(n+1)$ is a regularized estimator for the variance with $\hat{S}_n = \sum_{i=1}^n (X_i - \hat{\mu}_n)^2$, and $c \in (0, 1)$ is a fixed cutoff. When a prespecified accuracy is being targeted, the choice~\eqref{eqn:epsilon-dependent-plugin} can lead to additional reductions in the number of samples required to achieve accuracy $\epsilon$, as illustrated schematically in Fig.~\ref{fig:CS-comparison} and quantified in Fig.~\ref{fig:stopping-time-comparison}. However, the CS no longer decays asymptotically with time, and so is unable to target accuracies smaller than $\epsilon$ effectively.
We call stopping rules that use these accuracy-dependent plugins \emph{EB Accuracy} [when applying Theorem~\ref{thm:eb-plugin}] and \emph{Log Accuracy} [when applying Theorem~\ref{thm:eb-plugin-tight}].

We also obtain a high-probability bound on the stopping time $T_\text{B}(\epsilon, \delta)$ in Appendix~\ref{app:accuracy-targeted-proof}. 
For the cutoff $c=1/2$, to obtain an absolute $(\epsilon, \delta)$-estimate
\begin{equation}
    T_\text{B}(\epsilon, \delta) \leq 
    C' \max\left( \frac{\sigma^2}{\epsilon^2}, \frac{R}{\epsilon} \right)
    \log\frac{2}{\delta} ,
    \label{eqn:log-stopping-time-bound-main}
\end{equation}
for some sufficiently large universal, numerical constant $C'$, with probability at least $1-5
\delta/2$. When instead running the stopping rule to obtain a relative $(\epsilon, \delta)$-estimate, the stopping time instead satisfies
\begin{equation}
    T_\text{B}(\epsilon, \delta) \leq 
    C'' \max\left( \frac{\sigma^2}{\epsilon^2\mu^2}, \frac{R}{\epsilon\mu} \right)
    \log\frac{2}{\delta} ,
\end{equation}
for $\epsilon \leq 1/16$ with probability at least $1-3\delta$.
These results improve the asymptotic scaling as $\epsilon \to 0$ with respect to Eqs.~\eqref{eqn:EBG-stopping-time} and \eqref{eqn:stopping-time-bound-main} by removing all logarithmic-in-$\epsilon$ dependence at the cost of asymptotic decay of CS width. Indeed, these results recover theoretically optimal scaling in both the absolute~\cite{canetti1995lower} and relative~\cite{dagum2000optimal} settings. In addition to optimal scaling, the constants lead to good empirical performance: As shown in Fig.~\ref{fig:stopping-time-comparison}, the expected stopping time can even match the preallocation of shots that would have been requested if using Bernstein's inequality~\eqref{eqn:bernstein-eliminated}. Note that such preallocation is not possible in realistic scenarios where the exact variance is unknown.

\subsubsection{Composite stopping rules and practical considerations}

In settings where the standard deviation is comparable to the range of the observable, it may be the case that an adaptive stopping rule would request more samples than the nonadaptive Hoeffding bound~\eqref{eqn:hoeffding-samples} with the same $(\epsilon, \delta)$. In this case, given some mixing parameter $\eta \in (0, 1)$, one may employ a \emph{mixture stopping rule}~\cite{mnih2008efficient}
\begin{equation}
    T_\text{M}(\epsilon, \delta) = \min[T_\text{B}(\epsilon, (1-\eta) \delta), T_\text{H}(\epsilon, \eta\delta) ]
    ,
    \label{eqn:mixture-rule-samples}
\end{equation}
whose failure probability is at most $\delta$ by a union bound. At the cost of using a smaller $\delta$, and thus a larger $T_\text{B}$, the mixture stopping rule will never request more than $T_\text{H}(\epsilon, \eta\delta)$ samples.
Even in low-variance settings, it may be desirable for the possible number of samples to be bounded from above. In this case, one should use the mixture rule Eq.~\eqref{eqn:mixture-rule-samples} to implement this upper limit while still returning a valid $(\epsilon, \delta)$-estimate. Otherwise, the failure probability may exceed $\delta$.

When the conditional mean $\expect_P(X_t | X_1, \dots, X_{t-1})$ does not drift with time, taking the running intersection $\bigcap_{i \leq t} C_i$ (which is never larger than $C_t$) can lead to tighter CSs, and thus earlier stopping times.
However, if the conditional means are capable of drifting, it becomes possible for $\bigcap_{i \leq t} C_i$ to evaluate to the empty set. When the existence of a common conditional mean is \emph{not} assumed, we can extend Theorem~\ref{thm:eb-plugin} to a $(1-\delta)$-CS for the deviation of the sample sum from its estimand at time $t$.

\begin{proposition}
    \label{prop:time-varying-mean}
    Removing the assumption of a common conditional mean, the sequence of intervals $(C^{\text{EB}}_t)_{t \geq 1}$ from Theorem~\ref{thm:eb-plugin} remains a valid $(1-\delta)$-CS for the estimand 
    \begin{equation}
        \bar{\mu}_t = \frac{\sum_{i=1}^t \lambda_i \mu_i}{\sum_{i=1}^t \lambda_i}
        ,
    \end{equation}
    where $\mu_t \coloneqq \expect_P( X_t \vert X_1, \dots, X_{t-1} )$ is the conditional expectation value of $X_t$. Explicitly,
    \begin{equation}
        \Pr ( \exists t \geq 1 : \bar{\mu}_t \notin C^{\text{EB}}_t ) \leq \delta 
        .
    \end{equation}
    The running intersection $\bigcap_{i \leq t} C_i$ does not necessarily form a valid $(1-\delta)$-CS for $\bar{\mu}_t$.
\end{proposition}

A proof can be found in Appendix~\ref{sec:time-varying-mean}.
Therefore, in settings where invariance of the conditional mean $\mu_t$ is not guaranteed, it is beneficial to work with the sequence $(C^{\text{EB}}_t)_{t \geq 1}$, not its running intersection. The former still has a meaningful interpretation, even if this comes at the expense of wider confidence intervals at any fixed time. 

\begin{figure*}[t]
    \centering
    \includegraphics[width=\linewidth]{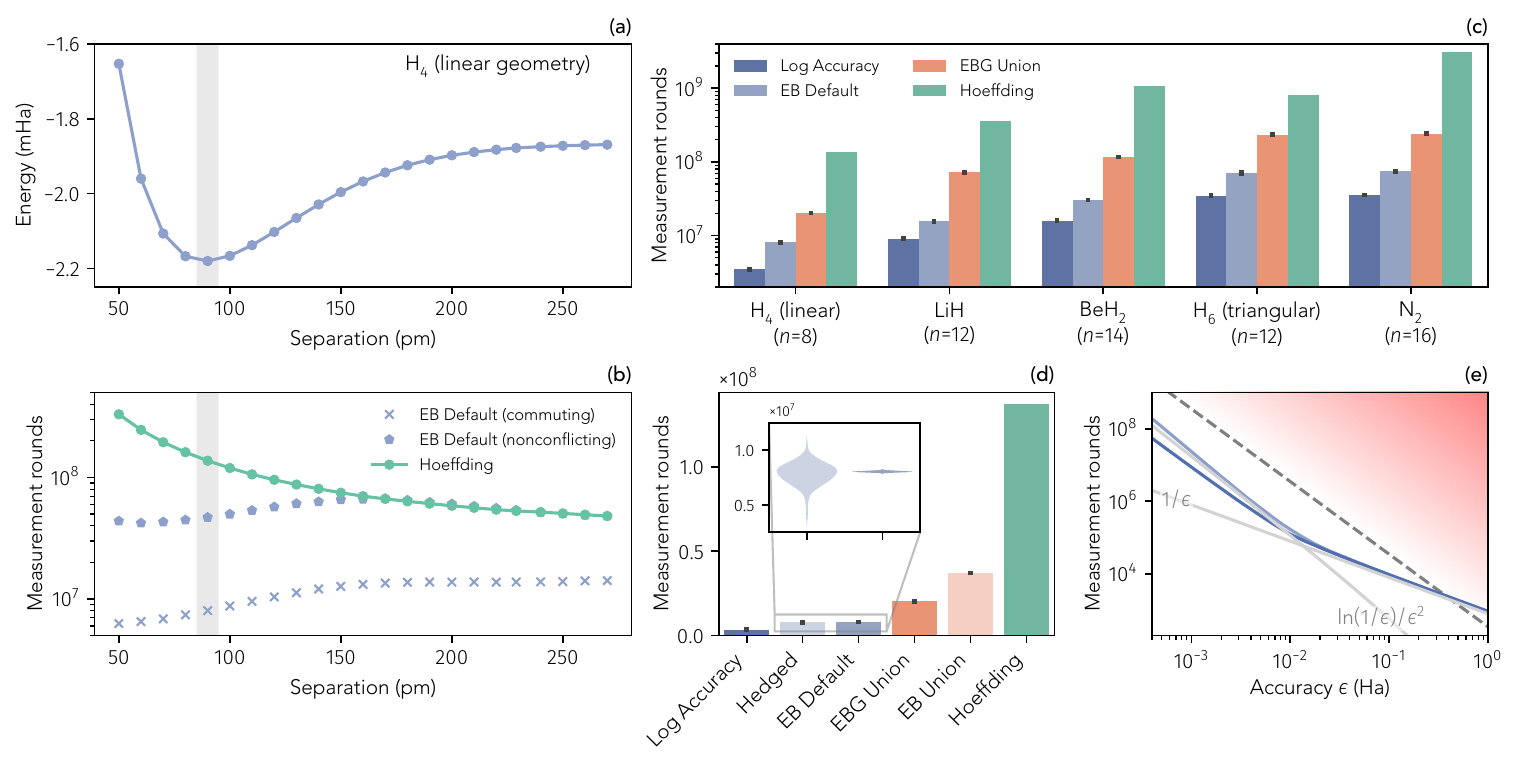}
    \caption{%
    Performance of stopping rules derived from confidence sequences applied to energy estimation via Pauli averaging.
    (a)~Binding curve for H${}_4$ in the linear geometry.
    (b)~Performance of different grouping strategies as a function of bond length. The equilibrium bond length, used in panels (c), (d), and (e), is illustrated by the gray shaded region.
    (c)~Performance of \emph{Log Accuracy} (Theorem~\ref{thm:eb-plugin-tight}), \emph{EB Default} (Theorem~\ref{thm:eb-plugin}), \emph{EBG Union}, and Hoeffding stopping rules on different molecules, using their equilibrium bond lengths. The rule \emph{Log Accuracy} uses the accuracy-targeted plugin~\eqref{eqn:epsilon-dependent-plugin} while \emph{EB Default} uses Eq.~\eqref{eqn:predictable-plugin}.
    $n$ denotes the number of qubits. 
    (d)~Comparison of different stopping rules. The stopping rules are applied to H${}_4$ at \qty{90}{\pico\meter}. The inset shows the empirical distribution of stopping times.
    (e)~Dependence of the stopping time on the target accuracy. The gray lines illustrate the expected scaling motivated by Eq.~\eqref{eqn:stopping-time-bound-main}, and the dashed gray line is equal to the Hoeffding result~\eqref{eqn:hoeffding-importance-sampling}. Using the accuracy-targeted plugin~\eqref{eqn:epsilon-dependent-plugin} removes the logarithmic-in-$\epsilon$ factors. 
    All Hamiltonians were generated using {PySCF}~\cite{PySCF_2017} with basis STO-3G using a Jordan-Wigner fermion-to-qubit mapping. Apart from panels (a) and (e) the additive error $\epsilon$ is set to be equal to chemical accuracy.}
    \label{fig:energy_estimation}
    \makeatletter
    \def\@currentlabel{\thefigure(a)}\label{fig:energy_estimation:binding}
    \def\@currentlabel{\thefigure(b)}\label{fig:energy_estimation:grouping}
    \def\@currentlabel{\thefigure(c)}\label{fig:energy_estimation:molecules}
    \def\@currentlabel{\thefigure(d)}\label{fig:energy_estimation:rules}
    \def\@currentlabel{\thefigure(e)}\label{fig:energy_estimation:accuracy}
    \makeatother
\end{figure*}

\subsubsection{Betting-inspired methods}

Finally, we discuss the use of CSs beyond the construction in Theorem~\ref{thm:eb-plugin}. Waudby-Smith \emph{et al.}~\cite{waudbysmith2022estimatingmeans} also build CSs using a connection to betting, which can result in lower CI widths. We use their ``hedged capital'' construction as a further point of comparison in Sec.~\ref{sec:energy-estimation}. Empirically, we show that while the CI widths from Ref.~\cite{waudbysmith2022estimatingmeans} are comparable or lower on average than $C_t^{\text{EB}}$, leading to lower \emph{average} stopping times $T$, this may come at the expense of increased variance of the stopping time. Consequently, we also introduce a modified interval, $C_t^{\text{ratio}}$, which obeys the containment $C_t^{\text{ratio}} \subseteq C_t^{\text{log}} \subseteq C_t^{\text{EB}}$ (and thus leads to stopping rules that are guaranteed to stop no later than rules built from $C_t^{\text{log}}$ or $C_t^{\text{EB}}$) and which exhibits improved empirical performance on the problems we study in subsequent sections.

\begin{theorem}
    \label{thm:betting}
    Let $(X_t)_{t \geq 1} \sim P$, $u_{t-1} \in [0, 1]$ and $\lambda_t \in (0, 1)$ be as in Theorem~\ref{thm:eb-plugin}, and introduce
    \begin{equation}
        K_t^\pm(m) = \prod_{i=1}^t \frac{1 \pm \lambda_i (X_i - u_{i-1})}{1 \pm \lambda_i (m - u_{i-1})} .
    \end{equation}
    Then the sequence of sets
    \begin{equation}
        C_t^{\mathrm{ratio}} = 
        \{ m \in [0, 1] : K_t^+(m) + K_t^-(m) < 2/\delta \}
    \end{equation}
    forms a $(1-\delta)$-CS for $\mu$.
\end{theorem}

The construction in Theorem~\ref{thm:betting} requires application of a one-dimensional root-finding algorithms to construct the CS boundaries, since we need to solve (or find bounds on) the solution to $K_t^+(m) + K_t^-(m) = 2/\delta$.
This is substantially more computationally demanding than the analytical sequences in Theorems~\ref{thm:eb-plugin} and \ref{thm:eb-plugin-tight}, which may limit their ability to be employed in an online manner. Given their computational efficiency and analytic tractability, we work primarily with the analytic empirical Bernstein confidence sequences $C_t^{\text{log}}$ and $C_t^{\text{EB}}$.

\section{Ground-state energy estimation}
\label{sec:energy-estimation}

We first apply early stopping to the task of ground-state energy estimation. 
Specifically, we consider the method of Pauli averaging, but note that other methods such as those based on quantum phase estimation (QPE)~\cite{kitaev1995abelian} can offer digital readout at the cost of increased circuit depth.
Other methods, including the ``mixed'' ratio estimator~\cite{lenihan2025mixed}, can also offer variance reduction advantages that could be exploited by early stopping techniques.
Pauli averaging is a natural candidate for obtaining significant savings since state-of-the-art grouping methods lead to low-variance estimators of the energy, yet state-independent Hoeffding bounds are often employed to obtain rigorous guarantees on the statistical accuracy of results.
Indeed, the application of early stopping methods based on Bernstein’s inequality~\cite{audibert2007tuning} with an equidistant union bound argument was explored in Ref.~\cite{kliesch2025reducing}. 
We evaluate and compare the performance of stopping rules derived from plugin empirical Bernstein CSs (Theorem~\ref{thm:eb-plugin}) against those built from union-bound arguments. Across a range of molecular Hamiltonians, including different bond lengths, our results show that the plugin empirical Bernstein CSs consistently outperform other techniques for constructing CSs and/or returning $(\epsilon, \delta)$-energy estimates.
Compared to preallocation of shots based on Hoeffding bounds, the number of measurements required is consistently reduced by an order of magnitude.

In the ground-state energy estimation task, one is interested in obtaining an estimate $\hat{E}$ of the energy $E = \Tr(\rho H)$ of the ground state $\rho$ of some {fermionic} Hamiltonian $H$ of interest. The first step is to write $H$ as a qubit Hamiltonian using a fermionic encoding (e.g., Jordan-Wigner). This leads to an $N$-qubit Hamiltonian 
\begin{equation}
    H = \sum_{P \in S} h_P P
    ,
    \label{eqn:qubit-hamiltonian}
\end{equation}
written as a sum of Pauli strings,
where $S \subseteq \mathbb{P}^{\otimes N}$ with $\mathbb{P} = \{ I, X, Y, Z\}$. We set $h_I=0$ without loss of generality since the final estimate can simply be shifted by $h_I$. Given the qubit Hamiltonian, we would like to estimate $\Tr(\rho H)$. Naively, one could measure each $P$ entering~\eqref{eqn:qubit-hamiltonian} using a fresh copy of $\rho$, producing the measurement outcome $\smash{\hat{\theta}_P}$, from which the unbiased estimator $\hat{E} = \sum_{P \in S} h_P \hat{\theta}_P$ for $E$ can be constructed. This naive estimator involves $\abs{S}$ measurement rounds per energy sample.
However, since some Pauli strings commute with one another, it is advantageous to partition $S$ into groups of mutually commuting Pauli strings. Since all Pauli strings in a group commute, they can be measured simultaneously, reducing the number of required measurement rounds (although often at the expense of increased two-qubit gate count in the associated measurement circuits).
This procedure leads to a grouped energy estimator~\cite{jena2019paulipartitioning,gokhale2019minimizing,Verteletskyi2020measurementoptimization,Zhao2020measurementreduction,Crawford2021efficientquantum,Shlosberg2023adaptiveestimation}. Let $G$, a set of subsets of $S$, be a partition of $S$ that constitutes a grouping. Then, 
\begin{equation}
    \hat{E} = \sum_{g \in G} \left(  \sum_{P \in g} h_P \hat{\theta}_P \right)
    ,
    \label{eqn:grouped-estimator}
\end{equation}
forms an unbiased estimator for $E$,
where the term inside the parentheses can be constructed from a single measurement round. Hence, the grouped estimator~\eqref{eqn:grouped-estimator} involves $\abs{G} \leq \abs{S}$ measurement rounds per energy sample. Different grouping strategies will produce different numbers of groups $\abs{G}$, which contributes toward producing energy estimators with differing variances.
The algorithm that incorporates early stopping to return an $(\epsilon, \delta)$-estimate of the ground-state energy using the estimator~\eqref{eqn:grouped-estimator} is given in Algorithm~\ref{alg:energy-estimation}.

To compare with a Hoeffding preallocation of shots, we consider an importance-sampling-based measurement strategy. 
Consider rewriting Eq.~\eqref{eqn:grouped-estimator} for a fixed grouping $G$ in the form
\begin{equation}
    \hat{E} = 
    \sum_{g \in G} \frac{\sum_{P \in g} \abs{h_P}}{ \norm{h}_1 }  
    \frac{ \norm{h}_1 \sum_{P \in g} h_P \hat{\theta}_P }{ \sum_{P \in g} \abs{h_P} }
    =
    \sum_{g \in G} \Pr(g) \hat{E}_g
    ,
    \label{eqn:importance-sampling-estimator}
\end{equation}
which suggests the following importance sampling algorithm. Draw a group $g \in G$ with probability $\Pr(g) = \sum_{P \in g} \abs{h_P} / \norm{h}_1$, where $\norm{h}_1 = \sum_{P} \abs{h_P}$.
Then, for each such group, measure all commuting Paulis $P \in g$ and construct the estimator $\norm{h}_1 \sum_{P \in g} h_P \hat{\theta}_P / \sum_{P \in g} \abs{h_P}$. 
This is an unbiased estimator for $E$ with range $R = 2\norm{h}_1$ and which requires just one measurement round per energy sample.
Using this importance-sampling approach~\footnote{Note that we use the estimator~\eqref{eqn:grouped-estimator} for the \emph{EB Default} stopping rule, whereas we use~\eqref{eqn:importance-sampling-estimator} for the Hoeffding stopping  rule, since this gives rise to a lower number of measurement rounds. Namely, if we were to use Eq.~\eqref{eqn:grouped-estimator} for the Hoeffding stopping rule, the number of measurement rounds would be $|G|$ times larger.} it is possible to obtain an $(\epsilon, \delta)$-estimate using a \emph{nonadaptive} stopping rule that takes
\begin{equation}
    T_\text{H}(\epsilon, \delta) = \frac{2}{\epsilon^2} 
    \left(
        \sum_{ P \neq I } \abs{h_P}
    \right)^2
    \log\frac{2}{\delta}
    \label{eqn:hoeffding-importance-sampling}
\end{equation}
samples.
Note that the result~\eqref{eqn:hoeffding-importance-sampling} is independent of the grouping $G$. In practice, if $T_{\text{H}}(\epsilon, \delta)$ samples are allocated, it is most convenient to use the trivial grouping in which each Pauli string belongs to its own group, i.e., $\abs{g}=1$ for all $g \in G$, since the associated measurement circuits will have no additional entangling gates. 
In this case, the algorithm reduces to drawing a random Pauli string $P$ to measure from the distribution $\abs{h_P} / \norm{h}_1$. Then, for each such measurement, constructing the estimator $\sgn(h_P)\norm{h}_1 {\hat{\theta}}_P$. This is the ``weighted random sampling'' algorithm in Ref.~\cite{arrasmith2020operatorsamplingshotfrugaloptimization}.

\begin{algorithm}[t]
\caption{CS observable estimation}
\label{alg:energy-estimation}
\DontPrintSemicolon
\KwIn{\parbox[t]{0.8\linewidth}{
    \raggedright
    Additive error and failure probability, $(\epsilon, \delta)$ \\
    Confidence sequence $(C_t[(X_i)_{i < t}])_{t \geq 0}$ \\
    Qubit Pauli operator, $O = \sum_{P \in S} o_P P$ \\
    Grouping $G$ s.t.\ all $P \in g$ commute for all $g \in G$ \\
    Measurement circuits $\Measure(g) \: \forall g \in G$
}}
\KwOut{$\hat{O}$, an $(\epsilon, \delta)$-estimate for expectation value $\langle O \rangle$}
\BlankLine
\Begin{
$t \leftarrow 0$\;
$C_0 \equiv (L_{0}, U_{0}) \leftarrow (- \norm{o}_1, \norm{o}_1)$\;
\While{$\abs{C_t} > 2 \epsilon$}{
    \For{$g \in G$}{
        Prepare state of interest\;
        $(\smash{\hat{\theta}}_P)_{P \in g} \leftarrow \Measure(g)$\;
    }
    $O_t \leftarrow$ Eq.~\eqref{eqn:grouped-estimator}\;
    Update $C_{t+1}[(O_0, \dots, O_t)] \equiv (L_{t+1}, U_{t+1}) $\;
    $t \leftarrow t + 1$\;
}
\Return{$(U_t + L_t) / 2$}\;
}
\end{algorithm}

We now quantify the savings that are possible when using Algorithm~\ref{alg:energy-estimation} with a variety of CSs over both Eq.~\eqref{eqn:hoeffding-importance-sampling} and the state of the art~\cite{kliesch2025reducing}.
We present our results in terms of the expected number of \emph{measurement rounds}, equal to the number of times the quantum device is queried, where one query consists of state preparation and measurement of all qubits.
This metric is most representative of the ``cost'' of the computation, both in terms of gate count and time. For the estimator~\eqref{eqn:grouped-estimator}, it is equal to the stopping time multiplied by the number of groups in the grouping $G$.

To assess the effect of different grouping methods, we consider one method for building groups that contain \emph{qubitwise}-commuting Paulis, and one that does not invoke this restriction. Pauli operators $P = \bigotimes_{i=1}^N P_i$ and $Q = \bigotimes_{i=1}^N Q_i$ are said to commute qubitwise if $[P_i, Q_i]=0$ for all qubits $i$, so that the resulting measurement circuits do not contain any entangling gates. Generalizing beyond qubitwise commutativity allows for the construction of larger groups -- and hence smaller $\abs{G}$ -- leading to fewer measurement rounds, although at the cost of an increase in two-qubit gate count. We make use of pytket's~\cite{tket} ``nonconflicting'' and ``commuting'' grouping strategies to implement qubitwise commuting Pauli groups and more general commuting groups, respectively.
Figure~\ref{fig:energy_estimation:grouping} illustrates that
\begin{enumerate*}[label=(\roman*)]
    \item for both grouping strategies, the number of measurement rounds $T_\text{H}(\epsilon, \delta)$ required by the nonadaptive approach \eqref{eqn:hoeffding-importance-sampling} always (approximately) matches or exceeds the expected number of measurement rounds required by the adaptive stopping rule \emph{EB Default},
    \item \emph{EB Default} is able to take advantage of the improved ``commuting'' grouping strategy, leading to a ${\sim}20$-fold decrease in the expected number of measurement rounds at the equilibrium bond length compared to $T_\text{H}(\epsilon, \delta)$, and
    \item while there exists nontrivial dependence on bond length, the commuting grouping strategy always leads to a reduction in the number of measurement rounds.
\end{enumerate*}
Note that, while wave functions at equilibrium bond lengths can be dominated by a single Slater determinant~\cite{szabo1996modern,levine2014quantum}, the measurement-round savings from applying adaptive stopping also occur at larger bond lengths, where correlations are typically stronger.
All panels use a Jordan-Wigner fermion-to-qubit mapping and use an additive error $\epsilon$ equal to chemical accuracy (\qty{1.6}{\milli\hartree}) and the failure probability is set to $10\%$. We also work with exact ground states of $H$, such that statistical inaccuracy is the only source of error in the final estimate.

\begin{figure*}[t]
    \centering
    \includegraphics[width=\linewidth]{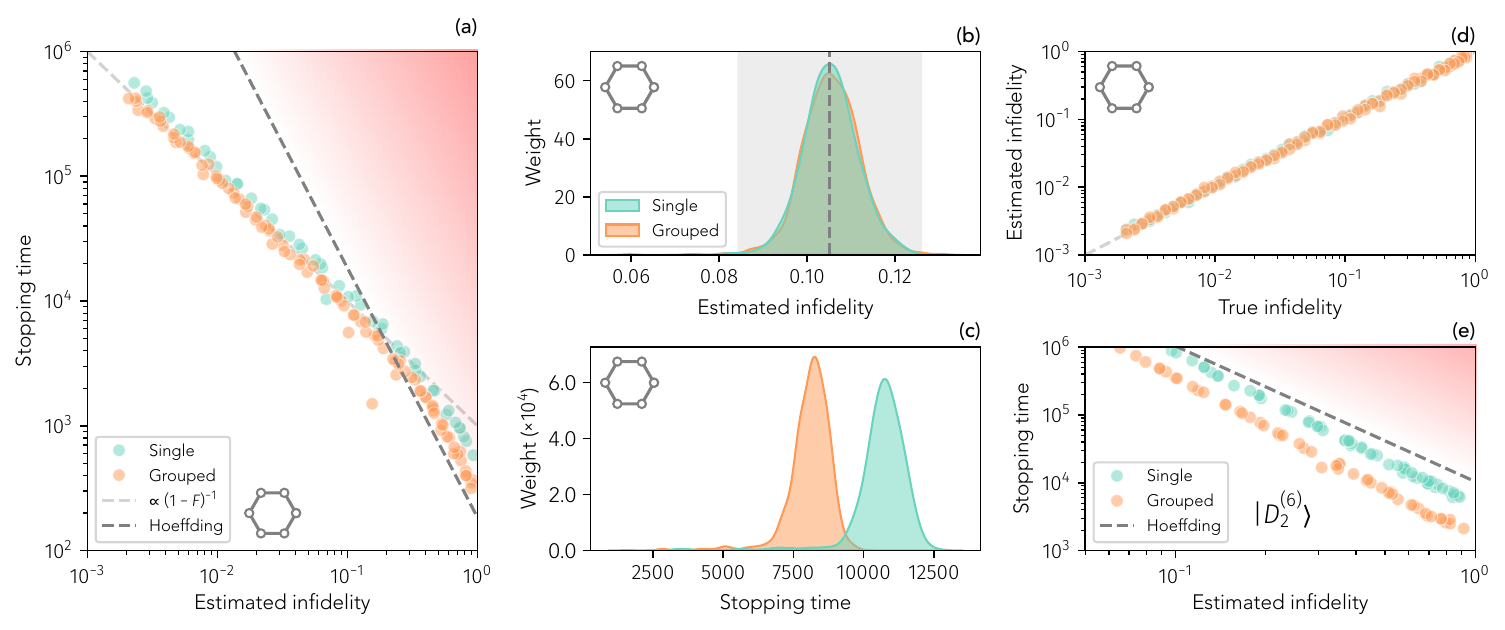}
    \caption{%
    Direct fidelity estimation for the six-qubit 1D cyclic cluster state and two-excitation Dicke state, $\ket{D_2^{(6)}}$. (a) The scaling of the stopping time with (estimated) infidelity for a fixed target \emph{relative} accuracy $\epsilon=0.2$ on the infidelity using \emph{EB Default}. The fidelity of the cluster state is varied by changing the two-qubit gate error rate, $p_\text{2q}$ during state preparation. At high fidelities, the stopping time scales as $(1-F)^{-1}$ due to the vanishing variance of the estimators as $F \to 1$. 
    (b) Comparison of the distribution of estimated infidelities for the single-shot and grouped estimators for fixed $p_\text{2q}$. The gray shaded region represents $(1 \pm \epsilon)\eta$ given the true infidelity $\eta$ of the state. 
    (c) Comparison of the stopping time distributions for the single-shot and grouped estimators. The average stopping time is reduced without an accompanying increase in the variance of the stopping time distribution.
    (d) True vs estimated infidelity. Applying the early stopping algorithm with either the grouped or the single-shot estimator does not introduce significant bias. 
    (e) Scaling of the stopping time as in (a) but for the Dicke state $\ket{\smash{D^{(6)}_2}}$, which is not a stabilizer state. The grouped estimator gives rise to significant reductions in the expected stopping time. }
    \label{fig:DFE}
    \makeatletter
    \def\@currentlabel{\thefigure(a)}\label{fig:DFE:stabilizer-scaling}
    \def\@currentlabel{\thefigure(b)}\label{fig:DFE:fidelity-dist}
    \def\@currentlabel{\thefigure(c)}\label{fig:DFE:stopping-dist}
    \def\@currentlabel{\thefigure(d)}\label{fig:DFE:bias}
    \def\@currentlabel{\thefigure(e)}\label{fig:DFE:w-state}
    \makeatother
\end{figure*}

Restricting to the commuting grouping strategy, the performance for different molecular Hamiltonians (requiring differing numbers of qubits) is illustrated in Fig.~\ref{fig:energy_estimation:molecules}.
The Hamiltonians for all molecules were generated using {PySCF}~\cite{PySCF_2017} with basis STO-3G and use equilibrium bond lengths. 
These results show that \emph{EB Default} and \emph{Log Accuracy} consistently request at least one order of magnitude fewer measurement rounds than $T_\text{H}(\epsilon, \delta)$.
We also compare with the performance of \emph{EBG Union} from Sec.~\ref{sec:union-bounds}.
While all CSs are able to take advantage of the low-variance estimators provided by the grouping strategy, \emph{EB Default} requests at least ${\sim}2{\times}$ fewer samples across all tested molecular Hamiltonians, with \emph{Log Accuracy} requesting fewer samples still.
The comparison between different CSs is illustrated in further detail in panel~\ref{fig:energy_estimation:rules} for molecule H$_4$ (linear geometry). The plugin-based rules \emph{Hedged}, \emph{EB Default}, and \emph{Log Accuracy} stopping rules exhibit the greatest reduction in measurement rounds. However, as mentioned previously, the \emph{Hedged} stopping rule exhibits a significantly larger variance in the distribution of its stopping times, as demonstrated in the inset.
Finally, panel~\ref{fig:energy_estimation:accuracy} looks at how the number of measurement rounds scales with target accuracy for the molecule H$_4$.
At large values of $\epsilon$, the number of measurement rounds scales as $1/\epsilon$. Consequently, for sufficiently large $\epsilon$ (obeying ${\gtrsim}\qty{0.4}{\hartree}$), preallocation of samples based on Hoeffding's inequality can request fewer samples than early stopping approaches (${\sim}20\%$ relative error or larger on the energy). However, for smaller values of $\epsilon$, corresponding to the high target accuracies typically required in quantum chemistry applications, early stopping becomes advantageous, as predicted by the bounds in Eqs.~\eqref{eqn:stopping-time-bound-main} and \eqref{eqn:log-stopping-time-bound-main}. Panel~\ref{fig:energy_estimation:accuracy} additionally verifies that the use of accuracy-targeted plugins leads to improved asymptotic scaling with $1/\epsilon$.

\section{Fidelity estimation}
\label{sec:fidelity-estimation}
We now apply early stopping to estimate the fidelity between a target pure state and a mixed state often given by its experimental implementation. This is an important task for benchmarking and certifying quantum devices. Estimating the fidelity $F$ with multiplicative precision on $1-F$ typically requires $\mathcal{O}((1-F)^{-2})$ total sample complexity for existing methods like direct fidelity estimation \cite{Flammia2011directfidelity, PoulinDFidelity} or classical shadows \cite{shadows}.

\subsection{Direct fidelity estimation of states}

The goal of direct fidelity estimation (DFE) is to estimate the fidelity $F(\rho, \sigma) = \Tr(\rho \sigma)$ of a target pure state $\rho$ with the true (possibly mixed) state $\sigma$ realized in experiment. Let $\{ P_k \mid k \in [d^2] \}$ denote the set of all Pauli strings of length $N$, where $d^2 = 4^N$, with normalization $\Tr(P_k P_l) = d \delta_{kl}$. By inserting a resolution of identity, the fidelity can be written
\begin{equation}
    F(\rho, \sigma) = \sum_{k \in [d^2]} \chi_{\rho}(k) \chi_{\sigma}(k) 
    ,
    \label{eqn:fidelity-pauli-basis}
\end{equation}
where $\chi_\omega(k) \coloneqq \Tr(\omega P_k) / \sqrt{d}$ and $\sum_k \chi_\rho(k)^2 = \Tr(\rho^2)=1$ since $\rho$ is pure by assumption. The canonical DFE algorithm~\cite{Flammia2011directfidelity, daSilva2011practicalcharacterization} rewrites Eq.~\eqref{eqn:fidelity-pauli-basis} as
\begin{equation}
    F(\rho, \sigma) = \sum_{k \in \mathbb{K}} p(k) \frac{\chi_{\sigma}(k)}{\chi_{\rho}(k)} 
    \quad\text{with}\quad
    p(k) \coloneqq \chi_\rho(k)^2
    ,
    \label{eqn:fidelity-expectation-value}
\end{equation}
where $\mathbb{K} \coloneqq \{ k \in [d^2] \mid \chi_\rho(k) \neq 0 \}$ is the set of $k$ for which $P_k$ has a nonzero expectation value in the known state $\rho$. If $\rho$ satisfies $\abs{\Tr(\rho P_k)} \geq \alpha$ for all $k \in \mathbb{K}$, it is said to be \emph{well-conditioned}~\cite{Flammia2011directfidelity}. Note that all stabilizer states are well-conditioned with $\alpha=1$. For such well-conditioned states, a simple estimator for $F(\rho, \sigma)$ can be constructed by sampling an integer $K_i$ from the discrete distribution with $\Pr(K_i = k) = p(k)$. Then, given $K_i$, constructing an estimator for $\chi_{\sigma}(K_i)$ by measuring the Pauli string $P_{K_i}$ in the state $\sigma$, producing the measurement outcome $X^{(i)}_{K_i} \in \{1, -1\}$. Under this procedure, one obtains the single-shot estimator
\begin{equation}
    \hat{F}_i = \frac{X^{(i)}_{K_i}}{ \sqrt{d} \chi_\rho(K_i) }
    .
    \label{eqn:single-shot-fidelity-estimator}
\end{equation}
This is an unbiased estimator for the fidelity $F(\rho, \sigma)$ since we have $\expect( X^{(i)}_{K_i} \vert K_i = k ) = \sqrt{d} \chi_\sigma(k)$ from which it follows that
\begin{equation}
    \expect ( \hat{F}_i ) = \sum_{k \in \mathbb{K}} p(k)  \frac{\expect( X^{(i)}_{K_i} \vert K_i = k )}{ \sqrt{d} \chi_\rho(k) }
    =
    \sum_{k \in \mathbb{K}} p(k) \frac{\chi_\sigma(k)}{\chi_\rho(k)}
    ,
\end{equation}
which is equal to Eq.~\eqref{eqn:fidelity-expectation-value}.
Since the state $\rho$ is assumed to be well-conditioned, the range of the random variable $\hat{F}_i$ is $R=2/\alpha$. Therefore, by Hoeffding's inequality, the sample mean $\hat{\mu}_n = n^{-1} \sum_{i=1}^n \hat{F}_i$ is an absolute $(\epsilon, \delta)$-estimate for $F$ if the number of samples $n$ is chosen to be at least
\begin{equation}
    n = \frac{2}{\alpha^2 \epsilon^2} \log (2 / \delta)
    .
    \label{eqn:fidelity-estimation-hoeffding}
\end{equation}
This bound is entirely independent of the state $\sigma$, and is therefore inherently pessimistic, achieving tightness only in the worst case.
However, quantum devices are capable of producing high-fidelity states, and this will continue to become more relevant as devices improve error rates and QEC becomes more effective.

High-fidelity states can produce estimators $\hat{F}_i$ with low variance and therefore represent another setting in which we expect to achieve significant savings in sample complexity from early stopping techniques. For example, in the case of stabilizer states, we have $\sqrt{d} \abs{\chi_\rho(k)} = 1$ for all $k \in \mathbb{K}$, and $\hat{F}_i \in \{ 1, -1 \}$ is therefore a (rescaled) {Bernoulli}-distributed random variable.
For a state with fidelity $F$, the variance scales as $1-F^2$, which vanishes as $F \to 1$. Let $\eta \coloneqq 1-F
$ be the infidelity and suppose we target \emph{relative} error $\epsilon$ on the infidelity. Then, using Eq.~\eqref{eqn:stopping-time-bound-main} and the relation $1-F^2 = \eta(2-\eta)$, the upper bound on the stopping time scales as $(\epsilon^2 \eta)^{-1}$ up to logarithmic corrections, in contrast with the $(\epsilon^2\eta^2)^{-1}$ scaling expected from Eq.~\eqref{eqn:fidelity-estimation-hoeffding}. This improved scaling with $\eta$ occurs because the stopping rule adapts to the low variance of the estimator at high fidelities.
The expected $(\epsilon^2 \eta)^{-1}$ scaling for stabilizer states is demonstrated in Fig.~\ref{fig:DFE:stabilizer-scaling},
where we consider a 1D cyclic cluster state $\ket{C} = \prod_{i=1}^N \CZ_{i,i+1}\ket{+}^{\otimes N}$ whose fidelity is varied by modifying the depolarizing error rate on the gate $\CZ$ during state preparation. At sufficiently high fidelities ($\eta \lesssim 0.4$), the expected stopping time of \emph{EB Default} exhibits approximate $1/\eta$ scaling and therefore the early stopping algorithm requests significantly fewer samples than pre-allocation based on Eq.~\eqref{eqn:fidelity-estimation-hoeffding}.

\subsection{Grouped estimator}

The single-shot estimator~\eqref{eqn:single-shot-fidelity-estimator} can be wasteful since only one Pauli string is measured per preparation of the state $\sigma$. As in Sec.~\ref{sec:energy-estimation}, the number of measurement rounds can be improved by grouping Pauli strings into mutually commuting sets. To construct a grouped estimator for $F$~\cite{BarberaRodriguez2025samplinggroupsof}, write
\begin{align}
    F(\rho, \sigma) &= \sum_{g \in G} p(g)  \frac{\sum_{k \in g} \chi_\rho(k) \chi_{\sigma}(k)}{\sum_{k \in g} \chi_\rho(k)^2} \\
    &= 
     \sum_{g \in G} p(g)  \frac{\langle \boldsymbol{\chi}_\rho(g) , \boldsymbol{\chi}_\sigma(g) \rangle}{\langle \boldsymbol{\chi}_\rho(g) , \boldsymbol{\chi}_\rho(g) \rangle} 
    \label{eqn:grouped-fidelity-vector}
\end{align}
where $\boldsymbol{\chi}_\omega(g) \coloneqq (\chi_\omega(k))_{k \in g}$ and $p(g) \coloneqq \norm*{\boldsymbol{\chi}_\rho(g)}_2^2$ where $\sum_{g \in G} p(g) = 1$ by purity of the state $\rho$. We also introduced the inner product $\langle \boldsymbol{x}, \boldsymbol{y} \rangle \coloneqq \boldsymbol{x}^\intercal \boldsymbol{y}$ for notational convenience.
The grouping $G$ is a set of subsets of $\mathbb{K}$ forming a partition such that all elements of each set $g \in G$ mutually commute, i.e., $[P_k, P_l] = 0$ for all $k,l \in g$ for all groups $g \in G$. Equation~\eqref{eqn:grouped-fidelity-vector} then suggests the following sampling procedure: Sample a group $g_i$ from the distribution $\Pr(g_i = g) = p(g)$, then measure Pauli strings $\{ P_k \mid k \in g_i \}$ producing measurement outcomes $\boldsymbol{X}^{(i)}_{g_i} \coloneqq (X^{(i)}_k)_{k \in g_i} \in \{1, -1\}^{\times \abs{g}_i}$. Given these measurement outcomes, compute the grouped estimator
\begin{equation}
    \hat{F}_i(g_i) = 
    \frac{1}{\sqrt{d}}
    \frac{\langle \boldsymbol{\chi}_\rho(g_i) , \boldsymbol{X}_{g_i}^{(i)} \rangle}{\langle \boldsymbol{\chi}_\rho(g_i) , \boldsymbol{\chi}_\rho(g_i) \rangle} 
    \label{eqn:grouped-fidelity-estimator}
\end{equation}
The resulting procedure is summarized as Algorithm~\ref{alg:grouped-fidelity-estimation}. Note that Algorithm~\ref{alg:grouped-fidelity-estimation} reduces to standard DFE when the grouping $G$ is a trivial partition in which every Pauli belongs to its own set in which case $\norm*{\boldsymbol{\chi}_\rho(g)}_2^2 = \chi_\rho(k)^2$ for the group $g = \{ k \}$.

The distributions of stopping times for the grouped and ungrouped estimators are shown in Fig.~\ref{fig:DFE:stopping-dist}. For the 1D cluster state, the shot-count savings that result from using the grouped estimator are modest. However, since we consider qubitwise commutativity, there is minimal overhead associated with the measurement circuits (only single-qubit gates are needed to change basis prior to measurement), so these savings are realized with minimal cost.
Furthermore, Figs.~\ref{fig:DFE:fidelity-dist} and \ref{fig:DFE:bias} show that using the grouped estimator does not introduce any significant bias, nor does it
significantly alter the distribution of estimated infidelities compared to the ungrouped estimator. 
As an example of a non-stabilizer state, we consider the Dicke states $\ket{\smash{D^{(N)}_k}}$, the equal-weight superposition of all distinct permutations of $\ket{1}^{\otimes k} \otimes \ket{0}^{\otimes(N-k)}$, which is well-conditioned with $\alpha = O(N^{-k})$. As shown in Fig.~\ref{fig:DFE:w-state}, the number of samples requested by \emph{EB Default} no longer scales as $(\epsilon^2 \eta)^{-1}$ up to logarithmic corrections, since the estimator $\hat{F}_i(g_i)$ has nonzero variance even when $\rho = \sigma$, i.e., $F=1$. Nevertheless, \emph{EB Default} still requires fewer samples compared to Hoeffding preallocation, and additionally is able to take advantage of the lower variance of the grouped estimator, requesting up to ${\sim}5{\times}$ fewer samples than universal bounds.

\begin{algorithm}[t]
\caption{Grouped direct fidelity estimation}
\label{alg:grouped-fidelity-estimation}
\DontPrintSemicolon
\KwIn{\parbox[t]{0.8\linewidth}{
    \raggedright
    Additive error and failure probability, $(\epsilon, \delta)$ \\
    Confidence sequence $(C_t[(X_i)_{i < t}])_{t \geq 0}$ \\
    Well-conditioned target pure state $\rho$ \\
    Grouping $G$ s.t.\ all $P \in g$ commute for all $g \in G$ \\
    Measurement circuits $\Measure(g) \: \forall g \in G$
}}
\KwOut{$\hat{F}$, an $(\epsilon, \delta)$-estimate for fidelity $F$}
\BlankLine
\Begin{
$t \leftarrow 0$\;
$C_0 \equiv (L_{0}, U_{0}) \leftarrow (\min(\hat{F}), \max(\hat{F}))$\;
\While{$\abs{C_t} > 2 \epsilon$}{
    Sample group $g_t$ from $p(g) = \norm*{\boldsymbol{\chi}_\rho(g)}_2^2$\;
    Prepare a fresh copy of the state $\sigma$\;
    $\boldsymbol{X}^{(t)}_{g_t} \leftarrow \Measure(g_t)$\;
    $F_t(g_t) \leftarrow$ Eq.~\eqref{eqn:grouped-fidelity-estimator}\;
    Update $C_{t+1}[(F_0, \dots, F_t)] \equiv (L_{t+1}, U_{t+1}) $\;
    $t \leftarrow t + 1$\;
}
\Return{$(U_t + L_t) / 2$}\;
}
\end{algorithm}

\begin{figure*}[t]
    \centering
    \includegraphics[width=\linewidth]{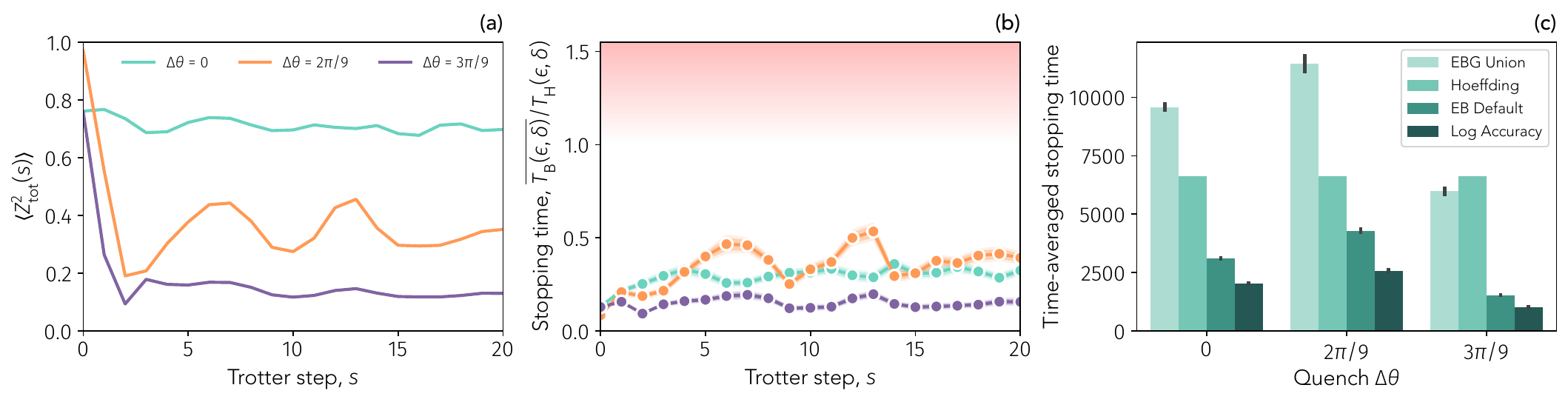}
    \caption{(a) Evolution of the squared total magnetization $Z_\text{tot}^2$ with the number of Trotter steps $s$ in systems of size $N = 5{\times}5$ qubits using parameters $J<0$ and $h / \lvert J \rvert = 2$. (b) Averaged stopping time using \emph{Log Accuracy} using the plugin~\eqref{eqn:epsilon-dependent-plugin} normalized by the corresponding nonadaptive Hoeffding stopping time. All data points use $\epsilon = 0.02$ and $\delta=1\%$ with additive error. The darker (lighter) shaded area around each curve represents $\pm \sigma$ ($\pm 1.5\sigma$) standard deviations to illustrate the width of the stopping time distribution at a fixed number of Trotter steps $s$. (c) Comparison of different stopping rules for each of the three quenches. The stopping time is averaged both over repetitions of the stopping rule and over Trotter steps satisfying $s \geq 5$ (once the short-time behavior has subsided).}
    \label{fig:squared-magnetization}
    \makeatletter
    \def\@currentlabel{\thefigure(a)}\label{fig:squared-magnetization:average}
    \def\@currentlabel{\thefigure(b)}\label{fig:squared-magnetization:stopping-time}
    \def\@currentlabel{\thefigure(c)}\label{fig:squared-magnetization:rules}
    \makeatother
\end{figure*}

\subsection{Direct fidelity estimation of channels}

The analysis presented for states also straightforwardly generalizes to quantum channels. 
For further details, we refer the reader to Ref.~\cite{Flammia2011directfidelity}.
Let the target unitary channel be denoted $\calU : \rho \mapsto U \rho U^\dagger$, and the true (generically nonunitary) channel implemented in experiment by $\calE$. The fidelity that we estimate is the \emph{entanglement fidelity}, 
\begin{equation}
    F(\calU, \calE) = \braket{ \varphi | (\mathds{I} \otimes \calU^\dagger \calE )[\ketbra{\varphi}{\varphi}] | \varphi}
    ,
    \label{eqn:entanglement-fidelity-definition}
\end{equation}
where $\varphi$ is a maximally entangled state of $2N$ qubits.
By inserting two resolutions of identity, we can again write~\eqref{eqn:entanglement-fidelity-definition} in a form that is amenable to importance sampling:
\begin{equation}
    F(\calU, \calE) = \frac{1}{d^2} \sum_{{K} \in [d^2] \times [d^2]} \chi_{\calU}({K}) \chi_{\calE}({K})
    .
\end{equation}
Now, $K = (k, k')$ is an ordered pair of indices specifying both the input Pauli string ($k'$) to the channel and the Pauli string being measured ($k$), i.e., 
\begin{equation}
    \chi_\calE(k, k') = \frac{1}{d} \Tr( P_k \calE[ P_{k'} ] )
    .
\end{equation}
Decomposing the input Pauli into its eigenbasis, i.e., writing $P_{a} = \sum_{m} \lambda_{a,m} \ketbra{\phi_{a,m}}{\phi_{a,m}}$, where $\lambda_{a,m} \in \{ 1, -1 \}$ is the corresponding eigenvalue, we can additionally sample over inputs to the channel $\calE$, viz.
\begin{equation}
    \chi_\calE(k, k') = \frac{1}{d} \sum_{m} \lambda_{k', m} \Tr(P_k \calE[ \ketbra{\phi_{k', m}}{\phi_{k', m}}  ]) .
\end{equation}
By sampling over (i) input-output pairs of Pauli strings $K = (k, k')$ with probability $\Pr(K) = \chi_\calU(K)^2 / d^2$, (ii) eigenstates of the input Pauli string $P_{k'}$ with uniform probability, and (iii) measurement outcomes of the output Pauli string $k$,
one obtains an unbiased single-shot estimator for the entanglement fidelity
\begin{equation}
    \hat{F}_i = \lambda_{k'_i, m_i} \frac{ X^{(i)}_{k_i} }{\chi_{\calU}(k_i, k'_i)}.
    \label{eqn:channel-single-shot-estimator}
\end{equation}
As before, the channel is said to be well-conditioned if $\abs{\chi_{\calU}(K)} \geq \alpha$ for all input-output pairs $K$ for which $\chi_{\calU}(K) \neq 0$. This implies that the random variable $\hat{F}_i$ is bounded, and thus all of the techniques developed thus far can immediately be applied to Eq.~\eqref{eqn:channel-single-shot-estimator}. In particular, for Clifford channels $\calU$, $d\chi_\calU(k, k') = \Tr( P_k \calU[ P_{k'} ] ) $ is only nonzero for $k$ equal to the index $u(k')$ corresponding to the output $\calU[ P_{k'} ] \propto P_{u(k')}$ and all such pairs $(u(k'), k')$ the quantity $\chi_\calU$ is equal in magnitude.
Hence, for Clifford $\calU$, the estimator $\hat{F}_i$ is Bernoulli distributed, and its variance vanishes as $1-F^2$ as $F \to 1$, so adaptive stopping algorithms can capitalize on high-fidelity quantum channels.

\section{Quantum simulation}
\label{sec:dynamics}

The final application we consider is the simulation of quantum dynamics in condensed matter systems.
While the states generated by time evolution will in general be highly entangled (i.e., volume-law entangled), 
such that low-Pauli-rank observables exhibit large fluctuations, observables consisting of $k \gg 1$ local terms can nevertheless exhibit low variance when compared to their range, even in the vicinity of phase transitions.
This leads to $\poly(k)$ savings, which are typically more modest than the savings demonstrated in Secs.~\ref{sec:energy-estimation} and \ref{sec:fidelity-estimation}. However, the results of this section illustrate that the adaptive stopping rules introduced herein can still be beneficial in comparatively higher variance settings.

We highlight that these savings only arise when using the plugin-based stopping rules such as \emph{EB Default}. Conversely, the variance is not sufficiently small for stopping rules built from union-bound-based CS to outperform preallocation of shots based on universal bounds. Consequently, previous state-of-the-art methods do not lead to savings, at least when applied to problem sizes relevant to current and near-term quantum hardware.

\subsection{Trotterized dynamics}

For specificity, we study the Trotterized dynamics of the transverse-field Ising model (TFIM) in two dimensions. Consider an $L{\times}L$ square lattice and place spins at the vertices of this lattice. The TFIM Hamiltonian is then
\begin{equation}
    H = J \sum_{\langle ij \rangle} Z_i Z_j + h \sum_i X_i 
    \equiv H_{\textit{ZZ}} + H_{\textit{X}}
    ,
    \label{eqn:2D-TFIM}
\end{equation}
where $\langle ij \rangle$ denotes neighboring sites on the square lattice.
We consider ferromagnetic instances of the model ($J<0$) only. 
As in Ref.~\cite{haghshenas2025digitalquantummagnetism}, we consider time evolution generated by a quench whereby the system is initialized in a product state parametrized by an angle $\theta_0$:
\begin{equation}
    \ket{\Psi(\theta_0)} = \bigotimes_{i=1}^N \left( 
        { \cos\frac{\theta_0}{2} \ket{0} + \sin\frac{\theta_0}{2} \ket{1} }
    \right)
    ,
    \label{eqn:mean-field-state}
\end{equation}
and is subsequently evolved in time using Eq.~\eqref{eqn:2D-TFIM}.
Note that the state $\ket{\Psi(\theta)}$ may be regarded as the mean-field ground state of the Hamiltonian~\eqref{eqn:2D-TFIM} if the angle $\theta$ is chosen such that $\sin\theta = h/(4J)$.
We consider $J < 0$ and $h / \abs{J} = 2$, corresponding to $\theta =  - \pi / 6$, placing the model within the ferromagnetic phase ($h_c \approx 3.044$ in units of $\abs{J}$~\cite{BloteTFIM}).
The difference $\theta - \theta_0$ therefore approximately controls magnitude of the quench by varying the energy density of the initial state relative to the model's mean-field ground state.
The exact time evolution unitary $U(\tau) = e^{-i \tau(H_\textit{ZZ} + H_\textit{X})}$ is then decomposed according to a second-order Trotter decomposition to evolve $\ket{\Psi(\theta_0)}$ forward in time
\begin{equation}
    U(\tau) \approx 
    e^{-i \tau H_\textit{X} / 2} 
    e^{-i \tau H_\textit{ZZ}} 
    e^{-i \tau H_\textit{X} / 2}
    \equiv \mathcal{U}
    ,
\end{equation}
such that $U(s \tau) \approx \mathcal{U}^s$.
We then follow the time evolution of the square of the (normalized) total magnetization, $Z_\text{tot}^2(s)$, where $N Z_\text{tot} = \sum_i Z_i$ and $N = L^2$. Note that, unlike Secs.~\ref{sec:energy-estimation}, \ref{sec:fidelity-estimation}, all Pauli operators belonging to $Z_\text{tot}$ commute, since the operator is diagonal in the $Z$ basis, so no grouping procedure is necessary. Instead, the measurement outcome for the operator $Z_\text{tot}$ can be straightforwardly inferred by measuring all qubits simultaneously in the $Z$ basis.

The operator $Z_\text{tot}^2$ can be decomposed as a sum of $N (N-1)/2$ distinct, nonidentity Pauli strings as
\begin{equation}
    N^2 Z_\text{tot}^2 = \sum_{i,j=1}^N Z_i Z_j = N + 2 \sum_{ \{ i, j \} } Z_i Z_j
    ,
\end{equation}
where the second summation is over all distinct unordered pairs of sites. 
The range of $Z_\text{tot}^2$ is then $N$-dependent and equals $R_N = 1$ if $N$ is even and $R_N = 1-1/N^2$ if $N$ is odd. Then, the number of samples required to produce an $(\epsilon, \delta)$-estimate by the Hoeffding inequality is 
\begin{equation}
    n = 
    \left\lceil
        \frac{ R_N^2 }{ 2 \epsilon^2 } \log\frac{2}{\delta}
    \right\rceil
    ,
\end{equation}
independent of the state and thus the number of Trotter steps $s$.
Conversely, the fluctuations of the observable are expected to be comparatively small both at early times (small $s$) and far away from the phase boundary associated with the finite-temperature quantum phase transition of Eq.~\eqref{eqn:2D-TFIM}.

\begin{figure*}
    \centering
    \includegraphics[width=\linewidth]{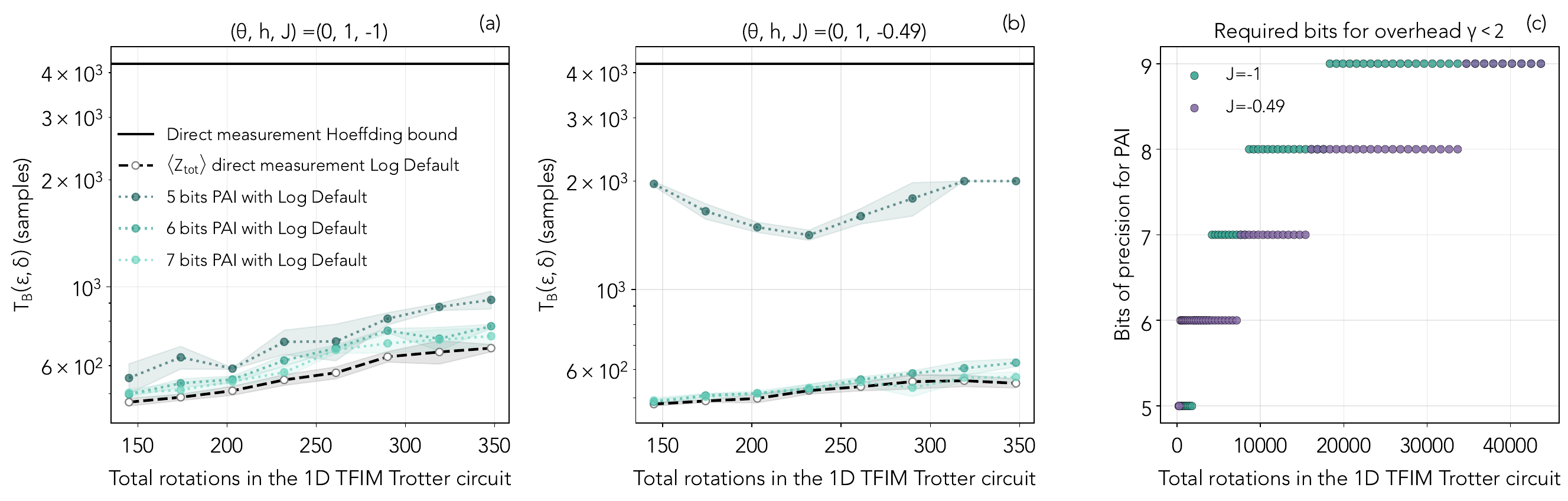}
    \caption{ Early stopping times using the \emph{Log Default} stopping rule for probabilistic angle interpolation (PAI), where each single-qubit rotation in the circuit decomposes into a linear combination of three unitaries from an equiangular set of synthesized single-qubit $Z$-rotations at $\{ 2\pi k / 2^B \}_{k=1}^{2^{B}}$, with $B$ the bits of precision. Circuits consist of dynamic Trotter evolution of a 1D TFIM, and the target observable is the average total magnetization $\langle Z_\text{tot} \rangle$ within $(\epsilon, \delta) = (0.05, 0.01)$.  a), b) The average number of samples required by \emph{Log Default} to estimate $\langle Z_{\text{tot}}\rangle$ using (green) PAI with $B \in \{ 5, 6, 7 \}$ bits of precision and (dotted black) a baseline directly measuring $Z_\text{tot}$ (without PAI) for different circuit sizes. c) Bits of precision required to keep a low total overhead $\gamma< 2$ for Trotter circuits with layers equal to the number of qubits $N \in \{5, 6, \dots, 150\}$ and different coupling constants.
    }
    \label{fig:PAI}
    \makeatletter
    \def\@currentlabel{\thefigure(a)}\label{fig:PAI:savings1}
    \def\@currentlabel{\thefigure(b)}\label{fig:PAI:savings2}
    \def\@currentlabel{\thefigure(c)}\label{fig:PAI:bits-needed}
    \makeatother
\end{figure*}

The idealized, noise-free evolution of $\langle Z_\text{tot}^2(s) \rangle$ is illustrated in Fig.~\ref{fig:squared-magnetization:average} for various quenches. For consistency with Ref.~\cite{haghshenas2025digitalquantummagnetism}, we consider $\Delta\theta \equiv \theta-\theta_0 = 0$ (within the ferromagnetic phase), $2\pi/9$ (in the vicinity of the thermal phase transition), and $3\pi/9$ as examples of quenches from low to high temperature. 
We apply the stopping rule \emph{Log Accuracy} and compare its performance against preallocation of shots according to universal bounds for each data point in Fig.~\ref{fig:squared-magnetization:stopping-time}. 
For all quenches and Trotter steps, the average number of samples requested by \emph{Log Accuracy} stays below that of Hoeffding preallocation.
Note that the temporal oscillations of the stopping time, which are most prominent in the vicinity of the thermal phase transition, can be traced back to oscillations of the variance $\langle Z_{\text{tot}}^4(s) \rangle - \langle Z_{\text{tot}}^2(s) \rangle^2$ with time (data not shown).
In Fig.~\ref{fig:squared-magnetization:rules}, we compare the performance of different stopping rules for each of the three quenches parametrized by $\Delta\theta$ by averaging the stopping time over both repetitions of the stopping rule and over $s \geq 5$. Only the plugin-based stopping rules consistently outperform preallocation of shots. While the stopping rule \emph{EBG Union} introduced in Sec.~\ref{sec:union-bounds} is also variance aware, it fails to outperform Hoeffding preallocation when the variance is comparable in magnitude to $R^2$ due to unfavorable constants in Eq.~\eqref{eqn:EBG-stopping-time}. This leads to $2$--$3$ times more samples being taken than \emph{EB Default} to return an $(\epsilon, \delta)$-estimate.

\subsection{Observable estimation from circuit ensembles and application of early stopping to error mitigation}

Early stopping can also be applied to a series of quantum applications that seek to estimate observables $O$ with respect to a target state $\psi$, by instead measuring an ensemble of states $\psi_k$ whose linear combination gives (a good approximation of) $\psi$. Error mitigation of incoherent noise using probabilistic error cancellation~\cite{TemmeErrorMitigation}, of coherent synthesis errors using probabilistic angle interpolation (PAI)~\cite{KoczorPAI}, and even randomized algorithms like qDRIFT~\cite{qDRIFT} can all be viewed in this way. In these settings, the expectation values satisfy $\langle O \rangle_{\psi} = \sum_k \gamma_k \<O\>_{\psi_k}$ for some real-valued coefficients $\gamma_k$, which typically form a quasi-probability distribution with $\sum_k \gamma_k = 1$.    Importance sampling can then be used to produce an estimator for the expectation value:  At each step $i$,  sample a state $\psi_{k_i}$ according to the distribution $\Pr(k_i = k) = \abs{\gamma_k} / \gamma$, where $\gamma = \sum_k \abs{\gamma_k}$, prepare the state $\psi_{k_i}$ and measure observable $O$, obtaining a random variable $X_{k_i}$  for the outcome of $O$ satisfying $\mathbb{E}(X_{k_i}| k_i = k) = \Tr(O\psi_k)$, then construct the estimator: 
$$  \hat{O}_i  =  \sgn ( \gamma_{k_i}) \gamma X_{k_i}.$$ 
This is an unbiased estimator, $\mathbb{E}(\hat{O}_i) =  \Tr(\psi O)$, with ensemble variance  $\Var (\hat O_i ) 
=\gamma^2 \sum_k p_k \Tr(\psi_k O^2) -  \Tr(\psi O)^2 
  \eqqcolon \gamma^2 \sigma_{\text{ens}}^2$ which includes both within-circuit measurement statistics variance and fluctuations of the signed circuit means. 
Note that for this discussion we are neglecting details of how the observable $O$ is measured, and different strategies (e.g., grouping) may result in estimators with lower variance, as we have seen in previous sections.  Using a non-adaptive Hoeffding rule obtaining an $(\epsilon, \delta)$-estimate of $\< O \>_{\psi}$ via ensembles is guaranteed by the sufficient fixed sample size 
\begin{equation}
	T_{\text{H}}^{(\text{ens})}(\epsilon, \delta) = \frac{2 \gamma^2}{\epsilon^2} 
	\norm{O}_{\infty}^2
	\log\frac{2}{\delta}.
\end{equation}
Ensemble sampling incurs an overhead factor of $\gamma^2$ when using a Hoeffding rule, compared with directly measuring the observable. In the previous section, we have seen that the \emph{EB Default} early stopping rule can be beneficial even for larger true variances for which \emph{EBG Union} rules fail to provide finite-sample complexity savings over universal bounds. Therefore we expect early stopping rules based on plugin methods to be better suited for sampling ensembles of states (or circuits). In a regime of low ensemble variance then the expected number of samples to obtain $(\epsilon, \delta)$ estimate using early stopping scales as [see Eq.~\eqref{eqn:log-stopping-time-bound-main}]
\begin{align}
    T_{\text{B}}^{(\text{ens})} (\epsilon,\delta) & \leq C'  \frac{\gamma^2 \sigma_{\text{ens}}^2} {\epsilon^2} \log(2/\delta). \\
    & = T_{\text{H}}^{(\text{ens})}(\epsilon, \delta) \frac{C' \sigma_{\text{ens}}^2}{2 \norm{O}_{\infty}^2}.
\end{align}
for $\sigma^2_{\text{ens}} \geq \norm{O}_{\infty}\epsilon$.
Therefore when $\sigma_{\text{ens}} \ll \norm{O}_{\infty}$ ensemble sampling benefits from early stopping, compared with an allocation of shots via Hoeffding bounds.

For error mitigation, the overhead has an exponential scaling with circuit volume in the worst case, or with circuit depth for specific Trotter circuits~\cite{QEDMA}. 
In the case of PAI, the overhead will scale exponentially with the number of rotation angles that need to be synthesized into easy-to-implement logical gates. The base of the exponential depends on the target angles and the bits of precision that control the synthesis error. As a result, larger system sizes can be reached within the same overall circuit overhead $\gamma$ by instead increasing the number of bits of precision [see Fig.~\ref{fig:PAI:bits-needed}]. This gives a way of controlling the variance, to remain in a regime where early stopping remains beneficial compared to universal Hoeffding bound. We illustrate this in Fig.~\ref{fig:PAI} where we apply early stopping to a PAI implementation that estimates the average total magnetization $Z_\text{tot} = \frac{1}{N} \sum_{i=1}^{N} Z_{i}$ of a time evolved all-spin-down state under a Trotterized 1D transverse-field Ising model. 
The circuit ensembles are produced by expanding every single-qubit arbitrary rotation $\mathcal{Z}(\theta)[\rho] = e^{-iZ\theta/2} \rho e^{i\theta Z/2}$ in the circuit as a linear combination of the angles at discrete values $k\Delta = 2\pi k/2^{B}$ for $k\in \{0,1,..., 2^{B}-1\}$ (we refer to $B$ as the bits of precision) so that for angle $k\Delta\leq\theta \le (k+1)\Delta$
\begin{equation}
\mathcal{Z}(\theta) =  \alpha_1(\theta) \mathcal{Z}(k\Delta) + \alpha_2(\theta) \mathcal{Z}( (k+1)\Delta) + \alpha_3(\theta)\mathcal{Z}(k\Delta + \pi),
\end{equation}
where $\alpha_{1/2/3}(\theta)$ are trigonometric functions in $\theta$ as in~\cite{KoczorPAI}, with $\alpha_3\leq 0$. 
For a circuit with $m$ rotation angles, each of which is decomposed as above using PAI, the ensemble state decomposition is exact, with $\psi =  \sum_{k} \gamma_k \psi_k$ and each $\gamma_k$ a product of $m$ terms $\prod_{i=1}^m  \alpha_{1/2/3} (\theta_i) $. In this setting, the circuit's sampling overhead factor~\cite{KoczorPAI} is
$\gamma^2 \leq \sec^{2m}(\Delta/2) =  1 + m \Delta^2 / 4 + \mathcal{O}(m^2\Delta^4)$,
so that the variance of the observable estimator for the PAI ensemble can be rewritten as
\begin{align}
\nonumber \gamma^2 \sigma_{\text{ens}}^2 &= \sigma_{\text{direct}}^2 - \Tr(\psi O^2)  + \gamma \sum_{k} |\gamma_k| \Tr(\psi_k O^2) \\  
\nonumber & = \sigma_{\text{direct}}^2 + (\gamma-1) \Tr(\psi O^2) + 2\gamma \sum_{ \gamma_k <0} |\gamma_k|  \Tr(\psi_k O^2) \\
&\leq \sigma_{\text{direct}}^2 + (\gamma^2 -1)  \norm{O}^2_{\infty}
\end{align}
where the last inequality comes from $\sum_{\gamma_k<0} |\gamma_k|  = \frac{\gamma-1}{2}$ and the loose bound $\Tr(\psi O^2) \leq \norm{O}_{\infty}^2$, with $\sigma_{\text{direct}}^2$ the variance of directly estimating $O$ in its eigenbasis.  Combining this with the stopping times bounds we obtain
\begin{align}
T_{\text{B}}^{(\text{ens})}(\epsilon, \delta) 
& \leq C' \, T_{\text{H}}^{(\text{direct})}(\epsilon, \delta)\left(  \frac{\sigma^2_{\text{direct}}}{2\norm{O}_{\infty}^2}  + \frac{(\gamma^2-1)}{2}\right). 
\end{align}
In the validity regime $\sigma_{\text{direct}}^2 \geq \norm{O}_{\infty} \epsilon$, the first term bounds the early-stopping time $T_{\text{B}}^{(\text{direct})}$ of estimating the observable directly from measuring the target state $\psi$, whereas the second term gives an additive penalty loosely bounded by $ \frac{C' m\Delta^2\|O\|_\infty^2}{4\epsilon^2} \log{2/\delta}$ up to $\mathcal{O}(m^2 \Delta^4)$. If this penalty is sufficiently small, early stopping combined with PAI can still outperform the direct-measurement Hoeffding budget. Furthermore, the overhead from PAI can be kept below a required threshold by increasing the bits of precision so that $\Delta = \mathcal{O}\left( 1/{\sqrt{m}} \right)$. 

For the 1D transverse-field Ising model in Fig.~\ref{fig:PAI}, relative to the Hoeffding allocation for directly measuring the total magnetization, early stopping with plugin methods achieves comparable sample reductions for direct measurement and PAI. In the instances studied in Fig.~\ref{fig:PAI:savings2}, increasing the bits of precision reduces the ensemble variance and the observed sample count for PAI becomes comparable to that obtained from early stopping on the direct observable measurements. All of the circuits considered have overhead increasing with circuit size but bounded by $\gamma<2$. Nevertheless, the observed sample sizes required by early stopping plugin methods remain below the direct-measurement Hoeffding budget in all numerical examples. These results demonstrate that by adapting to the combined ensemble variance from circuit sampling and measurement, early stopping based on the plugin methods can achieve sufficient savings to offset the additional PAI sampling cost even compared to the directly measurement Hoeffding benchmark.

\section{Discussion}
We have established a framework based on confidence sequences that gives rigorous conditions on when to terminate collecting samples from a quantum computer once the estimated quantities reach a target accuracy given a specified failure probability. The use of recent statistical techniques based on predictable-plugin or betting-inspired methods (see Ref.~\cite{waudbysmith2022estimatingmeans}) offer broader applicability and better performance than union-bound-based methods used previously in the context of measuring energies to chemical accuracy~\cite{kliesch2025reducing}. As a result, we extended the application of early stopping to measurements of dynamical observables, estimation of fidelities and error channel probabilities, error mitigation~\cite{TemmeErrorMitigation}, and quasi-probabilistic gate synthesis~\cite{KoczorPAI,Koczor2024sparse}. 

Importantly, our approach does not require the samples obtained from a device to be independent or identically distributed. This permits the applications of early stopping to experiments under time-varying conditions, such as noise drift or to adaptive algorithms that correlate samples. Moreover, we have shown how the assumptions for the samples to have a common conditional mean can be relaxed to obtain valid confidence sequences and stopping rules for time-drifting (conditional) expectation values. A future promising direction is to explore how the lack of i.i.d.\ assumptions can be further used in practical scenarios to optimally terminate quantum experiments. Bayesian techniques can also adapt to data and require weaker assumptions, but sample/computational complexity can strongly depend on the priors. Recent work in Ref.~\cite{cumitini2026anytimevalid} showed that state tomography using anytime-valid confidence sets can be less resource-intensive than Bayesian approaches.  Although in this work we assume bounded random variables, which are relevant to many quantum estimation tasks, this is not a fundamental limitation and one may further construct CSs that incorporate different priors for the distributions.

Another direction for future work is to incorporate noise bias into the early stopping framework. More specifically, here we construct confidence sequences for mean values associated to some prepared states, which will also be subject to physical errors in a noisy computation, or residual logical errors (in a fault-tolerant computation). What we obtain are \emph{statistical} accuracy guarantees on these noisy mean values, which can be shifted from the true, noiseless quantities. Quantitative knowledge of (or bounds on) the noise bias with respect to the true mean values could thus be used to also construct accuracy guarantees for the true quantities we want to obtain.

Universal Hoeffding-like bounds offer a simple but coarse way to predict the sample complexity required even for large-scale applications. As a result, these are often employed in resource estimation of future device capability, relying on many simplifying assumptions to permit extrapolating or modeling performance of applications that would otherwise be infeasible classically. Therefore, such resource estimates cannot incorporate sampling reductions offered by early stopping which would require the quantum experiment to be run (or a classical simulation thereof). This means that early stopping can in practice enable larger capability regions~\cite{Proctor_2021} than might otherwise be predicted for a fixed target accuracy. 

Finally, the results in this paper motivate a paradigm change for how to run quantum experiments. We propose that a classical processor should work alongside the quantum computer to monitor samples in an online manner, running a classical algorithm that decides when to halt the quantum computation. Recent software advances that handle quantum-classical control workflows may be used to enable early stopping~\cite{Koch2024guppy}. For larger applications -- beyond what is classically feasible -- the quantum computational time for a single shot can be significant and thus even a constant factor reduction in samples required to reach a certain accuracy can compound to reduce the time to solution.

\begin{acknowledgments}
    We thank Luca Erhart and John Wilson for reviewing the manuscript and for providing helpful comments and feedback, and Kripa Panchagnula for generating the Hamiltonians used in Sec.~\ref{sec:energy-estimation}. We acknowledge the use of AI models, specifically GPT-6 and 6.2, to prototype stopping-rule implementations, visually improve figures, and to check the proofs in a near-final version of the manuscript.
\end{acknowledgments}

\appendix

\section{Vector confidence sequences: Channel estimation}\label{sec:vector}

Up to this point, we have focused on the estimation of scalar quantities such as expectation values of observables and fidelities. 
However, we are often tasked with estimating higher-dimensional means, i.e., where the data we would like to estimate is vector valued.
One example is learning quantum channels with some guarantee on the distance (e.g., $\ell_2$ distance, diamond distance) between the estimated and true channels, which will be the focus of this section. While most work on CSs has been in the setting of scalar random variables, there has recently been progress addressing their generalization to vector-valued samples (see, e.g., Refs.~\cite{Manole2023,Ramdas2024smoothbanach,chugg2025confidencespheresmeans}).

\subsection{Nonadaptive approach}
\label{sec:vector-nonadaptive-approach}

Consider the problem of learning a discrete probability distribution $p : S \to \mathbb{R}$ for some finite set of outcomes $S$ given access to samples $x_i \in S$ from $p$. Suppose we wish to learn $p$ in $\ell_2$ distance, i.e., we seek an estimate $\hat{p}$ for $p$ that satisfies $\norm*{\hat{p} - p}_2 \leq \epsilon$ with probability at least $1-\delta$.
Note that, unlike previous sections, where we were interested in the (scalar) fidelity with respect to some reference, we are now concerned with evaluating the full probability distribution.

A general Pauli channel on $N$ qubits can be written $\calE(\rho) = \sum_P p(P) \, P \rho P$ for some distribution $p(P)$ over $N$-qubit Pauli strings $P \in \mathbb{P}^{\otimes N}$. Learning the channel $\calE$ is therefore equivalent to learning the probability distribution $p(P)$. We consider a query-based access model that allows us to sample from the corresponding Choi state of the channel. This means that we are able to directly sample Pauli $P$ with probability $p(P)$. At each step we sample one Pauli operator $P_i$ resulting in the sequence of outcomes $(P_1, \dots, P_n)$ after $n$ draws from the unknown distribution $p: \mathbb{P}^{\otimes N} \to \mathbb{R}$. We can therefore construct the estimator $\hat{p}_n$, where $\hat{p}_n(P) \coloneqq  \frac{1}{n}\sum_{i=1}^n \mathbf{1}_{\{ {P_i} \}}(P) $ with $\mathbf{1}$ the indicator function ($\mathbf{1}_{Q}(P) = 1$ iff $P \in Q$ and 0 everywhere else). 

By application of McDiarmid's inequality (see Appendix~\ref{sec:L2-learning}), the analog of the nonadaptive Hoeffding stopping rule [Eq.~\eqref{eqn:hoeffding-samples}] is given by 
\begin{equation}
    n = \frac{[1 + \sqrt{\log(1/\delta)}]^2}{\epsilon^2} \eqcolon T_\text{MD} (\epsilon, \delta).
    \label{eqn:L2-mcdiarmid-samples}
\end{equation}
This number of samples is sufficient to ensure that $\norm*{\hat{p}_n - p}_2 \leq \epsilon$ with probability at least $1-\delta$.
As in Eq.~\eqref{eqn:hoeffding-samples}, $T_\text{MD} (\epsilon, \delta)$ is independent of all details of the distribution $p(x)$, which means that it is inherently pessimistic, and represents a worst-case bound. When the probability distribution exhibits structure (e.g., being peaked around a particular value, such as the identity), that structure can be exploited to reduce the sample complexity. Adaptive stopping rules can be used to learn this additional structure even when we have no \emph{a priori} knowledge of the distribution.

\subsection{Anytime-valid stopping rules}

Consider a stream of random vectors with each $X_t \in \mathcal{X} \subset \Reals^d$ with common conditional mean $\expect[X_t | X_1, \dots, X_{t-1}] = \mu$, distributed according to some distribution $P$ on $\calX^\mathbb{N}$. 
The natural generalization of bounded scalar random variables is to consider random variables with bounded norm. We therefore restrict to $\norm{X_t} \leq 1$ (with the generalization to $\norm{X_t} \leq R$ obtained by rescaling).
Similarly, $(1{-}\delta)$-confidence sequences are generalized to $(1{-}\delta)$-\emph{multidimensional confidence sequences}, which are sequences of balls $(C_t)_{t \geq 1}$, with each $C_t \subset \Reals^d$, that satisfy
\begin{equation}
    \sup_P \Pr ( \exists t \geq 1 : \mu \notin C_t ) \leq \delta .
\end{equation}
We consider multidimensional CSs that are based on Ref.~\cite{Ramdas2024smoothbanach}, which generalizes the results of Ref.~\cite{waudbysmith2022estimatingmeans} to $(2,D)$-smooth Banach spaces. The restriction of their result to Hilbert spaces (which are (2, 1)-smooth) is sufficient for our purposes.

\begin{theorem}[Martinez-Taboada and Ramdas~\cite{Ramdas2024smoothbanach}, Corollary 1]
    \label{thm:eb-plugin-vector}
    Let $(X_t)_{t \geq 1}$ be a sequence of random vectors in a Hilbert space such that $\expect_t[X_{t+1}] = \mu$ and $\norm{X_t} \leq 1$ for all $t$.
    Let $\psi(\lambda)$ be as in Theorem~\ref{thm:eb-plugin} and define $\hat{\mu}_i = \sum_{k=1}^i \lambda_k X_k / \sum_{k=1}^i \lambda_k$.
    For any $(0, 0.8]$-valued predictable sequence $(\lambda_t)_{t \geq 1}$,
    \begin{equation}
        \norm{\frac{\sum_{i=1}^t \lambda_i X_i}{\sum_{i=1}^t \lambda_i} - \mu}
        \leq 
        \left(
            \frac{4\log(2/\delta) + \frac14 \sum_{i=1}^t \psi(\lambda_i) \norm{X_i - \hat{\mu}_{i-1}}^2 }{\sum_{i=1}^t \lambda_i}
        \right)
        \label{eqn:eb-plugin-vector}
    \end{equation}
    holds simultaneously for all $t \geq 1$ with probability at least $1-\delta$ for any $\delta \in (0, 1)$.
\end{theorem}

As in Theorem~\ref{thm:eb-plugin}, Eq.~\eqref{eqn:eb-plugin-vector} holds for \emph{any} predictable sequence $(\lambda_t)_{t \geq 1}$ (as long as $\lambda_t \in (0, 0.8]$). To obtain a tight bound that (i) exhibits desirable temporal decay, and (ii) optimally incorporates variance information, we need to choose carefully the explicit time dependence and data dependence of the predictable sequence $(\lambda_t)_{t \geq 1}$, respectively. 
Following logic analogous to that used for Eq.~\eqref{eqn:predictable-plugin}, the authors of Ref.~\cite{Ramdas2024smoothbanach} suggest the choice
\begin{equation}
    \lambda_t \coloneqq \min\left(  c, \, 4\sqrt{\frac{2\log(2/\delta)}{\hat{\sigma}^2_{t-1} (1{+}t) \log(1{+}t) }} \, \right),
    \label{eqn:vector-predictable-plugin}
\end{equation}
given some cutoff parameter $c \in (0, 0.8]$. The constants are chosen such that the width matches the radius of Bernstein confidence sets (requiring knowledge of the true variance)~\cite{pinelis1994optimum} asymptotically. 
The temporal decay gives a width scaling as $[\log(t)/t]^{1/2}$ (up to $\log\log(t)$ corrections, see below). 
While this is suboptimal with respect to the LIL, the performance of the algorithm on finite problems of interest can nevertheless exceed that of algorithms that obey LIL scaling in the large-$t$ limit, as we have illustrated in the scalar setting.
The quantity $\hat{\sigma}_t^2$ is an estimator for the variance. A convenient choice is 
\begin{equation}
    \hat{\sigma}_t^2 \coloneqq \frac{1/4 + \sum_{i=1}^t \norm{X_i - \hat{\mu}_{i-1}}^2 }{t + 1} ,
\end{equation}
since the quantities $\norm{X_i - \hat{\mu}_{i-1}}^2$ are already evaluated as part of the CS radius, where the $1/4$ ensures that $1/\hat{\sigma}_t^2$ is well-behaved at early times.

\begin{figure}
    \centering
    \includegraphics[width=\linewidth]{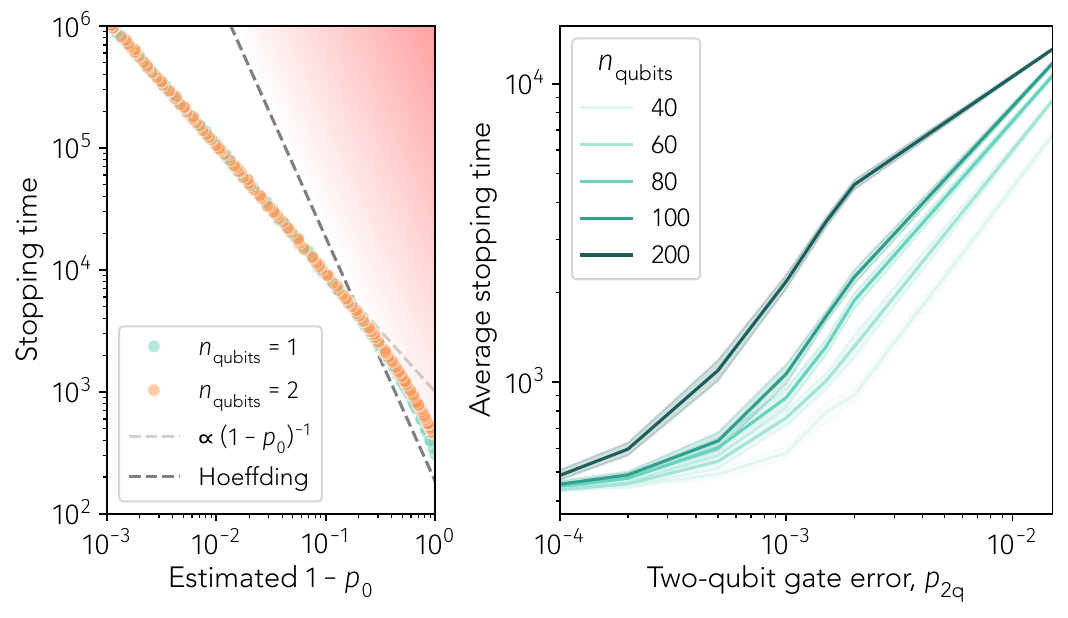}
    \caption{Stopping time versus error rate. (a): Learning the $N$-qubit Pauli channel $\calE(\rho) = \sum_{P\in \mathbb{P}^{\otimes N}} p(P) P \rho P$ in $\ell_2$ distance, where $p(P) \propto e^{-\alpha w(P)}$ with $w(P)$ the weight of the Pauli string $P$, for various $\alpha \in \Reals$ and $N$. The adaptive stopping rule uses the CS from Theorem~\ref{thm:eb-plugin-vector} and targets a relative accuracy of $20\%$ with $\delta=0.05$. The quantity $\expect \Vert{X_i - p}\Vert^2 \leq 2(1-p_0)$ decreases with increasing $\alpha$, which the stopping rule is able to take advantage of. Consequently, the expected stopping time scales as $(1-p_0)^{-1}$ up to logarithmic corrections. (b) GHZ fidelity estimation for increasing number of qubits under a two-qubit gate depolarizing error model using \emph{EB Default} with $(\epsilon,\delta) =  (0.05, 0.01)$. Higher levels of gate error rates correspond to increased true variance of estimated quantities (in this case fidelity, but qualitative features will translate to observable estimation). Consequently early-stopping can take advantage of devices with lower error rates to decrease time to solution.
    }
    \label{fig:channel-learning}
    \makeatletter
    \def\@currentlabel{\thefigure(a)}\label{fig:channel-learning:scaling}
    \def\@currentlabel{\thefigure(b)}\label{fig:channel-learning:qubits}
    \makeatother
\end{figure}

\subsection{Estimating channels in \texorpdfstring{$\boldsymbol{\ell_2}$}{l2} distance}

Consider the application of Theorem~\ref{thm:eb-plugin-vector} to the task of estimating a probability distribution in $\ell_2$ distance as introduced in Sec.~\ref{sec:vector-nonadaptive-approach}.
Suppose $p_0 \equiv p(I) > 1/2$ is the largest probability, and we have query access to the Choi state sampled in the Pauli basis. The stream of random vectors $X_i$ have dimension $d$ with entries labeled by all Pauli operators $P\in \mathbb{P}^{\otimes N}$ and given by $\mathbf{1}_{P_i}(P) \in \{0,1\}$, where $P_i$ is the Pauli operator sampled as time step $i$. 

Then, we have $ \expect \norm{X_i - p}^2 \leq 2(1-p_0)$. 
Consequently, as in Eq.~\eqref{eqn:asymptotic-width-intuitive}, the two terms in Eq.~\eqref{eqn:eb-plugin-vector} are expected to behave as
\begin{align}
    A(t) &\lesssim  [(1-p_0) \log(2/\delta) \log(t)/t]^{1/2} , \\
    B(t) &\sim A(t) \log\log(t) .
    \label{eqn:vector-asymptotic-width-intuitive}
\end{align}
For $1 - p_0 \ll 1$, the width of Eq.~\eqref{eqn:eb-plugin-vector} is multiplied by $[1-p_0]^{1/2}$, and the associated stopping time is expected to obey $T(\epsilon, \delta) \propto (1-p_0)$. As in Sec.~\ref{sec:fidelity-estimation}, this can lead to large reductions in the number of samples required in high-fidelity settings, where the error probability, $1-p_0$, is low.

To demonstrate this numerically, we consider estimation of the channels $\calE(\rho) = \sum_{P\in \mathbb{P}} p(P) P \rho P$ in $\ell_2$ distance, where the probability $p(P)$ is exponentially suppressed in the weight $w(P)$ of the Pauli $P$, i.e., $p(P) \propto e^{-\alpha w(P)}$.
The overall error probability, $1 - p_0$, can then be tuned by varying $\alpha$. 
The stopping time for learning one- and two-qubit channels for various $\alpha$ with fixed relative precision on $(1-p_0)$ is shown in Fig.~\ref{fig:channel-learning:scaling}. Since the stopping rule is variance aware, the stopping time scales as $(1-p_0)^{-1}$ up to logarithmic corrections for $p_0$ sufficiently close to 1, with savings over preallocation $T_\text{MD}(\epsilon, \delta)$ based on Eq.~\eqref{eqn:L2-mcdiarmid-samples} being realized for $p_0 \gtrsim 0.8$.

\section{Learning discrete distributions in \texorpdfstring{$\boldsymbol{\ell_2}$}{L2} distance}
\label{sec:L2-learning}

Given the sequence of outcomes $(x_1, \dots, x_n)$, consider the empirical estimator of the discrete distribution
\begin{equation}
    \bar{p}(x) \coloneqq \frac{1}{n} \sum_{i=1}^n \mathbf{1}_{\{ {x_i} \}}(x)
    .
\end{equation}
By definition, the $\ell_2$ norm is
\begin{equation}
    \norm{p - \bar{p}}_2^2 = 
    \sum_{x \in [d]} [ p(x) - \bar{p}(x) ]^2
\end{equation}
Now, for each $x \in [d]$, $n \bar{p}(x)$ is distributed according to the binomial distribution $\Bin(n, p(x))$, giving
\begin{equation}
    \expect \norm{p - \bar{p}}_2^2 = \frac{1}{n}\sum_{x \in [d]} p(x)[1 - p(x)]
    \label{eqn:L2-binomial}
\end{equation}
Then, by Jensen's inequality,
\begin{equation}
    \expect \norm{p - \bar{p}}_2 = \expect \sqrt{\norm{p - \bar{p}}_2^2} \leq  \sqrt{\expect \norm{p - \bar{p}}_2^2}
\end{equation}
since the square root function is concave. Using Eq.~\eqref{eqn:L2-binomial} we can bound the expectation value from above
\begin{equation}
    \expect \norm{p - \bar{p}}_2 \leq 
    \frac{1}{\sqrt{n}}
    \label{eqn:L2-expectation-value}
\end{equation}
using $p(1-p) \leq p$ and normalization of the probability distribution.
Therefore to obtain $\expect \norm{p - \bar{p}}_2 \leq \epsilon/2$, we need $n \geq (2/\epsilon)^2$.
Suppose $p_0 > 1/2$ is the largest probability. Then we can instead write 
\begin{equation}
    \expect \norm{p - \bar{p}}_2 \leq 
    \frac{\sqrt{2(1-p_0)}}{\sqrt{n}}
\end{equation}
However, we seek a bound that does not require knowledge of the underlying probability distribution in order to obtain a nonadaptive stopping rule. To turn Eq.~\eqref{eqn:L2-expectation-value} into a high-probability bound, we make use of McDiarmid's inequality.
Let $f(x_1, \dots, x_n) \coloneqq \norm{p - \bar{p}}_2$. Then $f$ satisfies the bounded-differences property. By the triangle inequality,
\begin{equation}
    \norm{p - \bar{p} + \Delta}_2 \leq \norm{p - \bar{p}}_2 + \norm{\Delta}_2
\end{equation}
and $\norm{\Delta}_2 = \sqrt{2}/n$ since changing $x_i \to x_i'$ for some $i \in [n]$ moves probability $1/n$ from one bin to another. Then, by McDiarmid's inequality,
\begin{equation}
    \Pr(\norm{p - \bar{p}}_2 - \expect \norm{p - \bar{p}}_2 \geq \epsilon/2 ) \leq 
    e^{
        -n(\epsilon/2)^2
    }
    .
\end{equation}
To make the failure probability equal $\delta$, we need at least $n =  4 \log(1/\delta) / \epsilon^2$ samples.
To recover Eq.~\eqref{eqn:L2-mcdiarmid-samples} in the main text, combine McDiarmid's inequality with Eq.~\eqref{eqn:L2-expectation-value} to give
\begin{equation}
    \Pr\left(
        \norm{p - \bar{p}}_2 \leq t + 1/\sqrt{n}
    \right) \geq 
    1 - 
    e^{
        -nt^2
    }
    .
\end{equation}
Then, set $\epsilon = t + 1/\sqrt{n}$ and $e^{-nt^2} = \delta$ and solve for $t$ and $n$. This gives
\begin{equation}
    n 
    \geq
    \frac{(1 + \sqrt{\log(1/\delta)})^2}{\epsilon^2}
    ,
\end{equation}
independent of the dimension $d$ of the underlying probability distribution.

\section{Estimating a time-varying mean}
\label{sec:time-varying-mean}

Here, we consider the generalization of Theorem~\ref{thm:eb-plugin} to the case where the conditional means $\mu_t = \expect[{X_t | X_1 , \dots, X_{t-1}}]$ are able to vary with time. 
In this case, the confidence sequence is generalized to provide an $(\epsilon, \delta)$-estimate of the predictable-weighted average of the conditional means $\mu_t$.
In the following, we use the shorthand notation $\expect_{t-1}( \, \cdot \, ) \equiv \expect_P(\, \cdot \, | \calF_{t-1} )$ where $( \calF_t )_{t \geq 0}$ is a filtration to which the observations
$(X_t)_{t \geq 1} \sim P$ are adapted for some distribution $P$ on the interval $[0, 1]^{\infty}$.
In this notation, we have $\mu_t = \expect_{t-1}[X_t]$. 

A stochastic process $(M_t)_{t\geq 0}$ is called a test supermartingale for $P$ if $(M_t)_{t\geq 0}$ is a nonnegative process
adapted to $\calF$, $M_0 = 1$, and $\expect_P(M_t | \calF_{t-1}) \leq M_{t-1}$ for each $t \geq 1$. If the above property holds simultaneously for all distributions $P \in \calP$ (with $\calP$ the set of all distributions on $[0, 1]^{\infty}$), $(M_t)_{t\geq 0}$ is called a test supermartingale for $\calP$. To prove Prop.~\ref{prop:time-varying-mean} in the main text, we make use of Ville's inequality and the following Lemma.

\begin{fact}[Ville's inequality]
    If $M$ is a nonnegative supermartingale adapted to $\{ \calF_t \}_{t \geq 0}$, then for any $x > 0$,
    \begin{equation}
        \Pr( \exists t \geq 0 : M_t \geq x ) \leq \frac{\expect [M_0]}{x}
    \end{equation}
\end{fact}

\begin{lemma}
    \label{lem:time-varying-process}
    Let $( W_t )_{t \geq 1}$ be nonnegative, adapted random variables obeying
    $\expect_{t-1}[W_t] \leq 1$ for every $t \geq 1$. Then
    \begin{equation*}
        M_0 = 1, \qquad M_t = \prod_{i = 1}^t W_i
    \end{equation*}
    defines a test supermartingale.
\end{lemma}

\begin{proof}
    We have $M_t = M_{t-1} W_t$. Since $M_{t-1}$ is
    $\mathcal F_{t-1}$-measurable, $\expect_{t-1}[M_t]= 
    M_{t-1} \expect_{t-1}[W_t] \leq M_{t-1}$.
\end{proof}

\begin{proposition}
    Suppose $(X_t)_{t \geq 1} \sim P$ for some distribution $P$ on the interval $[0, 1]^{\infty}$ with $\mu_t = \expect_{t-1}[X_t]$.
    Let $v_i \coloneq (X_i - u_{i-1})^2$ and define the function $\psi(\lambda) \coloneqq -\log(1-\lambda)-\lambda$.
    For any $(0, 1)$-valued predictable $(\lambda_t)_{t \geq 1}$ and any $[0, 1]$-valued adapted $(u_t)_{t \geq 1}$ with $u_0 = 0$, the intervals
    \begin{equation}
        C^{\text{EB}}_t = \left(
            \frac{\sum_{i=1}^t \lambda_i X_i}{\sum_{i=1}^t \lambda_i} \pm \frac{\log(2/\delta) + \sum_{i=1}^t v_i \psi(\lambda_i) }{\sum_{i=1}^t \lambda_i}
        \right)
        \label{eqn:eb-plugin-time-varying}
    \end{equation}
    obey
    \begin{equation}
        \label{eqn:eb-plugin-time-varying-probability-statement}
        \Pr(\exists t \geq 1 : \bar{\mu}_t \notin C^{\text{EB}}_t) \leq \delta
    \end{equation}
    where $\bar{\mu}_t = \sum_{i=1}^t \lambda_i \mu_i / \sum_{i=1}^t \lambda_i$ and $(a \pm b)$ is shorthand for $( a - b,  a + b)$.
\end{proposition}

\begin{proof}
    The proof proceeds by first establishing 
    that
    \begin{equation}
        \expect_{t-1}[ 
            \exp(\pm\lambda_t (X_t - \mu_t) - v_t \psi(\lambda_t ) )
        ]
        \leq 1.
    \end{equation}
    We can then apply Lemma~\ref{lem:time-varying-process} to construct a test supermartingale and apply Ville's inequality to provide a high-probability bound on $\sum_{i=1}^t \lambda_i(X_i - \mu_i)$.
    
    Let $Y_t \coloneqq X_t - \mu_t$ and $\delta_t \coloneqq u_{t-1} - \mu_t$ and introduce the residual $\xi_t \coloneqq Y_t - \delta_{t} = X_t - u_{t-1}$ such that $v_t = \xi_t^2$. Note that $\delta_t$ is $\calF_{t-1}$-measurable and that $\expect_{t-1}[Y_t] = 0$, and $\expect_{t-1}[\xi_t] = -\delta_t$. As in the proof of Theorem~2 in Ref.~\cite{waudbysmith2022estimatingmeans}, 
    \begin{align}
        &\expect_{t-1}[ 
            e^{\pm \lambda_t Y_t - \xi_t^2 \psi(\lambda_t ) }
        ] \\
        &\quad= 
        \expect_{t-1}[ 
            e^{\pm \lambda_t \xi_t - \xi_t^2 \psi(\lambda_t ) }
        ] e^{ \pm\lambda_t \delta_{t} } 
        \\
        &\quad\leq 
        \expect_{t-1}[ 
            1 \pm \lambda_t \xi_t
        ] e^{ \pm\lambda_t \delta_{t} }  \\
        &\quad=
        ( 
            1 \mp \lambda_t \delta_{t}
        ) e^{ \pm \lambda_t \delta_{t} } 
        \leq 1 
    \end{align}
    Going from the second to the third line we used $\exp[\lambda \xi - \xi^2 \psi(\lambda)] \leq 1 + \lambda\xi$, which holds for any $\lambda \in [0, 1)$ and any $\xi \geq -1$, and the final line uses $1-x \leq e^{-x}$.

    By Lemma~\ref{lem:time-varying-process}, we have that 
    \begin{equation}
        M_t^{\pm} = 
        \exp\left\{ 
            \pm \sum_{i=1}^t \lambda_i (X_i - \mu_i) - \sum_{i=1}^t v_i \psi(\lambda_i) 
        \right\}
    \end{equation}
    and $M_0^\pm$ form test supermartingales. Applying Ville's inequality with threshold $x = 2/\delta$ to each process and applying a union bound gives
    \begin{equation}
        \Pr\left( \exists t \geq 1 : 
        \abs{\sum_{i=1}^t \lambda_i (X_i - \mu_i)}  \geq \log(2/\delta) + \sum_{i=1}^t v_i \psi(\lambda_i)
        \right) \leq \delta
    \end{equation}
    Dividing by the normalization factor $\sum_{i=1}^t \lambda_i$ and using the definition $\bar{\mu}_t = \sum_{i=1}^t \lambda_i \mu_i / \sum_i \lambda_i$ gives Eqs.~\eqref{eqn:eb-plugin-time-varying} and \eqref{eqn:eb-plugin-time-varying-probability-statement}.
\end{proof}

Note that this reduces to Theorem~\ref{thm:eb-plugin} (a restatement of Theorem 2 from Ref.~\cite{waudbysmith2022estimatingmeans}) when $\mu_t = \mu$ for all $t$, i.e., the assumption of common conditional mean, in which case $\bar{\mu}_t = \mu$.

\begin{theorem}
Let $(X_t)_{t \geq 1} \sim P$ be as in Theorem~\ref{thm:eb-plugin} with conditional mean $\expect_P[X_t | X_1, \dots, X_{t-1}] = \mu$. Let $u_{t-1} \in [0, 1]$ and $\lambda_t \in (0, 1)$ be predictable and define $\xi_i = X_i - u_{i-1}$. For $\delta \in (0, 1)$, introduce
\begin{gather}
    A_t = \sum_{i=1}^t \lambda_i u_{i-1}, \qquad
    B_t^\pm = \sum_{i=1}^t \log(1 \pm \lambda_i \xi_i).
\end{gather}
Then, for any predictable $(u_{t-1})_{t \geq 1}$ and $(\lambda_t)_{t \geq 1}$, the intervals clipped to $[0, 1]$
\begin{equation}
     C^{\log}_t =
    \left(
        \frac{A_t + B_t^+ - \log(2/\delta)}{\sum_{i=1}^t\lambda_i},
        \frac{A_t - B_t^- + \log(2/\delta)}{\sum_{i=1}^t\lambda_i}
    \right) \cap [0, 1]
\end{equation}
form a $(1-\delta)$-CS for $\mu$.
\end{theorem}

\begin{proof}
    Introduce $\xi_i = X_i - u_{i-1}$ and write
    \begin{equation}
        W_i = (1 \pm \lambda_i \xi_i) e^{\pm \lambda_i (u_{i-1} - \mu)}
    \end{equation}
    Then $\expect_{i-1}[W_i] \leq 1$ since
    \begin{align}
        \expect_{i-1}[W_i] =  [1 \mp \lambda_i (  u_{i-1} - \mu ) ] e^{\pm \lambda_i (u_{i-1} - \mu)} \leq 1
    \end{align}
    where we used $1-x \leq e^{-x}$ and $\expect_{i-1}[\xi_{i}] = \mu - u_{i-1}$.
    Hence, 
    \begin{equation}
        M_t^{\pm} = 
        \exp\left\{ 
            \pm \sum_{i=1}^t \lambda_i (u_{i-1} - \mu) + \sum_{i=1}^t \log( 1 \pm \lambda_i \xi_i) 
        \right\}
    \end{equation}
    and $M_0^\pm=1$ form test supermartingales. Apply Ville's inequality twice with threshold $2/\delta$ to obtain upper and lower bounds that hold simultaneously with probability at least $1-\delta$. We arrive at
    \begin{align}
        \frac{A_t + B_t^+ - \log(2/\delta)}{\sum_{i=1}^t\lambda_i} &\leq \mu , \\
        \frac{A_t - B_t^- + \log(2/\delta)}{\sum_{i=1}^t\lambda_i} &\geq \mu
    \end{align}
    for all $t$ simultaneously with probability at least $1-\delta$.
\end{proof}

\section{Confidence sequence width and stopping time bounds}
\label{app:width-bounds}

Let $(X_t)_{t \geq 1} \sim P$ for some distribution $P$ on the interval $[0, 1]^{\mathbb{N}}$. The random variables satisfy
\begin{equation}
    \expect_{t-1}[X_t] = \mu, \qquad
    \expect_{t-1}[(X_t-\mu)^2] = \sigma^2
    .
    \label{eqn:mean-and-variance-assumptions}
\end{equation}
We assume that $\sigma^2 > 0$.
These conditions are satisfied by iid random variables with mean $\mu$ and variance $\sigma^2$, but the proof does not require the variables to be iid.
Our goal is to obtain a high-probability upper bound on the width $w(t)$ of the interval in Theorem~\ref{thm:eb-plugin}.
Write
\begin{gather}
    \hat{\mu}_k = \frac{1}{k} \sum_{i=1}^k X_i , \qquad 
    \hat{\sigma}_k^2 = \frac{1}{k} \sum_{i=1}^k (X_i - \hat{\mu}_k)^2 \\
    v_k = (X_k - \hat{\mu}_{k-1})^2 , \qquad 
    \psi(\lambda) = -\log(1-\lambda) - \lambda .
\end{gather}
Fix the cutoff $c \in (0, 1)$, set $x = \log(2/\delta) \geq 1$, and introduce the predictable plugin $\lambda_k$ via
\begin{gather}
    f(k) = {\{ (k{+}1) \log{(k{+}1)} \}}^{-1/2} , \\
    \lambda_k = 
    \min\left\{
        c, \frac{\sqrt{2x}f(k)}{\hat{\sigma}_{k-1}} 
    \right\} \label{eqn:plugin-def} .
\end{gather}
We set $\hat{\sigma}_0 = \hat{\mu}_0 = 0$ and interpret division by zero such that $\lambda_1 = c$. 
The quantity $\hat{\sigma}_k^2$ is an estimator for the variance.
The width $w(t)$ of the interval in Theorem~\ref{thm:eb-plugin} then obeys $w(t) = 2r(t)$, where
\begin{equation}
    r(t)
    =
    \frac{x + \sum_{k=1}^t v_k \psi(\lambda_k) }{\sum_{k=1}^t \lambda_k}
    .
\end{equation}
Below, we bound the half-width $r(t)$ from above. Note that $\delta = 2 e^{-x}$ represents the failure probability of the stopping rule, but below we also use $x$ to parametrize the failure probability of the width bound.

\subsection{EB Default width bounds}

Define the constants
\begin{subequations}
\begin{gather}
     g = e-2, \quad 
     \eta = c / \sqrt{8g}, \quad 
     a = 1+g\eta, \\
     b_1 = \sqrt{g/2} ,
     \quad b_2 = b_1 + g/8, \\
     \alpha = 1 + g/8 ,\qquad
     \beta = 1 - b_2 c > 0 . 
\end{gather}%
\label{eqn:constants-definition}%
\end{subequations}
These constants depend implicitly on the cutoff $c$, but do not depend on the confidence parameter $x$, the variance $\sigma^2$, or time $t$.
From these, we introduce
\begin{subequations}
\begin{gather}
     K_0 = 1 + \psi(c)
     \left(
        1 + \frac{a}{2} + \frac{16a}{c^2} + \frac{2}{\eta}
    \right) , \\
     K_1 = \frac{\psi(c)}{4 \beta} , \qquad 
     K_2 = \frac{2\psi(c) (e-1) \alpha}{\beta c^2} 
    ,
\end{gather}%
\end{subequations}
which are also independent of $x$, $\sigma^2$, and $t$.
Finally, we write
\begin{gather}
     N = \left\lceil
        \frac{8x}{c^2\sigma^2}
    \right\rceil, \quad 
     L_N(t) = \max\left\{
        0, \log\frac{\log(t{+}1)}{\log(N{+}1)}
    \right\}, \label{eqn:N-def} \\
     A_N(t) = K_0 + \frac{K_1}{\log(N{+}2)} + K_2 L_N(t) . \label{eqn:loglog-time-dependence}
\end{gather}
The quantity $N$, which does depend on $x$ and $\sigma^2$, acts as a crossover time scale for $L_N(t)$, which vanishes at times $t \leq N$ and grows as an iterated logarithm in time thereafter. Dependence on $N$ will be denoted explicitly.

\begin{theorem}\label{thm:width-upper-bound-explicit}
    Let the constants be defined as in Eq.~\eqref{eqn:constants-definition} and let $A_N(t)$ be defined by Eq.~\eqref{eqn:loglog-time-dependence}.
    Under the assumptions~\eqref{eqn:mean-and-variance-assumptions} with $\sigma^2 > 0$, with probability at
    least $1-5e^{-x}$, simultaneously for every integer $t\geq1$,
    \begin{equation}
         r(t) \leq  \frac{ x A_N(t) }{t}
         \max
         \left\{\frac{1}{c},
            \sqrt{\frac{\log(t{+}1)\{ a\sigma^2 (t{+}1) + 3x/\eta \}}{2x}}
         \right\}
         .
         \label{eqn:width-upper-bound-explicit}
    \end{equation}
\end{theorem}

To prove Theorem~\ref{thm:width-upper-bound-explicit}, we introduce two Lemmas that provide time-uniform bounds on sums of random variables. The second corresponds to a simplification of Freedman's inequality. A sequence of random variables $\{ X_n \}_{n=1}^{\infty}$ is a \emph{Martingale difference sequence (MDS)} with respect to a filtration $\{ \calF_n \}_{n=0}^{\infty}$ if the following conditions hold for all $n$: $\mathbb{E}[\abs{X_n}] < \infty$ and $\mathbb{E}[X_n | \calF_{n-1} ] = 0$. 

\begin{lemma}\label{lem:bounded}
    Let $Y_k \in [0, R]$ with $R>0$ be adapted with respect to the filtration $\{ \calF_k \}_{k=0}^\infty$. Let $\beta_k$ be predictable with $\expect_{k-1} Y_k \leq  \beta_k$  for all $k \in \mathbb{N}$. For every fixed $x > 0$ and $\eta > 0$,
    \begin{equation}
         \Pr \left(
             \exists t \geq 1:
             \sum_{k = 1}^t Y_k  
             \geq
             \frac{e^\eta - 1}{\eta} 
             \sum_{k = 1}^t \beta_k + \frac{R x}{\eta} 
         \right)
         \leq e^{-x}.
         \label{eqn:multiplicative-ville}
    \end{equation}
\end{lemma}

\begin{proof}
    Consider $\expect_{k-1}[e^{\eta Y_k / R}]$. Using $e^{\eta y} \leq 1 + (e^{\eta} - 1)y$ for $0 \leq y \leq 1$ and $1+x \leq e^x$, we find that
    \begin{align}
        \expect_{k-1} [ e^{\eta Y_k / R} ]
        &\leq 1 + (e^\eta - 1) \expect_{k-1}[Y_k/R] \\
        &\leq 1 + (e^\eta - 1) \beta_k / R\\
        &\leq \exp[ (e^\eta - 1)\beta_k/R ].
    \end{align}
    If follows that 
    \begin{equation}
        M_t = \exp\left\{
            \frac{\eta}{R} \sum_{k=1}^t Y_k
            -\frac{(e^\eta - 1)}{R} \sum_{k=1}^t \beta_k
        \right\},
    \end{equation}
    and $M_0 =1$
    is a test supermartingale. Applying Ville's inequality with threshold $e^x$ and multiplying by $R$ establishes the inequality~\eqref{eqn:multiplicative-ville}.
\end{proof}

\begin{lemma}\label{lem:freedman}
    Let $\{ Y_k \}_{k=1}^\infty$ be an MDS with respect to the filtration $\{ \calF_k \}_{k=0}^\infty$. Suppose that $\abs{Y_k} \leq 1$ for all $k \in \mathbb{N}$, and let $\mathbb{E}[Y_k^2 \vert \calF_{k-1}] \leq \sigma^2$ be the conditional variance.
    For every fixed $\eta \in (0, 1)$ and $x > 0$,
    \begin{equation}
        \Pr\left(
             \exists t \geq 1:
             \sum_{k=1}^t Y_k \geq  \eta t (e-2) \sigma^2 + \frac{x}{\eta}
        \right)
        \leq e^{-x}
    \end{equation}
\end{lemma}

\begin{proof}
    Using the inequality
    \begin{equation}
        e^{\eta y} \leq 1 + \eta y + (e^\eta - \eta - 1) y^2 \quad (-1 \leq y \leq 1)
    \end{equation}
    and $1+x \leq e^x$ we establish that
    \begin{align}
        \expect_{k-1} [ e^{\eta Y_k} ]
        &\leq 1 + \eta \expect_{k-1}[Y_k] + (e^\eta - \eta - 1) \expect_{k-1}[Y_k^2]  \\
        &\leq 1 + (e^\eta - \eta - 1) \sigma^2 \\
        &\leq \exp[ (e^\eta - \eta - 1)\sigma^2 ].
    \end{align}
    Thus, 
    \begin{equation}
        M_t = 
        \exp\left\{
            \eta \sum_{k=1}^t Y_k
            -(e^\eta - \eta - 1) t \sigma^2
        \right\},
    \end{equation}
    and $M_0 =1$ is a test supermartingale. Applying Ville's inequality with threshold $e^x$ and using $e^{\eta}- \eta -1 \leq (e-2) \eta^2$ establishes the Lemma.
\end{proof}

\begin{proof}[Proof of Theorem~\ref{thm:width-upper-bound-explicit}]
    Our proof strategy will be to bound the growth of the numerator from above and the growth of the denominator from below. These bounds will then be combined to give an upper bound on the half-width $r(t)$.
    
    Apply Lemma~\ref{lem:freedman} four times to the mean-zero random variables $\pm (X_i - \mu)$ and $\pm [(X_i-\mu)^2 - \sigma^2]$. The former bounds the difference $\abs*{\hat{\mu}_n - \mu}$ and the latter $\abs*{\hat{Q}_n - \sigma^2}$, where
    $\hat{Q}_n = (1/n)\sum_{i=1}^{n} (X_i - \mu)^2$.
    Using $\expect_{i-1}[(X_i-\mu)^4] \leq \sigma^2$ we have for all $t \geq 1$
    \begin{subequations}\label{eqn:mean-variance-bounds}
    \begin{gather}
        \abs{\hat{\mu}_n - \mu} \leq g \eta \sigma^2 + x / (n\eta) \\
        \abs{\hat{Q}_n - \sigma^2} \leq g \eta \sigma^2 + x / (n\eta) \label{eqn:variance-bound}
    \end{gather}%
    \end{subequations}
    which hold simultaneously for all $n$ with probability at least $1-4e^{-x}$ by a union bound.
    Denote the event where the inequalities~\eqref{eqn:mean-variance-bounds} hold by $\calE$. For $n \geq N$, applying $N \geq 8 x / (\sigma^2 c^2)$, these inequalities simplify to
    \begin{subequations}
    \begin{gather}
        \abs{\hat{\mu}_n - \mu} \leq b_1 c \sigma^2 \\
        \abs{\hat{Q}_n - \sigma^2} \leq b_1 c \sigma^2.
    \end{gather}%
    \end{subequations}
    Hence, for $n \geq N$, the absolute difference between $\hat{\mu}_n$ and its mean (an likewise for $\hat{Q}_n$) is controlled by the variance.
    Using $\hat{\sigma}_n^2 = \hat{Q}_n - (\hat{\mu}_n-\mu)^2$,  $\sigma^2 \leq 1/4$, and $c \leq 1$, we obtain a both upper and lower bounds on the estimator for the variance $\hat{\sigma}^2_n$, which hold for all $n \geq N$ on $\calE$
    \begin{equation}
        (1 - b_2 c) \sigma^2 \leq 
        \hat{\sigma}_n^2 \leq 
        (1 + b_1 c) \sigma^2 .
        \label{eqn:variance-upper-and-lower}
    \end{equation}

    \paragraph{Denominator.} 
    The denominator can be bounded by combining the definition of $\lambda_k$~\eqref{eqn:plugin-def} with the bounds~\eqref{eqn:mean-variance-bounds}. On $\calE$, for all $k$ obeying $2 \leq k \leq t$, we have
    \begin{equation}
        \hat{\sigma}_{k-1}^2 / f(k)^2
        \leq
        \log(k+1) \left\{
            a\sigma^2 (k+1) + \frac{3x}{\eta}
        \right\} ,
    \end{equation}
    where $(k+1)/(k-1) \leq 3$ for $k \geq 2$. It follows that every $\lambda_k$, including $\lambda_1 = c$, obeys
    \begin{equation}
        \lambda_k \geq \min\left\{
            c ,
            \sqrt{\frac{2x}{\log(k+1) \{ a \sigma^2 (k+1) + 3x/\eta \}}}
        \right\} \eqcolon l_k.
    \end{equation}
    Consequently, the denominator can be bounded from below by $t$ times the smallest term under the sum, namely $\sum_{k=1}^t\lambda_k \geq t l_t$, which holds on $\calE$ for all $t \geq 1$.
    \paragraph{Numerator.}
    The numerator can be bounded from above using $\psi(\lambda) \leq \psi(c) (\lambda/c)^2 $ for $\lambda \in (0, c]$ since $\psi(\lambda)/\lambda^2$ is increasing. We also decompose the sum over $k \in \{1 , 2, \dots, t \} $ into contributions from $k \leq N$ and $k > N$,
    \begin{equation}
        x + \sum_{k=1}^t v_k \psi(\lambda_k) \leq 
        x + \frac{\psi(c)}{c^2} \left\{ 
            \sum_{k=1}^{t \wedge N} v_k \lambda_k^2 +  \sum_{k=N+1}^{t} v_k \lambda_k^2 
        \right\}
    \end{equation}
    where the second summation vanishes if $t \leq N$.
    For the first summation, use $\lambda_k \leq c$ (by definition of $\lambda_k$), and write $n\hat{\sigma}_n^2 = \hat{S}_n$.
    Applying Welford's identity and bounding $k/(k-1) \leq 2$ for $k \geq 2$,
    \begin{equation}
        \sum_{k=1}^{t \wedge N} v_k = v_1 + \sum_{k=2}^{t \wedge N} \frac{k}{k-1} (\hat{S}_k - \hat{S}_{k-1}) \leq 1 + 2\hat{S}_{N}.
    \end{equation}
    We then use $\hat{\sigma}_k^2 = \hat{Q}_k - (\hat{\mu}_k-\mu)^2$ to write $\hat{S}_k = k\hat{\sigma}_k^2 \leq k\hat{Q}_k$. 
    On $\calE$ we additionally use Eq.~\eqref{eqn:variance-bound} to write
    \begin{align}
        1 + \hat{S}_{N} &\leq 1 + 2 N a \sigma^2 + \frac{2x}{\eta} \\
        &= x \left( 1 + \frac{a}{2}  \right) + \frac{16ax}{c^2} + \frac{2x}{\eta}
    \end{align}
    where in the second line we used $N \leq 8x/(\sigma^2c^2)+1$ and $x \geq 1$. Therefore, the first summation obeys
    \begin{equation}
        x + \frac{\psi(c)}{c^2} 
        \sum_{k=1}^{t \wedge N} v_k \lambda_k^2 \leq x K_0 .
        \label{eqn:numerator-first}
    \end{equation}
    In the second summation we do not use the trivial bound $\lambda_k \leq c$. Instead, we use Eq.~\eqref{eqn:plugin-def} and the lower bound on the empirical variance in Eq.~\eqref{eqn:variance-upper-and-lower} to give
    \begin{equation}
        \lambda_k^2 \leq \frac{{2x} f(k)^2}{\hat{\sigma}_{k-1}^2 } \leq \frac{{2x} f(k)^2}{\beta \sigma^2 } .
    \end{equation}
    We then apply Lemma~\ref{lem:bounded} to the bounded random variables $Z_k = v_k f(k)^2$ for $k > N$, which satisfy $\expect_{k-1}[Z_k] = f(k)^2 \expect_{k-1} [v_k]$ and $Z_k \leq f(N+1)^2$. Let $\calG$ be the event that the inequality in Lemma~\ref{lem:bounded} holds.
    On $\calE \cap \calG$, we can write $\expect_{k-1} [v_k] = \sigma^2 + (\hat{\mu}_{k-1} - \mu)^2 \leq \alpha \sigma^2 $.
    Thus, on $\calE \cap \calG$,
    \begin{equation}
        \sum_{k=N+1}^t Z_k \leq  (e-1) \alpha \sigma^2 \sum_{k=N+1}^t f(k)^2 + x f(N+1)^2
    \end{equation}
    By a union bound, the probability $\Pr(\calE \cap \calG) \geq 1 - 5e^{-x}$ .
    The remaining sum over $f(k)^2$ can then be bounded by treating the cases $t \leq N$ and $t > N$ separately. When $t > N$, we can replace the summation with an integral:
    \begin{align}
        \sum_{k=N+1}^t f(k)^2 \leq \int_{N+1}^{t+1} \frac{du}{u\log(u)} 
        = \log\frac{\log(t{+}1)}{\log(N{+}1)}
        \label{eqn:sum-Zk-upper-bound}
    \end{align}
    When $t \leq N$, the summation vanishes. The sum in Eq.~\eqref{eqn:sum-Zk-upper-bound} is therefore bounded by $L_N(t)$. The term $f(N+1)^2$ is bounded using $N + 2 \geq 8x / (\sigma^2c^2)$, giving
    \begin{equation}
        \sum_{k=N+1}^t v_k \psi(\lambda_k) \leq \frac{x K_1}{\log(N+2)} + x K_2 L_N(t) .
        \label{eqn:numerator-second}
    \end{equation}
    \paragraph{Combining numerator and denominator.}
    Combining the bounds for the first~\eqref{eqn:numerator-first} and second~\eqref{eqn:numerator-second} summations, we arrive at
    \begin{equation}
        x + \sum_{k=1}^t v_k \psi(\lambda_k) \leq x A_N(t)
    \end{equation}
    We then combine this with the bound for the denominator,
    \begin{equation}
        \frac{1}{\sum_{k=1}^t \lambda_k} \leq \frac{1}{t}
        \max\left\{
            \frac{1}{c} ,
            \sqrt{\frac{\log(t+1) \{ a \sigma^2 (t+1) + 3x/\eta \}}{2x}}
        \right\}
    \end{equation}
    to arrive at the stated inequality~\eqref{eqn:width-upper-bound-explicit}.
\end{proof}

\begin{corollary}
    There exists a constant $B_c$ that depends only on the chosen cutoff $c \in (0, 1)$ such that
    \begin{equation}
         r(t) 
         \leq B_c
         [1 + L_N(t)]
        \left\{
            \sigma\sqrt{\frac{x\log(t{+}1)}{t}}
             +\frac{x\sqrt{\log(t{+}1)}}{t}
        \right\},
        \label{eqn:width-upper-bound-simplified}
    \end{equation}
    with probability at least $1-5e^{-x}$, simultaneously for every integer $t \geq 2$.
\end{corollary}

\begin{proof}
    The proof is constructive -- we find an expression for $B_c$ depending only on $c$.
    First, combine the constants $K_i$ into a single constant using
    \begin{equation}
        K = \max\left( K_0 + \frac{K_1}{\log2} , K_2 \right)
    \end{equation}
    which allows us to write $A_N(t) \leq K [1 + L_N(t)]$. Next, use the standard inequalities $\max(x, y) \leq x + y$, $\sqrt{x + y} \leq \sqrt{x} + \sqrt{y}$ for $x, y > 0$, and apply $(t+1)/(2t) \leq 1$ and $\log{3} \leq \log(t+1)$ for all $t \geq 2$ to give
    \begin{equation}
        \frac{1}{t l_t} \leq \sigma \sqrt{\frac{a  \log(t+1) }{xt}} + \left( \sqrt{\frac{3}{2\eta}} + \frac{1}{c \sqrt{\log 3}}  \right) \sqrt{\frac{\log(t+1)}{ t^2}}.
    \end{equation}
    By defining the constant
    \begin{equation}
        B_c =  K \max\left\{
            \sqrt a,
            \frac{1}{c \sqrt{\log{3}}} + \sqrt{\frac{3}{2\eta}}
        \right\},
    \end{equation}
    all dependence on $c$ can be factored out.
    As required, $B_c$ depends only on $c$. This gives
    \begin{equation}
        \frac{1}{t l_t} \leq \frac{B_c}{K} \left\{
            \sigma\sqrt{\frac{x\log(t{+}1)}{t}}
             +\frac{x\sqrt{\log(t{+}1)}}{t}
        \right\}
    \end{equation}
    Multiplying by $A_N(t) \leq K[1+L_N(t)]$ recovers the desired expression~\eqref{eqn:width-upper-bound-simplified} for the half-width $r(t)$.
\end{proof}

Finally, we obtain a simplified upper bound that is valid for late times, i.e., $t \geq N$. In Eq.~\eqref{eqn:width-upper-bound-simplified}, the first term dominates over the second at sufficiently late times, since the ratio of the second to the first decays as $\sqrt{x/(\sigma^2t)}$. 
For $t \geq N$, this ratio can be bounded by  $\sqrt{x/(\sigma^2t)} \leq c / \sqrt{8}$ using Eq.~\eqref{eqn:N-def}. This bound along with $\log(t+1) \leq 2\log t$, allows us to write
\begin{equation}
    r(t) \leq D_c \sigma \sqrt{\frac{x \log{t}}{t}}
    \left\{
        1 + \log\frac{\log(t{+}1)}{\log(N{+}1)}
    \right\} ,
\end{equation}
where $D_c = \sqrt{2} B_c (1 + c/\sqrt{8})$. This inequality is valid simultaneously for all $t \geq N$ with probability at least $1-5e^{-x}$.

\subsection{EB Default stopping time bounds}

The stopping time $T(\epsilon, \delta)$ can be bounded from above by $T(\epsilon, \delta) = \inf\{ t \in \mathbb{N} :  r(t) \leq \epsilon \}$ given an upper bound for $r(t)$. 
Consider the upper bound in Eq.~\eqref{eqn:width-upper-bound-simplified}. 
Treating logarithmic terms as constant, the first term in the braces suggests a stopping time on the order of $t \sim x \sigma^2 / \epsilon^2$ (up to logarithmic corrections), while the second term suggests $t \sim x / \epsilon$. This indicates the existence of an upper bound of the form $t = \tilde{O}( x \sigma^2 / \epsilon^2 + x / \epsilon)$. This can be formalized by the following Proposition.

\begin{proposition}
    Let $0 < \epsilon \leq 1$ and $\Omega = e x( \sigma^2 / \epsilon^2 + 1/\epsilon )$.
    For a sufficiently large constant $C_c$, depending only on $c$, the stopping time $T(\epsilon, \delta) = \inf\{t \geq 1 : r(t) \leq \epsilon \}$ satisfies
    \begin{equation}
        \Pr[
            T(\epsilon, \delta)
            \leq
             \tau 
        ]
        \geq
        1 - 5e^{-x},
    \end{equation}
    with the upper bound set by
    \begin{equation}
        \tau = \lceil C_c \, \Omega \log(\Omega)[1+\log\log(\Omega)]^2 \rceil .
        \label{eqn:stopping-time-explicit}
    \end{equation}
\end{proposition}

\begin{proof}
    We proceed by substituting $\tau$ into the bound Eq.~\eqref{eqn:width-upper-bound-simplified} and showing that there always exists a $C_c \geq 2$ such that $r(\tau) \leq \epsilon$.

    Since $\epsilon \leq 1$, $x \geq 1$, we have $\Omega \geq e$. From this, it follows that $h = \log(\Omega) \geq 1$ and $1+\log(h) \geq 1$. Therefore, evaluating $\tau$ for some constant $C \geq 2$ to be chosen below,
    \begin{gather}        
        \tau + 1 \leq (C+2) \Omega h [1+\log h]^2 \\
        \log(\tau+1) \leq \ell(C) h
    \end{gather}
    where we used $\log h \leq 1+ \log h \leq h$ to introduce $\ell(C) = \log(C+2)+4$. Additionally, we have
    \begin{equation}
        1 + L_N(\tau) \leq m(C)[1 + \log h]
    \end{equation}
    where $m(C) = 1 + \log[\ell(C)/\log 2] \geq 1$. Substituting these expressions into Eq.~\eqref{eqn:width-upper-bound-simplified}, we arrive at
    \begin{equation}
        \frac{r(\tau)}{\epsilon}
        \leq
        B_c m(C) \sqrt{\ell(C)} \, [(eC)^{-1/2} + (eC)^{-1}] .
    \end{equation}
    Since $m(C) \sim \log\log C$ and $\ell(C) \sim \log C$, whereas the terms in the parentheses decay algebraically with $C$ as $C^{-1/2}$, the right-hand side decays to zero at large $C$. Thus, we can always choose a $C \geq 2$ that depends only on $c$ via $B_c$ such that the right-hand side is at most one.
\end{proof}

\subsection{Accuracy-targeted plugin bounds}
\label{app:accuracy-targeted-proof}

\begin{proposition}
    Let $0 < \epsilon \leq 1$ and let $T_\psi(\epsilon, \delta)$ be the stopping time associated with Theorem~\ref{thm:eb-plugin} using the accuracy-dependent predictable plugin~\eqref{eqn:epsilon-dependent-plugin} and cutoff $c=1/2$. Introduce
    \begin{gather}
        h=1/10, \quad 
        w = \sigma^2 + \epsilon, \quad
        M = \left\lceil \frac{512 x}{w} \right\rceil, \\
        \tau = 
        M + 
        \left\lceil 
            \frac{16 w}{3\epsilon^2}
            \left[x + \psi(\tfrac12) \{1 + 2M (h + 1)w + 32x \}
            \right]
        \right\rceil
        \label{eqn:accuracy-targeted-stopping-time}
    \end{gather}
    Then the stopping time obeys
    \begin{equation}
        \Pr(T_\psi(\epsilon, \delta) \leq \tau) \geq 1 - 5e^{-x} .
    \end{equation}
    In particular, assuming $x \geq 1$, there exists a universal numerical constant $C'$ such that
    \begin{equation}
        \Pr\left(
            T_\psi(\epsilon, \delta) 
            \leq 
            C' \max\left(\frac{\sigma^2}{\epsilon^2}, \frac{1}{\epsilon} \right)
            \log\frac{2}{\delta}
        \right)
        \geq 1 - \frac{5\delta}{2} .
    \end{equation}
\end{proposition}

\begin{proof}
Apply Lemma~\ref{lem:freedman} four times to the mean-zero random variables $\pm (X_i - \mu)$ and $\pm [(X_i-\mu)^2 - \sigma^2]$. The former bounds the difference $\abs*{\hat{\mu}_n - \mu}$ and the latter $\abs*{\hat{Q}_n - \sigma^2}$, where
$\hat{Q}_n = (1/n)\sum_{i=1}^{n} (X_i - \mu)^2$.
Using $\expect_{i-1}[(X_i-\mu)^4] \leq \sigma^2$ we have for all $n \geq 1$ simultaneously and $\theta = [512(e-2)]^{-1/2}$
\begin{subequations}
\begin{gather}
    \abs{\hat{\mu}_n - \mu} \leq (e-2) \theta \sigma^2 + x / (n\theta)   \\
    \abs{\hat{Q}_n - \sigma^2} \leq (e-2) \theta \sigma^2 + x / (n\theta) 
\end{gather}%
\end{subequations}
which hold simultaneously for all $n$ with probability at least $1-4e^{-x}$. Let the event that these inequalities hold by $\calE$. For $n \geq M$ on $\calE$, we therefore have
\begin{subequations}
\label{eqn:mean+variance-bound-accuracy-targeted}
\begin{gather}
    \abs{\hat{\mu}_n - \mu} \leq a_\theta w \\
    \abs{\hat{Q}_n - \sigma^2} \leq a_\theta w \label{eqn:variance-bound-accuracy-targeted}
\end{gather}%
\end{subequations}
with the derived constant $a_\theta = (e-2) \theta + 1 / (512\theta)$. The choice of the constant $\theta$ above minimizes $a_\theta : (0, 1) \to \mathbb{R}$ when regarded as a function of $\theta$. Using the definition of $\hat{V}_n$, using $\hat{S}_n = n\hat{Q}_n - n (\hat{\mu}_n - \mu)^2$, and $w \leq 5/4$ gives 
\begin{equation}
    \abs{\hat{V}_n - \sigma^2} \leq a_\theta w (1 + a_\theta w ) \leq [a_\theta + 5 a_\theta^2 / 4] w .
\end{equation}
on the event $\calE$.
Hence, after the time $M = O(x/w)$, the quantities $\hat{\mu}_n$, $\hat{Q}_n$, and $\hat{V}_n$ remain close to their expected values for all times with high probability.
Below, we write $h = 1/10$ use $a_\theta + 5a_\theta^2 / 4 \leq h$ and $5a_\theta^2/4 \leq h^2$.

Consider the sum
\begin{equation}
    G_t = \sum_{k=1}^t \left[  
        \epsilon \lambda_k - v_k \psi(\lambda_k) 
    \right] .
\end{equation}
Then, $G_t$ can be compared with $x$ to determine whether the algorithm has stopped.
For $t > M$, we can split the sum $G_t = G_t^{<} + G_t^{>}$ into contributions from $k \in \{ 1, 2, \dots, M \}$ and $k \in \{ M+1, \dots, t \}$. The first contribution $G_t^<$ can be bounded from above using $0 < \lambda < 1/2$ and Welford's identity:
\begin{align}
    G_t^< &\geq -\psi(1/2) \sum_{k=1}^M v_k \geq
    -\psi(1/2)(1 + 2M\hat{Q}_M) \\
    &\geq -\psi(1/2)[1 + 2M (hw + \sigma^2) ]
\end{align}
where the second line holds on $\calE$ by virtue of Eq.~\eqref{eqn:variance-bound-accuracy-targeted}. The sum $G_t^>$ can be bounded applying Lemma~\ref{lem:bounded} to the random variables $v_k \psi(\lambda_k)$ for $k > M$, which have range $\psi(1/2)$ using $0 < \lambda < 1/2$ and $0 \leq v_k \leq 1$. Therefore, fixing $\eta = 1/32$
\begin{equation}
    G_t^> \geq \sum_{k=M+1}^t \left\{ \epsilon \lambda_k - \left( \frac{e^\eta - 1}{\eta} \right) \expect_{k-1}[v_k]\psi(\lambda_k) \right\} - \frac{\psi(1/2)x}{\eta}
\end{equation}
with probability at least $1-e^{-x}$. Let $\calG$ be the even that the inequality holds. Then, by a union bound, $\Pr(\calE \cap \calG) \geq 1 - 5e^{-x}$. Using $\eta = 1/32$ and $(e^\eta - 1)/\eta \leq 64/63 \eqcolon \kappa$ this simplifies to
\begin{equation}
    G_t^> \geq \sum_{k=M+1}^t \left\{ \epsilon \lambda_k -  \kappa \expect_{k-1}[v_k]\psi(\lambda_k) \right\} - 32\psi(1/2)x .
    \label{eqn:G>}
\end{equation}
Intersecting with $\calE$, the conditional expectation value can be bounded by
\begin{align}
    \lambda_k \expect_{k-1}[v_k] \leq \lambda_k [\sigma^2 + (\hat{\mu}_k - \mu)^2] \leq (1+h^2)\lambda_k w - \epsilon \lambda_k
    \label{eqn:conditional-exp-value-bound}
\end{align}
Furthermore, when conditioning on $\calE$, $\hat{V}_{k-1} + \epsilon \geq (1 - h)w$ giving $\lambda_k \leq \epsilon/[(1-h)w]$. This can be combined with Eq.~\eqref{eqn:conditional-exp-value-bound} to give
\begin{equation}
    \frac{\lambda_k \expect_{k-1}[v_k]}{\epsilon} \leq \frac{1+h^2}{1-h}  - \lambda_k \eqcolon b_h - \lambda_k
\end{equation}
Plugging into the bound~\eqref{eqn:G>} for $G_t^>$, we arrive at
\begin{equation}
    G_t^> \geq \sum_{k=M+1}^t \epsilon \lambda_k \left\{ 1 -  \kappa (b_h - \lambda_k)  \frac{\psi(\lambda_k)}{\lambda_k^2} \right\} - 32\psi(1/2)x .
\end{equation}
We now use the fact that $\psi(\lambda)/\lambda^2 \leq [2(1-\lambda)]^{-1}$ and write $b_h - \lambda = 1-\lambda + (b_h-1)$ to arrive at the bound
\begin{equation}
    (b_h-\lambda)\frac{\psi(\lambda)}{\lambda^2} 
    \leq \frac{1}{2} + 4(b_h-1)\psi(1/2) 
    \leq \frac{3}{5}
\end{equation}
Therefore, on $\calE \cap \calG$, and applying the lower bound $\lambda_k \geq \epsilon/(2w)$, which holds since we consider a cutoff $c=1/2$ and $\epsilon \leq w$,
\begin{align}
    G_t^> &\geq (t-M) \frac{\epsilon^2}{2w} [ 1 -  3\kappa/5 ] - 32\psi(1/2)x \notag \\ 
    &\geq (t-M) \frac{3\epsilon^2}{16w} - 32\psi(1/2)x
\end{align}
where in the second line we simplified constants. Combining the two terms $G_t^<$ and $G_t^{>}$ to bound the original sum $G_t$ gives
\begin{equation}
    G_t \geq 
    (t-M) \frac{3\epsilon^2}{16w} 
    -\psi(1/2)[1 + 2M (hw + \sigma^2) + 32x ]
    \label{eqn:accuracy-targeted-absolute-final-sum}
\end{equation}
Finally, given $\tau$ as defined in Eq.~\eqref{eqn:accuracy-targeted-stopping-time}, $G_\tau \geq x$, which implies that the stopping rule will stop no later than $\tau$.
Using $M \leq 512x/w+1$, $x \geq 1$, $\psi(1/2) < 1/5$, $\sigma^2 \leq 1/4$, and $\epsilon/ w \leq 1$ we arrive at the simpler result
\begin{equation}
    \tau \leq 
    1760 \frac{xw}{\epsilon^2} \leq 3520 x \max\left(\frac{\sigma^2}{\epsilon^2}, \frac{1}{\epsilon} \right)  ,
\end{equation}
showing that the choice $C'= 3520$ is sufficient.
\end{proof}

To generalize this proof to the case of relative accuracy, we instead use $w = \sigma^2 + \epsilon \mu$ and $M = \lceil M_0 x ( w^{-1} + \mu^{-1} ) \rceil$ for some integer $M_0$. These choices and the inequality $\sigma^2 \leq \mu$ (since $X_t \in [0, 1]$) ensure that, in addition to Eqs.~\eqref{eqn:mean+variance-bound-accuracy-targeted}, we have for all $n > M$ simultaneously,
\begin{equation}
    \abs{\hat{\mu}_n - \mu} \leq a_\theta \mu
\end{equation}
on $\calE$. Now, $a_\theta = a_\theta = (e-2) \theta + 1 / (M_0\theta)$ to account for the general constant $M_0$ and $\theta = [M_0(e-2)]^{-1/2}$. Consequently, introducing $h$ such that $a_\theta + 5a_\theta^2 / 4 \leq h$ and $5a_\theta^2/4 \leq h^2$, the bound on the predictable plugin $\lambda_k$ now depends on mean $\mu$ via $\lambda_k \leq (1+h)\epsilon\mu/[(1-2h)w]$, and
\begin{equation}
    \frac{\lambda_k \expect_{k-1}[v_k]}{\epsilon\mu} \leq \frac{(1+h)(1+h^2)}{1-2h} - \lambda_k \eqcolon b_h' - \lambda_k
\end{equation}
A sufficient condition for the algorithm to stop is  
\begin{equation}
    r(t) \leq \frac{\epsilon \mu}{1+2\epsilon}
\end{equation}
since the original confidence sequence gives us that $\hat{\mu}_t^{\text{mid}} \geq \mu - r(t)$ for all $t$ with probability at least $1-\delta/2$. Rearranging $r(t) \leq \epsilon[\mu - r(t)]/(1+\epsilon)$ gives the above sufficient condition for termination. Using $(b'_h-\lambda)\psi(\lambda) / \lambda^2 \leq 6/11$ the sum over $k > M$ is therefore bounded from below by
\begin{equation}
\sum_{k=M+1}^t \frac{\epsilon \mu}{1+2\epsilon} \lambda_k \left[    1 -  6\kappa (1+2\epsilon) / 11
    \right]
    - 32\psi(\tfrac12)x
\end{equation}
where as before $\kappa = 64/63$. We now choose $M_0$ sufficiently large such that $ h \leq 1/64$ and restrict to relative accuracies satisfying $\epsilon \leq 1/16$. These choices ensure that the term in square brackets is equal to $3/8$. Combining with the bound $\lambda_k \geq \epsilon\mu/(2w)$,
\begin{equation}
    G_t \geq 
    (t-M) \frac{\epsilon^2 \mu^2}{6w} 
    -\psi(\tfrac12 )[1 + 2M (hw + \sigma^2) + 32x ]
\end{equation}
which is identical to Eq.~\eqref{eqn:accuracy-targeted-absolute-final-sum} up to replacing $\epsilon \to \epsilon\mu$ and modifying the constants.
It follows that 
\begin{equation}
    \Pr\left(
        T_\psi(\epsilon, \delta) 
        \leq 
        C'' \max\left(\frac{\sigma^2}{\epsilon^2\mu^2}, \frac{1}{\epsilon\mu} \right)
        \log\frac{2}{\delta}
    \right)
    \geq 1 - 3\delta .
\end{equation}
The probability differs from the absolute accuracy case since we additionally made use of the one-sided confidence sequence $\hat{\mu}_t^{\text{mid}} \geq \mu - r(t)$ to introduce a deterministic stopping condition. 

\bibliography{biblio}

\end{document}